\documentclass{article}[12pt]

\usepackage{jheppub}
\usepackage[ngerman, english]{babel}
\usepackage[T1]{fontenc}
\usepackage[titletoc]{appendix}
\usepackage{titletoc}
\usepackage{graphicx}
\usepackage{subcaption} 
\usepackage{xcolor}
\usepackage{amsmath,amssymb,amsthm}
\usepackage{bm}
\usepackage{float}
\usepackage[format=plain,labelfont={bf,it},textfont=it]{caption}
\usepackage{multirow}
\usepackage{slashed} 
\usepackage{mathtools} 
\usepackage{tabularx}
\usepackage{bbold}
\usepackage{enumitem}
\usepackage{tikz}
\usetikzlibrary{positioning,arrows,calc}
\usetikzlibrary{arrows.meta}
\usetikzlibrary{decorations.pathmorphing}
\usetikzlibrary{decorations.markings}
\usetikzlibrary{shapes.geometric}
\usetikzlibrary{patterns}
\tikzset{
  snake it/.style={
    decorate, 
    decoration=snake,
    segment length=3
  }
}
\usepackage{xparse}
\usepackage{pdfpages} 
\usepackage{titlesec} 
\usepackage{fancyhdr} 
\usepackage{emptypage} 
\usepackage{chngcntr} 
\usepackage{etoolbox} 
\usepackage{dsfont} 

\def\sc{\textit{sc}}

\makeatletter
\def\moverlay{\mathpalette\mov@rlay}
\def\mov@rlay#1#2{\leavevmode\vtop{%
   \baselineskip\z@skip \lineskiplimit-\maxdimen
   \ialign{\hfil$\m@th#1##$\hfil\cr#2\crcr}}}
\newcommand{\charfusion}[3][\mathord]{
    #1{\ifx#1\mathop\vphantom{#2}\fi
        \mathpalette\mov@rlay{#2\cr#3}
      }
    \ifx#1\mathop\expandafter\displaylimits\fi}
\makeatother

\definecolor{DarkBlueGrey}{RGB}{76,94,107}
\definecolor{MediumBlueGrey}{RGB}{110,135,153}
\definecolor{LightBlueGrey}{RGB}{134,163,184}
\definecolor{WCOrange}{RGB}{242,146,29}
\definecolor{SCRed}{RGB}{179,48,48}
\definecolor{VertexColor}{RGB}{242,146,29}
\definecolor{GluonColor}{RGB}{255,172,172}
\definecolor{SEColor}{RGB}{134,163,184}
\definecolor{BGBox}{RGB}{255,254,230}
\definecolor{PlaneColor}{RGB}{230,230,230}
\definecolor{BlobColor}{RGB}{190,180,230}

\newcommand{\pd}{\partial}
\newcommand{\spd}{\slashed{\partial}}

\newcommand{\Li}{{\normalfont\text{Li}}}

\newcommand{\vev}[1]{\langle\, #1 \, \rangle}

\def\veps{\varepsilon}

\newcommand{\Psib}{\bar{\Psi}}

\newcommand{\id}{\mathds{1}}

\def\Nm{{\mathcal{N}}}
\def\Om{{\mathcal{O}}}

\def\Ads{{\mathds{A}}}

\def\Tds{{\mathds{T}}}

\usepackage{bbm}

\def\veps{\varepsilon}

\newcommand\psib{{\bar{\psi}}}

\newif\ifstartcompletesineup
\newif\ifendcompletesineup
\pgfkeys{
    /pgf/decoration/.cd,
    start up/.is if=startcompletesineup,
    start up=true,
    start up/.default=true,
    start down/.style={/pgf/decoration/start up=false},
    end up/.is if=endcompletesineup,
    end up=true,
    end up/.default=true,
    end down/.style={/pgf/decoration/end up=false}
}
\pgfdeclaredecoration{complete sines}{initial}
{
    \state{initial}[
        width=+0pt,
        next state=upsine,
        persistent precomputation={
            \ifstartcompletesineup
                \pgfkeys{/pgf/decoration automaton/next state=upsine}
                \ifendcompletesineup
                    \pgfmathsetmacro\matchinglength{
                        0.5*\pgfdecoratedinputsegmentlength / (ceil(0.5* \pgfdecoratedinputsegmentlength / \pgfdecorationsegmentlength) )
                    }
                \else
                    \pgfmathsetmacro\matchinglength{
                        0.5 * \pgfdecoratedinputsegmentlength / (ceil(0.5 * \pgfdecoratedinputsegmentlength / \pgfdecorationsegmentlength ) - 0.499)
                    }
                \fi
            \else
                \pgfkeys{/pgf/decoration automaton/next state=downsine}
                \ifendcompletesineup
                    \pgfmathsetmacro\matchinglength{
                        0.5* \pgfdecoratedinputsegmentlength / (ceil(0.5 * \pgfdecoratedinputsegmentlength / \pgfdecorationsegmentlength ) - 0.4999)
                    }
                \else
                    \pgfmathsetmacro\matchinglength{
                        0.5 * \pgfdecoratedinputsegmentlength / (ceil(0.5 * \pgfdecoratedinputsegmentlength / \pgfdecorationsegmentlength ) )
                    }
                \fi
            \fi
            \setlength{\pgfdecorationsegmentlength}{\matchinglength pt}
        }] {}
    \state{downsine}[width=\pgfdecorationsegmentlength,next state=upsine]{
        \pgfpathsine{\pgfpoint{0.5\pgfdecorationsegmentlength}{0.5\pgfdecorationsegmentamplitude}}
        \pgfpathcosine{\pgfpoint{0.5\pgfdecorationsegmentlength}{-0.5\pgfdecorationsegmentamplitude}}
    }
    \state{upsine}[width=\pgfdecorationsegmentlength,next state=downsine]{
        \pgfpathsine{\pgfpoint{0.5\pgfdecorationsegmentlength}{-0.5\pgfdecorationsegmentamplitude}}
        \pgfpathcosine{\pgfpoint{0.5\pgfdecorationsegmentlength}{0.5\pgfdecorationsegmentamplitude}}
}
    \state{final}{}
}

\tikzset{
corner/.style={line width=1pt,dashed,draw=black,dash pattern=on 6pt off 4pt},
scalar/.style={line width=1pt,draw=black},
gluon/.style={line width=1pt,decorate, draw=GluonColor,
    decoration={complete sines,aspect=0,amplitude=1.25mm,segment length=1.5mm,start up,end up}},
gluontwo/.style={line width=1pt,decorate, draw=GluonColor,
    decoration={complete sines,aspect=0,amplitude=.7mm,segment length=1mm,start up,end up}},
ghost/.style={line width=1pt,loosely dotted,draw=black},
wilson/.style={line width=2pt,draw=black},
 }
\NewDocumentCommand\semiloop{O{black}mmmO{}O{above}}
{%
\draw[#1] let \p1 = ($(#3)-(#2)$) in (#3) arc (#4:({#4+180}):({0.5*veclen(\x1,\y1)})node[midway, #6] {#5};)
}

\newcommand\x{.75}

\newcommand\vertexsize{.07}

\newcommand{\ScalarPropagator}{\begin{tikzpicture}[baseline={([yshift=-.5ex]current bounding box.center)}]
\draw[scalar] (0,.5) -- (1,.5);
\draw[fill=white] (0,.5) circle (.075);
\draw[fill=white] (1,.5) circle (.075);
\node[] at (0,.9) {\footnotesize $1$};
\node[] at (1,.9) {\footnotesize $2$};
\end{tikzpicture}}
\newcommand{\FermionPropagator}{\begin{tikzpicture}[baseline={([yshift=-.75ex]current bounding box.center)}]
\draw[scalar] (0,.5) -- (1,.5);
\draw[fill=white] (0,.5) circle (.075);
\draw[fill=white] (1,.5) circle (.075);
\draw[-Latex] (.62,.5)--(.63,.5);
\node[] at (0,.1) {\footnotesize \makebox[\widthof{$\smash{a}$}][c]{$\smash{a}$}};
\node[] at (0,.9) {\footnotesize $1$};
\node[] at (1,.1) {\footnotesize \makebox[\widthof{$\smash{a}$}][c]{$\smash{b}$}};
\node[] at (1,.9) {\footnotesize $2$};
\end{tikzpicture}}
\newcommand{\VertexFermionFermionScalar}{\begin{tikzpicture}[baseline={([yshift=-.35ex]current bounding box.center)}]
\draw[scalar] (0,.5) -- (.75,.5);
\draw[scalar] (.75,.5) -- (1.25,1);
\draw[-Latex] (1.05,.8)--(.95,.7);
\draw[scalar] (.75,.5) -- (1.25,0);
\draw[-Latex] (1,.25)--(1.1,.15);
\draw[fill=VertexColor,VertexColor] (.75,.5) circle (\vertexsize);
\node[anchor=west] at (1.3,1) {\footnotesize $a$};
\node[anchor=west] at (1.3,0) {\footnotesize $b$};
\end{tikzpicture}}
\newcommand{\VertexFourScalars}{\begin{tikzpicture}[baseline={([yshift=-.35ex]current bounding box.center)}]
\draw[scalar] (0,0) -- (1.25,1);
\draw[scalar] (0,1) -- (1.25,0);
\draw[fill=VertexColor,VertexColor] (.625,.5) circle (\vertexsize);
\node[anchor=west] at (1.3,1) {\phantom{\footnotesize $I$}};
\end{tikzpicture}}

\newcommand{\ScalarTreeLevel}{\begin{tikzpicture}[baseline={([yshift=-.5ex]current bounding box.center)}]
\draw[scalar] (0,0) -- (2,0);
\draw[fill=white] (0,0) circle (.075);
\draw[fill=white] (2,0) circle (.075);
\end{tikzpicture}}

\newcommand{\ScalarSelfEnergy}{\begin{tikzpicture}[baseline={([yshift=-.5ex]current bounding box.center)}]
\draw[scalar] (0,0) -- (2,0);
\draw[fill=white] (0,0) circle (.075);
\draw[fill=white] (2,0) circle (.075);
\draw[scalar,fill=white] (1,0) circle (.5);
\draw[-Latex] (1.05,.5) -- (1.15,.5);
\draw[-Latex] (1,-.5) -- (.9,-.5);
\draw[fill=VertexColor,VertexColor] (.5,0) circle (\vertexsize);
\draw[fill=VertexColor,VertexColor] (1.5,0) circle (\vertexsize);
\end{tikzpicture}}
\newcommand{\ScalarSunsetOne}{\begin{tikzpicture}[baseline={([yshift=-.5ex]current bounding box.center)}]
\draw[scalar] (0,0) -- (2,0);
\draw[fill=white] (0,0) circle (.075);
\draw[fill=white] (2,0) circle (.075);
\draw[scalar] (1,0) circle (.5);
\draw[fill=VertexColor,VertexColor] (.5,0) circle (\vertexsize);
\draw[fill=VertexColor,VertexColor] (1.5,0) circle (\vertexsize);
\end{tikzpicture}}
\newcommand{\ScalarSunsetTwo}{\begin{tikzpicture}[baseline={([yshift=-.5ex]current bounding box.center)}]
\draw[scalar] (0,0) -- (2,0);
\draw[fill=white] (0,0) circle (.075);
\draw[fill=white] (2,0) circle (.075);
\draw[scalar,fill=white] (1,0) circle (.5);
\draw[scalar] (1,-.5) -- (1,.5);
\draw[-Latex] (.65,.35) -- (.75,.45);
\draw[-Latex] (1.35,.365) -- (1.45,.265);
\draw[-Latex] (.65,-.36) -- (.55,-.26);
\draw[-Latex] (1.375,-.34) -- (1.275,-.44);
\draw[fill=VertexColor,VertexColor] (.5,0) circle (\vertexsize);
\draw[fill=VertexColor,VertexColor] (1.5,0) circle (\vertexsize);
\draw[fill=VertexColor,VertexColor] (1,.5) circle (\vertexsize);
\draw[fill=VertexColor,VertexColor] (1,-.5) circle (\vertexsize);
\end{tikzpicture}}
\newcommand{\ScalarDoubleSelfEnergyOne}{\begin{tikzpicture}[baseline={([yshift=-.5ex]current bounding box.center)}]
\draw[scalar] (0,0) -- (2,0);
\draw[fill=white] (0,0) circle (.075);
\draw[fill=white] (2,0) circle (.075);
\draw[scalar,fill=white] (.6,0) circle (.25);
\draw[scalar,fill=white] (1.4,0) circle (.25);
\draw[-Latex] (.65,.25) -- (0.75,.25);
\draw[-Latex] (.6,-.25) -- (.5,-.25);
\draw[-Latex] (1.45,.25) -- (1.55,.25);
\draw[-Latex] (1.4,-.25) -- (1.3,-.25);
\draw[fill=VertexColor,VertexColor] (.35,0) circle (\vertexsize);
\draw[fill=VertexColor,VertexColor] (.85,0) circle (\vertexsize);
\draw[fill=VertexColor,VertexColor] (1.15,0) circle (\vertexsize);
\draw[fill=VertexColor,VertexColor] (1.65,0) circle (\vertexsize);
\end{tikzpicture}}
\newcommand{\ScalarDoubleSelfEnergyTwo}{\begin{tikzpicture}[baseline={([yshift=-.5ex]current bounding box.center)}]
\draw[scalar] (0,0) -- (2,0);
\draw[fill=white] (0,0) circle (.075);
\draw[fill=white] (2,0) circle (.075);
\draw[scalar,fill=white] (1,0) circle (.5);
\draw[-Latex] (1.05,.5) -- (1.15,.5);
\draw[-Latex] (.65,-.36) -- (.55,-.26);
\draw[-Latex] (1.375,-.34) -- (1.275,-.44);
\draw[scalar,fill=white] (1,-.5) circle (.15);
\draw[-Latex] (1,-.36) -- (.9,-.36);
\draw[fill=VertexColor,VertexColor] (.852,-.4775) circle (\vertexsize);
\draw[fill=VertexColor,VertexColor] (1.148,-.4775) circle (\vertexsize);
\draw[fill=VertexColor,VertexColor] (.5,0) circle (\vertexsize);
\draw[fill=VertexColor,VertexColor] (1.5,0) circle (\vertexsize);
\end{tikzpicture}}

\newcommand{\PhiSqPhiSqTreeLevel}{\begin{tikzpicture}[baseline={([yshift=-.5ex]current bounding box.center)}]
\draw[scalar] (0,0) .. controls (1,.2) .. (2,0);
\draw[scalar] (0,0) .. controls (1,-.2) .. (2,0);
\draw[fill=white] (0,0) circle (.075);
\draw[fill=white] (2,0) circle (.075);
\end{tikzpicture}}
\newcommand{\PhiSqPhiSqSEOne}{\begin{tikzpicture}[baseline={([yshift=-.5ex]current bounding box.center)}]
\draw[scalar] (0,0) .. controls (1,.285) .. (2,0);
\draw[scalar] (0,0) .. controls (1,-.285) .. (2,0);
\draw[scalar,fill=white] (1,.2) circle (.2);
\draw[-Latex] (1,.39) -- (1.1,.39);
\draw[-Latex] (1,.01) -- (.9,.01);
\draw[fill=VertexColor,VertexColor] (.8,.199) circle (\vertexsize);
\draw[fill=VertexColor,VertexColor] (1.2,.199) circle (\vertexsize);
\draw[fill=white] (0,0) circle (.075);
\draw[fill=white] (2,0) circle (.075);
\end{tikzpicture}}
\newcommand{\PhiSqPhiSqSEOneOne}{\begin{tikzpicture}[baseline={([yshift=-.5ex]current bounding box.center)}]
\draw[scalar] (0,0) .. controls (1,.285) .. (2,0);
\draw[scalar] (0,0) .. controls (1,-.285) .. (2,0);
\draw[scalar,fill=white] (1,.2) circle (.15);
\draw[-Latex] (1,.34) -- (1.1,.34);
\draw[-Latex] (1,.06) -- (.9,.06);
\draw[scalar,fill=white] (1,-.2) circle (.15);
\draw[-Latex] (1,-.06) -- (1.1,-.06);
\draw[-Latex] (1,-.34) -- (.9,-.34);
\draw[fill=VertexColor,VertexColor] (.85,.205) circle (\vertexsize);
\draw[fill=VertexColor,VertexColor] (1.15,.205) circle (\vertexsize);
\draw[fill=VertexColor,VertexColor] (.85,-.205) circle (\vertexsize);
\draw[fill=VertexColor,VertexColor] (1.15,-.205) circle (\vertexsize);
\draw[fill=white] (0,0) circle (.075);
\draw[fill=white] (2,0) circle (.075);
\end{tikzpicture}}
\newcommand{\PhiSqPhiSqSETwo}{\begin{tikzpicture}[baseline={([yshift=-.5ex]current bounding box.center)}]
\draw[scalar] (0,0) .. controls (1,.285) .. (2,0);
\draw[scalar] (0,0) .. controls (1,-.285) .. (2,0);
\draw[fill=SEColor,SEColor] (1,.2) circle (.2);
\node[white] at (1,.2) {{\footnotesize $2$}};
\draw[fill=white] (0,0) circle (.075);
\draw[fill=white] (2,0) circle (.075);
\end{tikzpicture}}
\newcommand{\PhiSqPhiSqTwoCircles}{\begin{tikzpicture}[baseline={([yshift=-.5ex]current bounding box.center)}]
\draw[scalar] (.5,0) circle (.5);
\draw[scalar] (1.5,0) circle (.5);
\draw[fill=VertexColor,VertexColor] (1,0) circle (\vertexsize);
\draw[fill=white] (0,0) circle (.075);
\draw[fill=white] (2,0) circle (.075);
\end{tikzpicture}}
\newcommand{\PhiSqPhiSqTwoCirclesWithSEOne}{\begin{tikzpicture}[baseline={([yshift=-.5ex]current bounding box.center)}]
\draw[scalar] (.5,0) circle (.5);
\draw[scalar] (1.5,0) circle (.5);
\draw[scalar,fill=white] (.5,.5) circle (.15);
\draw[-Latex] (.5,.64) -- (.6,.64);
\draw[-Latex] (.5,.36) -- (.4,.36);
\draw[fill=VertexColor,VertexColor] (.3517,.4775) circle (\vertexsize);
\draw[fill=VertexColor,VertexColor] (.6483,.4775) circle (\vertexsize);
\draw[fill=VertexColor,VertexColor] (1,0) circle (\vertexsize);
\draw[fill=white] (0,0) circle (.075);
\draw[fill=white] (2,0) circle (.075);
\end{tikzpicture}}
\newcommand{\PhiSqPhiSqTwoCirclesWithSETwo}{\begin{tikzpicture}[baseline={([yshift=-.5ex]current bounding box.center)}]
\draw[scalar] (.5,0) circle (.5);
\draw[scalar] (1.5,0) circle (.5);
\draw[scalar,fill=white] (1.5,.5) circle (.15);
\draw[-Latex] (1.5,.64) -- (1.6,.64);
\draw[-Latex] (1.5,.36) -- (1.4,.36);
\draw[fill=VertexColor,VertexColor] (1.3517,.4775) circle (\vertexsize);
\draw[fill=VertexColor,VertexColor] (1.6483,.4775) circle (\vertexsize);
\draw[fill=VertexColor,VertexColor] (1,0) circle (\vertexsize);
\draw[fill=white] (0,0) circle (.075);
\draw[fill=white] (2,0) circle (.075);
\end{tikzpicture}}
\newcommand{\PhiSqPhiSqThreeCircles}{\begin{tikzpicture}[baseline={([yshift=-.5ex]current bounding box.center)}]
\draw[scalar] (.5,0) circle (.5);
\draw[scalar] (1.5,0) circle (.5);
\draw[scalar] (2.5,0) circle (.5);
\draw[fill=VertexColor,VertexColor] (1,0) circle (\vertexsize);
\draw[fill=VertexColor,VertexColor] (2,0) circle (\vertexsize);
\draw[fill=white] (0,0) circle (.075);
\draw[fill=white] (3,0) circle (.075);
\end{tikzpicture}}
\newcommand{\PhiSqPhiSqEye}{\begin{tikzpicture}[baseline={([yshift=-.5ex]current bounding box.center)}]
\draw[scalar] (1,0) circle (.375);
\draw[scalar] (0,0) .. controls (1,.5) .. (2,0);
\draw[scalar] (0,0) .. controls (1,-.5) .. (2,0);
\draw[fill=VertexColor,VertexColor] (1,.375) circle (\vertexsize);
\draw[fill=VertexColor,VertexColor] (1,-.375) circle (\vertexsize);
\draw[fill=white] (0,0) circle (.075);
\draw[fill=white] (2,0) circle (.075);
\end{tikzpicture}}
\newcommand{\PhiSqPhiSqFermionLoop}{\begin{tikzpicture}[baseline={([yshift=-.5ex]current bounding box.center)}]
\draw[scalar] (0,0) -- (.66,.33);
\draw[scalar] (0,0) -- (.66,-.33);
\draw[scalar] (2,0) -- (1.33,.33);
\draw[scalar] (2,0) -- (1.33,-.33);
\draw[scalar] (.66,.33) -- (.66,-.33) -- (1.33,-.33) -- (1.33,.33) -- (.66,.33);
\draw[-Latex] (1,.33) -- (.9,.33);
\draw[-Latex] (1,-.33) -- (1.1,-.33);
\draw[-Latex] (1.33,0) -- (1.33,.1);
\draw[-Latex] (.66,0) -- (.66,-.1);
\draw[fill=VertexColor,VertexColor] (.66,.33) circle (\vertexsize);
\draw[fill=VertexColor,VertexColor] (.66,-.33) circle (\vertexsize);
\draw[fill=VertexColor,VertexColor] (1.33,.33) circle (\vertexsize);
\draw[fill=VertexColor,VertexColor] (1.33,-.33) circle (\vertexsize);
\draw[fill=white] (0,0) circle (.075);
\draw[fill=white] (2,0) circle (.075);
\end{tikzpicture}}

\newcommand{\PhiPhiPhiSqTreeLevel}{\begin{tikzpicture}[baseline={([yshift=-.5ex]current bounding box.center)}]
\draw[scalar] (0,1) -- (1,.5);
\draw[scalar] (0,0) -- (1,.5);
\draw[fill=white] (0,1) circle (.075);
\draw[fill=white] (0,0) circle (.075);
\draw[fill=white] (1,.5) circle (.075);
\end{tikzpicture}}

\newcommand{\PhiPhiPhiSqSEOne}{\begin{tikzpicture}[baseline={([yshift=-.5ex]current bounding box.center)}]
\draw[scalar] (0,1) -- (1,.5);
\draw[scalar] (0,0) -- (1,.5);
\draw[scalar,fill=white] (.4,.8) circle (.18);
\draw[-Latex] (.2979,.6878) -- (.4318,.6209);
\draw[-Latex] (.5004,.9172) -- (.3665,.9842);
\draw[fill=VertexColor,VertexColor] (.239,.8805) circle (\vertexsize);
\draw[fill=VertexColor,VertexColor] (.561,.7195) circle (\vertexsize);
\draw[fill=white] (0,1) circle (.075);
\draw[fill=white] (0,0) circle (.075);
\draw[fill=white] (1,.5) circle (.075);
\end{tikzpicture}}

\newcommand{\PhiPhiPhiSqSETwo}{\begin{tikzpicture}[baseline={([yshift=-.5ex]current bounding box.center)}]
\draw[scalar] (0,1) -- (1,.5);
\draw[scalar] (0,0) -- (1,.5);
\draw[fill=SEColor,SEColor] (.4,.8) circle (.13);
\node[white] at (.4,.8) {{\footnotesize $2$}};
\draw[fill=white] (0,1) circle (.075);
\draw[fill=white] (0,0) circle (.075);
\draw[fill=white] (1,.5) circle (.075);
\end{tikzpicture}}

\newcommand{\PhiPhiPhiSqSEOneOne}{\begin{tikzpicture}[baseline={([yshift=-.5ex]current bounding box.center)}]
\draw[scalar] (0,1) -- (1,.5);
\draw[scalar] (0,0) -- (1,.5);
\draw[scalar,fill=white] (.4,.8) circle (.16);
\draw[scalar,fill=white] (.4,.2) circle (.16);
\draw[-Latex] (.3092,.7003) -- (.4283,.6408);
\draw[-Latex] (.4893,.9042) -- (.3702,.9637);
\draw[-Latex] (.3092,.2997) -- (.4283,.3592);
\draw[-Latex] (.4863,.1018) -- (.3673,.0423);
\draw[fill=VertexColor,VertexColor] (.257,.8715) circle (\vertexsize);
\draw[fill=VertexColor,VertexColor] (.543,.7285) circle (\vertexsize);
\draw[fill=VertexColor,VertexColor] (.257,.1285) circle (\vertexsize);
\draw[fill=VertexColor,VertexColor] (.543,.2715) circle (\vertexsize);
\draw[fill=white] (0,1) circle (.075);
\draw[fill=white] (0,0) circle (.075);
\draw[fill=white] (1,.5) circle (.075);
\end{tikzpicture}}

\newcommand{\PhiPhiPhiSqX}{\begin{tikzpicture}[baseline={([yshift=-.5ex]current bounding box.center)}]
\draw[scalar] (0,1) -- (.85,.5);
\draw[scalar] (0,0) -- (.85,.5);
\draw[scalar] (1.425,.5) circle (.575);
\draw[fill=VertexColor,VertexColor] (.85,.5) circle (\vertexsize);
\draw[fill=white] (0,1) circle (.075);
\draw[fill=white] (0,0) circle (.075);
\draw[fill=white] (2,.5) circle (.075);
\end{tikzpicture}}

\newcommand{\PhiPhiPhiSqXSEOne}{\begin{tikzpicture}[baseline={([yshift=-.5ex]current bounding box.center)}]
\draw[scalar] (0,1) -- (.85,.5);
\draw[scalar] (0,0) -- (.85,.5);
\draw[scalar] (1.425,.5) circle (.575);
\draw[scalar,fill=white] (.425,.75) circle (.14);
\draw[-Latex] (.3398,.6684) -- (.4402,.6093);
\draw[-Latex] (.5091,.8356) -- (.4088,.8947);
\draw[fill=VertexColor,VertexColor] (.305,.821) circle (\vertexsize);
\draw[fill=VertexColor,VertexColor] (.545,.679) circle (\vertexsize);
\draw[fill=VertexColor,VertexColor] (.85,.5) circle (\vertexsize);
\draw[fill=white] (0,1) circle (.075);
\draw[fill=white] (0,0) circle (.075);
\draw[fill=white] (2,.5) circle (.075);
\end{tikzpicture}}

\newcommand{\PhiPhiPhiSqXSETwo}{\begin{tikzpicture}[baseline={([yshift=-.5ex]current bounding box.center)}]
\draw[scalar] (0,1) -- (.85,.5);
\draw[scalar] (0,0) -- (.85,.5);
\draw[scalar] (1.425,.5) circle (.575);
\draw[scalar,fill=white] (1.425,1.075) circle (.14);
\draw[-Latex] (1.425,1.205) -- (1.525,1.205);
\draw[-Latex] (1.425,.945) -- (1.325,.945);
\draw[fill=VertexColor,VertexColor] (1.285,1.0577) circle (\vertexsize);
\draw[fill=VertexColor,VertexColor] (1.565,1.0577) circle (\vertexsize);
\draw[fill=VertexColor,VertexColor] (.85,.5) circle (\vertexsize);
\draw[fill=white] (0,1) circle (.075);
\draw[fill=white] (0,0) circle (.075);
\draw[fill=white] (2,.5) circle (.075);
\end{tikzpicture}}

\newcommand{\PhiPhiPhiSqHOne}{\begin{tikzpicture}[baseline={([yshift=-.5ex]current bounding box.center)}]
\draw[scalar] (0,1) -- (.6,.5);
\draw[scalar] (0,0) -- (.6,.5);
\draw[scalar] (.95,.5) circle (.35);
\draw[scalar] (1.65,.5) circle (.35);
\draw[fill=VertexColor,VertexColor] (.6,.5) circle (\vertexsize);
\draw[fill=VertexColor,VertexColor] (1.3,.5) circle (\vertexsize);
\draw[fill=white] (0,1) circle (.075);
\draw[fill=white] (0,0) circle (.075);
\draw[fill=white] (2,.5) circle (.075);
\end{tikzpicture}}

\newcommand{\PhiPhiPhiSqHTwo}{\begin{tikzpicture}[baseline={([yshift=-.5ex]current bounding box.center)}]
\draw[scalar] (0,1) -- (2,.5);
\draw[scalar] (0,0) -- (2,.5);
\draw[scalar] (1,.5) circle (.242536);
\draw[fill=VertexColor,VertexColor] (1.058824,.735294) circle (\vertexsize);
\draw[fill=VertexColor,VertexColor] (1.058824,.264706) circle (\vertexsize);
\draw[fill=white] (0,1) circle (.075);
\draw[fill=white] (0,0) circle (.075);
\draw[fill=white] (2,.5) circle (.075);
\end{tikzpicture}}

\newcommand{\PhiPhiPhiSqFermionLoop}{\begin{tikzpicture}[baseline={([yshift=-.5ex]current bounding box.center)}]
\draw[scalar] (0,.9) -- (.6,.9);
\draw[scalar] (0,.1) -- (.6,.1);
\draw[scalar] (2,.5) -- (1.4,.9);
\draw[scalar] (2,.5) -- (1.4,.1);
\draw[scalar] (.6,.9) -- (1.4,.9) -- (1.4,.1) -- (.6,.1) -- (.6,.9);
\draw[-Latex] (1,.9) -- (.9,.9);
\draw[-Latex] (1,.1) -- (1.1,.1);
\draw[-Latex] (.6,.5) -- (.6,.4);
\draw[-Latex] (1.4,.5) -- (1.4,.6);
\draw[fill=VertexColor,VertexColor] (.6,.9) circle (\vertexsize);
\draw[fill=VertexColor,VertexColor] (.6,.1) circle (\vertexsize);
\draw[fill=VertexColor,VertexColor] (1.4,.9) circle (\vertexsize);
\draw[fill=VertexColor,VertexColor] (1.4,.1) circle (\vertexsize);
\draw[fill=white] (0,.9) circle (.075);
\draw[fill=white] (0,.1) circle (.075);
\draw[fill=white] (2,.5) circle (.075);
\end{tikzpicture}}

\newcommand{\PhiPhiPhiSqFermionLoopAlternating}{\begin{tikzpicture}[baseline={([yshift=-.5ex]current bounding box.center)}]
\draw[scalar] (0,.9) -- (.6,.9);
\draw[scalar] (0,.1) -- (.6,.1);
\draw[scalar] (2,.5) -- (1.4,.9);
\draw[scalar] (2,.5) -- (1.4,.1);
\draw[scalar] (.6,.9) -- (1.4,.9) -- (.6,.1) -- (1.4,.1) -- (.6,.9);
\draw[fill=white,white] (1,.5) circle (.07);
\draw[scalar] (.6,.9) -- (1.4,.1);
\draw[-Latex] (.88,.9) -- (1,.9);
\draw[-Latex] (1.23,.73) -- (1.15,.65);
\draw[-Latex] (.88,.1) -- (1,.1);
\draw[-Latex] (1.23,.27) -- (1.15,.35);
\draw[fill=VertexColor,VertexColor] (.6,.9) circle (\vertexsize);
\draw[fill=VertexColor,VertexColor] (.6,.1) circle (\vertexsize);
\draw[fill=VertexColor,VertexColor] (1.4,.9) circle (\vertexsize);
\draw[fill=VertexColor,VertexColor] (1.4,.1) circle (\vertexsize);
\draw[fill=white] (0,.9) circle (.075);
\draw[fill=white] (0,.1) circle (.075);
\draw[fill=white] (2,.5) circle (.075);
\end{tikzpicture}}

\newcommand{\FermionTreeLevel}{\begin{tikzpicture}[baseline={([yshift=-.5ex]current bounding box.center)}]
\draw[scalar] (0,0) -- (2,0);
\draw[fill=white] (0,0) circle (.075);
\draw[fill=white] (2,0) circle (.075);
\draw[-Latex] (1,0) -- (.9,0);
\end{tikzpicture}}

\newcommand{\FermionSelfEnergy}{\begin{tikzpicture}[baseline={([yshift=-.5ex]current bounding box.center)}]
\draw[scalar] (0,0) -- (2,0);
\draw[fill=white] (0,0) circle (.075);
\draw[fill=white] (2,0) circle (.075);
\draw[scalar,fill=white] (1,0) circle (.5);
\draw[-Latex] (.225,0) -- (.125,0);
\draw[-Latex] (.225+1.5,0) -- (.125+1.5,0);
\draw[-Latex] (1,.5) -- (.9,.5);
\draw[fill=VertexColor,VertexColor] (.5,0) circle (\vertexsize);
\draw[fill=VertexColor,VertexColor] (1.5,0) circle (\vertexsize);
\end{tikzpicture}}

\newcommand{\YukawaVertexTreeLevel}{\begin{tikzpicture}[baseline={([yshift=-.35ex]current bounding box.center)}]
\draw[scalar] (0,.5) -- (.75,.5);
\draw[scalar] (.75,.5) -- (1.25,1);
\draw[-Latex] (1.05,.8)--(.95,.7);
\draw[scalar] (.75,.5) -- (1.25,0);
\draw[-Latex] (1,.25)--(1.1,.15);
\draw[fill=VertexColor,VertexColor] (.75,.5) circle (\vertexsize);
\draw[fill=white] (0,.5) circle (.075);
\draw[fill=white] (1.25,1) circle (.075);
\draw[fill=white] (1.25,0) circle (.075);
\end{tikzpicture}}
\newcommand{\YukawaVertexSEOne}{\begin{tikzpicture}[baseline={([yshift=-.35ex]current bounding box.center)}]
\draw[scalar] (0,.5) -- (.75,.5);
\draw[scalar] (.75,.5) -- (1.25,1);
\draw[-Latex] (1.05,.8)--(.95,.7);
\draw[scalar] (.75,.5) -- (1.25,0);
\draw[-Latex] (1,.25)--(1.1,.15);
\draw[scalar,fill=white] (.375,.5) circle (.15);
\draw[-Latex] (.425,.65) -- (.475,.65);
\draw[-Latex] (.325,.35) -- (.275,.35);
\draw[fill=VertexColor,VertexColor] (.225,.5) circle (\vertexsize);
\draw[fill=VertexColor,VertexColor] (.525,.5) circle (\vertexsize);
\draw[fill=VertexColor,VertexColor] (.75,.5) circle (\vertexsize);
\draw[fill=white] (0,.5) circle (.075);
\draw[fill=white] (1.25,1) circle (.075);
\draw[fill=white] (1.25,0) circle (.075);
\end{tikzpicture}}
\newcommand{\YukawaVertexSETwo}{\begin{tikzpicture}[baseline={([yshift=-.35ex]current bounding box.center)}]
\draw[scalar] (0,.5) -- (.75,.5);
\draw[scalar] (.75,.5) -- (1.25,1);
\draw[scalar] (.75,.5) -- (1.25,0);
\draw[-Latex] (1,.25)--(1.1,.15);
\draw[scalar,fill=white] (1,.75) circle (.15);
\draw[-Latex] (1.15,.7) -- (1.05,.6);
\draw[fill=VertexColor,VertexColor] (.893934,.643934) circle (\vertexsize);
\draw[fill=VertexColor,VertexColor] (1.106066,.856066) circle (\vertexsize);
\draw[fill=VertexColor,VertexColor] (.75,.5) circle (\vertexsize);
\draw[fill=white] (0,.5) circle (.075);
\draw[fill=white] (1.25,1) circle (.075);
\draw[fill=white] (1.25,0) circle (.075);
\end{tikzpicture}}
\newcommand{\YukawaVertexSEThree}{\begin{tikzpicture}[baseline={([yshift=-.35ex]current bounding box.center)}]
\draw[scalar] (0,.5) -- (.75,.5);
\draw[scalar] (.75,.5) -- (1.25,1);
\draw[-Latex] (1.05,.8)--(.95,.7);
\draw[scalar] (.75,.5) -- (1.25,0);
\draw[scalar,fill=white] (1,.25) circle (.15);
\draw[-Latex] (1.05,.4) -- (1.15,.3);
\draw[fill=VertexColor,VertexColor] (.893934,.356066) circle (\vertexsize);
\draw[fill=VertexColor,VertexColor] (1.106066,.143934) circle (\vertexsize);
\draw[fill=VertexColor,VertexColor] (.75,.5) circle (\vertexsize);
\draw[fill=white] (0,.5) circle (.075);
\draw[fill=white] (1.25,1) circle (.075);
\draw[fill=white] (1.25,0) circle (.075);
\end{tikzpicture}}

\newcommand{\YukawaVertexCorrection}{\begin{tikzpicture}[baseline={([yshift=-.35ex]current bounding box.center)}]
\draw[scalar] (0,.5) -- (.35,.5);
\draw[scalar] (.35,.5) -- (1.25,1);
\draw[-Latex] (1.025,.8+.07)--(.925,.75+.07);
\draw[-Latex] (1.05-.47,.8-.175)--(.95-.47,.75-.175);
\draw[scalar] (.35,.5) -- (1.25,0);
\draw[-Latex] (1.02,.25-.12)--(1.12,.2-.12);
\draw[-Latex] (1-.4,.25+.1125)--(1.1-.4,.2+.1125);
\draw[scalar] (.35+.45,.25) -- (.35+.45,.75);
\draw[fill=VertexColor,VertexColor] (.35,.5) circle (\vertexsize);
\draw[fill=VertexColor,VertexColor] (.35+.45,.25) circle (\vertexsize);
\draw[fill=VertexColor,VertexColor] (.35+.45,.75) circle (\vertexsize);
\draw[fill=white] (0,.5) circle (.075);
\draw[fill=white] (1.25,1) circle (.075);
\draw[fill=white] (1.25,0) circle (.075);
\end{tikzpicture}}

\newcommand{\PhiPhiPhiPhiX}{\begin{tikzpicture}[baseline={([yshift=-.5ex]current bounding box.center)}]
\draw[scalar] (0,0) -- (1,1);
\draw[scalar] (0,1) -- (1,0);
\draw[fill=VertexColor,VertexColor] (.5,.5) circle (\vertexsize);
\draw[fill=white] (0,0) circle (.075);
\draw[fill=white] (1,0) circle (.075);
\draw[fill=white] (0,1) circle (.075);
\draw[fill=white] (1,1) circle (.075);
\end{tikzpicture}}
\newcommand{\PhiPhiPhiPhiXSEOne}{\begin{tikzpicture}[baseline={([yshift=-.5ex]current bounding box.center)}]
\draw[scalar] (0,0) -- (1,1);
\draw[scalar] (0,1) -- (1,0);
\draw[fill=VertexColor,VertexColor] (.5,.5) circle (\vertexsize);
\draw[scalar,fill=white] (.25,.75) circle (.15);
\draw[-Latex] (.125,.68) -- (.225,.58);
\draw[-Latex] (.375,.825) -- (.275,.925);
\draw[fill=VertexColor,VertexColor] (.143934,.856066) circle (\vertexsize);
\draw[fill=VertexColor,VertexColor] (.356066,.643934) circle (\vertexsize);
\draw[fill=white] (0,0) circle (.075);
\draw[fill=white] (1,0) circle (.075);
\draw[fill=white] (0,1) circle (.075);
\draw[fill=white] (1,1) circle (.075);
\end{tikzpicture}}
\newcommand{\PhiPhiPhiPhiXSETwo}{\begin{tikzpicture}[baseline={([yshift=-.5ex]current bounding box.center)}]
\draw[scalar] (0,0) -- (1,1);
\draw[scalar] (0,1) -- (1,0);
\draw[fill=VertexColor,VertexColor] (.5,.5) circle (\vertexsize);
\draw[scalar,fill=white] (.25,.25) circle (.15);
\draw[-Latex] (.125,.32) -- (.225,.42);
\draw[-Latex] (.37,.18) -- (.27,.08);
\draw[fill=VertexColor,VertexColor] (.143934,.143934) circle (\vertexsize);
\draw[fill=VertexColor,VertexColor] (.356066,.356066) circle (\vertexsize);
\draw[fill=white] (0,0) circle (.075);
\draw[fill=white] (1,0) circle (.075);
\draw[fill=white] (0,1) circle (.075);
\draw[fill=white] (1,1) circle (.075);
\end{tikzpicture}}
\newcommand{\PhiPhiPhiPhiXSEThree}{\begin{tikzpicture}[baseline={([yshift=-.5ex]current bounding box.center)}]
\draw[scalar] (0,0) -- (1,1);
\draw[scalar] (0,1) -- (1,0);
\draw[fill=VertexColor,VertexColor] (.5,.5) circle (\vertexsize);
\draw[scalar,fill=white] (.75,.75) circle (.15);
\draw[-Latex] (.625,.82) -- (.725,.92);
\draw[-Latex] (.88,.68) -- (.78,.58);
\draw[fill=VertexColor,VertexColor] (.643934,.643934) circle (\vertexsize);
\draw[fill=VertexColor,VertexColor] (.856066,.856066) circle (\vertexsize);
\draw[fill=white] (0,0) circle (.075);
\draw[fill=white] (1,0) circle (.075);
\draw[fill=white] (0,1) circle (.075);
\draw[fill=white] (1,1) circle (.075);
\end{tikzpicture}}
\newcommand{\PhiPhiPhiPhiXSEFour}{\begin{tikzpicture}[baseline={([yshift=-.5ex]current bounding box.center)}]
\draw[scalar] (0,0) -- (1,1);
\draw[scalar] (0,1) -- (1,0);
\draw[fill=VertexColor,VertexColor] (.5,.5) circle (\vertexsize);
\draw[scalar,fill=white] (.75,.25) circle (.15);
\draw[-Latex] (.625,.17) -- (.725,.07);
\draw[-Latex] (.875,.325) -- (.775,.425);
\draw[fill=VertexColor,VertexColor] (.643934,.356066) circle (\vertexsize);
\draw[fill=VertexColor,VertexColor] (.856066,.143934) circle (\vertexsize);
\draw[fill=white] (0,0) circle (.075);
\draw[fill=white] (1,0) circle (.075);
\draw[fill=white] (0,1) circle (.075);
\draw[fill=white] (1,1) circle (.075);
\end{tikzpicture}}
\newcommand{\PhiPhiPhiPhiHOne}{\begin{tikzpicture}[baseline={([yshift=-.5ex]current bounding box.center)}]
\draw[scalar] (0,0) -- (0,1);
\draw[scalar] (1,0) -- (1,1);
\draw[scalar] (0,.5) .. controls (.5,.5+.15) .. (1,.5);
\draw[scalar] (0,.5) .. controls (.5,.5-.15) .. (1,.5);
\draw[fill=VertexColor,VertexColor] (0,.5) circle (\vertexsize);
\draw[fill=VertexColor,VertexColor] (1,.5) circle (\vertexsize);
\draw[fill=white] (0,0) circle (.075);
\draw[fill=white] (1,0) circle (.075);
\draw[fill=white] (0,1) circle (.075);
\draw[fill=white] (1,1) circle (.075);
\end{tikzpicture}}
\newcommand{\PhiPhiPhiPhiHTwo}{\begin{tikzpicture}[baseline={([yshift=-.5ex]current bounding box.center)}]
\draw[scalar] (0,0) -- (1,0);
\draw[scalar] (0,1) -- (1,1);
\draw[scalar] (.5,0) .. controls (.5+.15,.5) .. (.5,1);
\draw[scalar] (.5,0) .. controls (.5-.15,.5) .. (.5,1);
\draw[fill=VertexColor,VertexColor] (.5,0) circle (\vertexsize);
\draw[fill=VertexColor,VertexColor] (.5,1) circle (\vertexsize);
\draw[fill=white] (0,0) circle (.075);
\draw[fill=white] (1,0) circle (.075);
\draw[fill=white] (0,1) circle (.075);
\draw[fill=white] (1,1) circle (.075);
\end{tikzpicture}}
\newcommand{\PhiPhiPhiPhiHThree}{\begin{tikzpicture}[baseline={([yshift=-.5ex]current bounding box.center)}]
\draw[scalar] (0,0) -- (1,1);
\draw[white,fill=white] (.5,.5) circle (.1);
\draw[scalar] (0,1) -- (1,0);
\draw[scalar] (.8,.2) .. controls (.8+.1,.5) .. (.8,.8);
\draw[scalar] (.8,.2) .. controls (.8-.1,.5) .. (.8,.8);
\draw[fill=VertexColor,VertexColor] (.8,.2) circle (\vertexsize);
\draw[fill=VertexColor,VertexColor] (.8,.8) circle (\vertexsize);
\draw[fill=white] (0,0) circle (.075);
\draw[fill=white] (1,0) circle (.075);
\draw[fill=white] (0,1) circle (.075);
\draw[fill=white] (1,1) circle (.075);
\end{tikzpicture}}
\newcommand{\PhiPhiPhiPhiFermionLoop}{\begin{tikzpicture}[baseline={([yshift=-.5ex]current bounding box.center)}]
\draw[scalar] (0,0) -- (1,1);
\draw[scalar] (0,1) -- (1,0);
\draw[scalar,fill=white] (.25,.25) -- (.75,.25) -- (.75,.75) -- (.25,.75) -- (.25,.25);
\draw[-Latex] (.5,.75) -- (.4,.75);
\draw[-Latex] (.5,.25) -- (.6,.25);
\draw[-Latex] (.25,.5) -- (.25,.4);
\draw[-Latex] (.75,.5) -- (.75,.6);
\draw[fill=VertexColor,VertexColor] (.25,.25) circle (\vertexsize);
\draw[fill=VertexColor,VertexColor] (.25,.75) circle (\vertexsize);
\draw[fill=VertexColor,VertexColor] (.75,.25) circle (\vertexsize);
\draw[fill=VertexColor,VertexColor] (.75,.75) circle (\vertexsize);
\draw[fill=white] (0,0) circle (.075);
\draw[fill=white] (1,0) circle (.075);
\draw[fill=white] (0,1) circle (.075);
\draw[fill=white] (1,1) circle (.075);
\end{tikzpicture}}

\newcommand{\YIntegral}{\begin{tikzpicture}[baseline={([yshift=-.45ex]current bounding box.center)}]
\draw[scalar] (0,.5) -- (.75,.5);
\draw[scalar] (.75,.5) -- (1.25,1);
\draw[scalar] (.75,.5) -- (1.25,0);
\draw[fill=VertexColor,VertexColor] (.75,.5) circle (\vertexsize);
\draw[fill=white] (0,.5) circle (.075);
\draw[fill=white] (1.25,1) circle (.075);
\draw[fill=white] (1.25,0) circle (.075);
\end{tikzpicture}}

\newcommand{\KiteIntegral}{\begin{tikzpicture}[baseline={([yshift=-.35ex]current bounding box.center)}]
\draw[scalar] (0,0) -- (2,0);
\draw[scalar] (.5,0) -- (1,1);
\draw[scalar] (.5,0) -- (1,-1);
\draw[scalar] (1.5,0) -- (1,1);
\draw[scalar] (1.5,0) -- (1,-1);
\draw[ghost] (1,-1) -- (1,1);
\draw[fill=VertexColor,VertexColor] (.5,0) circle (\vertexsize);
\draw[fill=VertexColor,VertexColor] (1.5,0) circle (\vertexsize);
\draw[fill=white] (0,0) circle (.075);
\draw[fill=white] (2,0) circle (.075);
\draw[fill=white] (1,1) circle (.075);
\draw[fill=white] (1,-1) circle (.075);
\node[] at (-.3,0) {{\footnotesize $1$}};
\node[] at (2.3,0) {{\footnotesize $3$}};
\node[] at (1,1.3) {{\footnotesize $2$}};
\node[] at (1,-1.3) {{\footnotesize $4$}};
\end{tikzpicture}}
\newcommand{\HOneTwoOneThree}{\begin{tikzpicture}[baseline={([yshift=-3ex]current bounding box.center)}]
\draw[scalar] (0,0) -- (2,0);
\draw[scalar] (.5,0) -- (1,1);
\draw[scalar] (1.5,0) -- (1,1);
\draw[fill=VertexColor,VertexColor] (.5,0) circle (\vertexsize);
\draw[fill=VertexColor,VertexColor] (1.5,0) circle (\vertexsize);
\draw[fill=white] (0,0) circle (.075);
\draw[fill=white] (2,0) circle (.075);
\draw[fill=white] (1,1) circle (.075);
\node[] at (-.3,0) {{\footnotesize $2$}};
\node[] at (2.3,0) {{\footnotesize $3$}};
\node[] at (1,1.3) {{\footnotesize $1$}};
\end{tikzpicture}}

\newcommand{\HOneTwoThreeThree}{\scalebox{\x}{\begin{tikzpicture}[baseline={([yshift=-.55ex]current bounding box.center)}]
\draw[scalar] (.5,1) -- (1,.5);
\draw[scalar] (.5,0) -- (1,.5);
\draw[scalar] (1,.5) -- (1.75,.5);
\draw[scalar] (1.5+.75,.5) circle (.5);
\draw[fill=white] (.5,1) circle (.075);
\draw[fill=white] (.5,0) circle (.075);
\draw[fill=white] (2+.75,.5) circle (.075);
\draw[fill=VertexColor,VertexColor] (1.75,.5) circle (\vertexsize);
\draw[fill=VertexColor,VertexColor] (1,.5) circle (\vertexsize);
\end{tikzpicture}}}

\newcommand{\DiagramOne}{\begin{tikzpicture}[baseline={([yshift=-.5ex]current bounding box.center)}]
\draw[scalar] (0,0) -- (2,0);
\draw[scalar] (1,0) -- (1,1);
\draw[scalar] (0,1) -- (2,1);
\draw[-Latex] (.55,0) -- (.65,0);
\draw[-Latex] (.5,1) -- (.4,1);
\draw[-Latex] (1,.5) -- (1,.6);
\draw[fill=white] (0,0) circle (.075);
\draw[fill=white] (2,0) circle (.075);
\draw[fill=white] (0,1) circle (.075);
\draw[fill=white] (2,1) circle (.075);
\draw[fill=VertexColor,VertexColor] (1,0) circle (\vertexsize);
\draw[fill=VertexColor,VertexColor] (1,1) circle (\vertexsize);
\node[] at (-.25,1) {\footnotesize $1$};
\node[] at (-.25,0) {\footnotesize $2$};
\node[] at (2.25,0) {\footnotesize $3$};
\node[] at (2.25,1) {\footnotesize $4$};
\end{tikzpicture}}

\newcommand{\DiagramSEOne}{\begin{tikzpicture}[baseline={([yshift=-.5ex]current bounding box.center)}]
\draw[scalar] (0,0) -- (2,0);
\draw[scalar] (1,0) -- (1,1);
\draw[scalar] (0,1) -- (2,1);
\draw[-Latex] (.55,0) -- (.65,0);
\draw[-Latex] (.5,1) -- (.4,1);
\draw[-Latex] (1,.5) -- (1,.6);
\draw[scalar,fill=white] (1.5,1) circle (.15);
\draw[-Latex] (1.5,1.14) -- (1.6,1.14);
\draw[-Latex] (1.5,.86) -- (1.4,.86);
\draw[fill=VertexColor,VertexColor] (1.35,1) circle (\vertexsize);
\draw[fill=VertexColor,VertexColor] (1.65,1) circle (\vertexsize);
\draw[fill=white] (0,0) circle (.075);
\draw[fill=white] (2,0) circle (.075);
\draw[fill=white] (0,1) circle (.075);
\draw[fill=white] (2,1) circle (.075);
\draw[fill=VertexColor,VertexColor] (1,0) circle (\vertexsize);
\draw[fill=VertexColor,VertexColor] (1,1) circle (\vertexsize);
\node[] at (-.25,1) {\footnotesize $1$};
\node[] at (-.25,0) {\footnotesize $2$};
\node[] at (2.25,0) {\footnotesize $3$};
\node[] at (2.25,1) {\footnotesize $4$};
\end{tikzpicture}}

\newcommand{\DiagramSETwo}{\begin{tikzpicture}[baseline={([yshift=-.5ex]current bounding box.center)}]
\draw[scalar] (0,0) -- (2,0);
\draw[scalar] (1,0) -- (1,1);
\draw[scalar] (0,1) -- (2,1);
\draw[-Latex] (.55,0) -- (.65,0);
\draw[-Latex] (.5,1) -- (.4,1);
\draw[-Latex] (1,.5) -- (1,.6);
\draw[scalar,fill=white] (1.5,0) circle (.15);
\draw[-Latex] (1.5,.14) -- (1.6,.14);
\draw[-Latex] (1.5,-.14) -- (1.4,-.14);
\draw[fill=VertexColor,VertexColor] (1.35,0) circle (\vertexsize);
\draw[fill=VertexColor,VertexColor] (1.65,0) circle (\vertexsize);
\draw[fill=white] (0,0) circle (.075);
\draw[fill=white] (2,0) circle (.075);
\draw[fill=white] (0,1) circle (.075);
\draw[fill=white] (2,1) circle (.075);
\draw[fill=VertexColor,VertexColor] (1,0) circle (\vertexsize);
\draw[fill=VertexColor,VertexColor] (1,1) circle (\vertexsize);
\node[] at (-.25,1) {\footnotesize $1$};
\node[] at (-.25,0) {\footnotesize $2$};
\node[] at (2.25,0) {\footnotesize $3$};
\node[] at (2.25,1) {\footnotesize $4$};
\end{tikzpicture}}

\newcommand{\DiagramSEThree}{\begin{tikzpicture}[baseline={([yshift=-.5ex]current bounding box.center)}]
\draw[scalar] (0,0) -- (2,0);
\draw[scalar] (1,0) -- (1,1);
\draw[scalar] (0,1) -- (2,1);
\draw[-Latex] (.55,0) -- (.65,0);
\draw[-Latex] (.20,1) -- (.10,1);
\draw[-Latex] (.84,1) -- (.74,1);
\draw[-Latex] (1,.5) -- (1,.6);
\draw[scalar,fill=white] (.5,1) circle (.15);
\draw[-Latex] (.5,1.14) -- (.4,1.14);
\draw[fill=VertexColor,VertexColor] (.35,1) circle (\vertexsize);
\draw[fill=VertexColor,VertexColor] (.65,1) circle (\vertexsize);
\draw[fill=white] (0,0) circle (.075);
\draw[fill=white] (2,0) circle (.075);
\draw[fill=white] (0,1) circle (.075);
\draw[fill=white] (2,1) circle (.075);
\draw[fill=VertexColor,VertexColor] (1,0) circle (\vertexsize);
\draw[fill=VertexColor,VertexColor] (1,1) circle (\vertexsize);
\node[] at (-.25,1) {\footnotesize $1$};
\node[] at (-.25,0) {\footnotesize $2$};
\node[] at (2.25,0) {\footnotesize $3$};
\node[] at (2.25,1) {\footnotesize $4$};
\end{tikzpicture}}

\newcommand{\DiagramSEFour}{\begin{tikzpicture}[baseline={([yshift=-.5ex]current bounding box.center)}]
\draw[scalar] (0,0) -- (2,0);
\draw[scalar] (1,0) -- (1,1);
\draw[scalar] (0,1) -- (2,1);
\draw[-Latex] (.16,0) -- (.26,0);
\draw[-Latex] (.81,0) -- (.91,0);
\draw[-Latex] (.5,1) -- (.4,1);
\draw[-Latex] (1,.5) -- (1,.6);
\draw[scalar,fill=white] (.5,0) circle (.15);
\draw[-Latex] (.5,-.14) -- (.6,-.14);
\draw[fill=VertexColor,VertexColor] (.35,0) circle (\vertexsize);
\draw[fill=VertexColor,VertexColor] (.65,0) circle (\vertexsize);
\draw[fill=white] (0,0) circle (.075);
\draw[fill=white] (2,0) circle (.075);
\draw[fill=white] (0,1) circle (.075);
\draw[fill=white] (2,1) circle (.075);
\draw[fill=VertexColor,VertexColor] (1,0) circle (\vertexsize);
\draw[fill=VertexColor,VertexColor] (1,1) circle (\vertexsize);
\node[] at (-.25,1) {\footnotesize $1$};
\node[] at (-.25,0) {\footnotesize $2$};
\node[] at (2.25,0) {\footnotesize $3$};
\node[] at (2.25,1) {\footnotesize $4$};
\end{tikzpicture}}

\newcommand{\DiagramSEFive}{\begin{tikzpicture}[baseline={([yshift=-.5ex]current bounding box.center)}]
\draw[scalar] (0,0) -- (2,0);
\draw[scalar] (1,0) -- (1,1);
\draw[scalar] (0,1) -- (2,1);
\draw[-Latex] (.55,0) -- (.65,0);
\draw[-Latex] (.5,1) -- (.4,1);
\draw[-Latex] (1,.16) -- (1,.26);
\draw[-Latex] (1,.81) -- (1,.91);
\draw[scalar,fill=white] (1,.5) circle (.15);
\draw[-Latex] (1.14,.5) -- (1.14,.6);
\draw[fill=VertexColor,VertexColor] (1,.35) circle (\vertexsize);
\draw[fill=VertexColor,VertexColor] (1,.65) circle (\vertexsize);
\draw[fill=white] (0,0) circle (.075);
\draw[fill=white] (2,0) circle (.075);
\draw[fill=white] (0,1) circle (.075);
\draw[fill=white] (2,1) circle (.075);
\draw[fill=VertexColor,VertexColor] (1,0) circle (\vertexsize);
\draw[fill=VertexColor,VertexColor] (1,1) circle (\vertexsize);
\node[] at (-.25,1) {\footnotesize $1$};
\node[] at (-.25,0) {\footnotesize $2$};
\node[] at (2.25,0) {\footnotesize $3$};
\node[] at (2.25,1) {\footnotesize $4$};
\end{tikzpicture}}

\newcommand{\DiagramThree}{\begin{tikzpicture}[baseline={([yshift=-.5ex]current bounding box.center)}]
\draw[scalar] (0,0) -- (1,0);
\draw[scalar] (1,0) -- (1,1);
\draw[scalar] (0,1) -- (1,1);
\draw[scalar] (1,0) -- (2,1);
\draw[scalar] (1,1) -- (2,0);
\draw[-Latex] (.55,0) -- (.65,0);
\draw[-Latex] (.5,1) -- (.4,1);
\draw[-Latex] (1,.5) -- (1,.6);
\draw[fill=white] (0,0) circle (.075);
\draw[fill=white] (2,0) circle (.075);
\draw[fill=white] (0,1) circle (.075);
\draw[fill=white] (2,1) circle (.075);
\draw[fill=VertexColor,VertexColor] (1,0) circle (\vertexsize);
\draw[fill=VertexColor,VertexColor] (1,1) circle (\vertexsize);
\draw[fill=VertexColor,VertexColor] (1.5,.5) circle (\vertexsize);
\node[] at (-.25,1) {\footnotesize $1$};
\node[] at (-.25,0) {\footnotesize $2$};
\node[] at (2.25,0) {\footnotesize $3$};
\node[] at (2.25,1) {\footnotesize $4$};
\end{tikzpicture}}

\newcommand{\DiagramFour}{\begin{tikzpicture}[baseline={([yshift=-.5ex]current bounding box.center)}]
\draw[scalar] (0,0) -- (2,0);
\draw[scalar] (.66,0) -- (.66,1);
\draw[scalar] (1.33,0) -- (1.33,1);
\draw[scalar] (0,1) -- (2,1);
\draw[-Latex] (.375,0) -- (.475,0);
\draw[-Latex] (.325,1) -- (.225,1);
\draw[-Latex] (.375+.66,0) -- (.475+.66,0);
\draw[-Latex] (.325+.66,1) -- (.225+.66,1);
\draw[-Latex] (1.33,.5) -- (1.33,.6);
\draw[fill=white] (0,0) circle (.075);
\draw[fill=white] (2,0) circle (.075);
\draw[fill=white] (0,1) circle (.075);
\draw[fill=white] (2,1) circle (.075);
\draw[fill=VertexColor,VertexColor] (.66,0) circle (\vertexsize);
\draw[fill=VertexColor,VertexColor] (.66,1) circle (\vertexsize);
\draw[fill=VertexColor,VertexColor] (1.33,0) circle (\vertexsize);
\draw[fill=VertexColor,VertexColor] (1.33,1) circle (\vertexsize);
\node[] at (-.25,1) {\footnotesize $1$};
\node[] at (-.25,0) {\footnotesize $2$};
\node[] at (2.25,0) {\footnotesize $3$};
\node[] at (2.25,1) {\footnotesize $4$};
\end{tikzpicture}}

\newcommand{\DiagramSix}{\begin{tikzpicture}[baseline={([yshift=-.5ex]current bounding box.center)}]
\draw[scalar] (0,0) -- (2,0);
\draw[scalar] (1,0) -- (1,.5);
\draw[scalar] (0,1) -- (2,1);
\draw[-Latex] (.55,0) -- (.65,0);
\draw[-Latex] (.5,1) -- (.4,1);
\draw[-Latex] (1,.24) -- (1,.34);
\draw[scalar] (.7,1) -- (1,.5) -- (1.3,1);
\draw[-Latex] (1.03,1) -- (.93,1);
\draw[-Latex] (1.135,.725) -- (1.195,.825);
\draw[fill=VertexColor,VertexColor] (.7,1) circle (\vertexsize);
\draw[fill=VertexColor,VertexColor] (1,.5) circle (\vertexsize);
\draw[fill=VertexColor,VertexColor] (1.3,1) circle (\vertexsize);
\draw[fill=white] (0,0) circle (.075);
\draw[fill=white] (2,0) circle (.075);
\draw[fill=white] (0,1) circle (.075);
\draw[fill=white] (2,1) circle (.075);
\draw[fill=VertexColor,VertexColor] (1,0) circle (\vertexsize);
\node[] at (-.25,1) {\footnotesize $1$};
\node[] at (-.25,0) {\footnotesize $2$};
\node[] at (2.25,0) {\footnotesize $3$};
\node[] at (2.25,1) {\footnotesize $4$};
\end{tikzpicture}}

\newcommand{\DiagramSeven}{\begin{tikzpicture}[baseline={([yshift=-.5ex]current bounding box.center)}]
\draw[scalar] (0,0) -- (2,0);
\draw[scalar] (1,.5) -- (1,1);
\draw[scalar] (0,1) -- (2,1);
\draw[-Latex] (.45,0) -- (.55,0);
\draw[-Latex] (.5,1) -- (.4,1);
\draw[-Latex] (1,.74) -- (1,.84);
\draw[scalar] (.7,0) -- (1,.5) -- (1.3,0);
\draw[-Latex] (.97,0) -- (1.07,0);
\draw[-Latex] (1.165,.225) -- (1.105,.325);
\draw[fill=VertexColor,VertexColor] (.7,0) circle (\vertexsize);
\draw[fill=VertexColor,VertexColor] (1,.5) circle (\vertexsize);
\draw[fill=VertexColor,VertexColor] (1.3,0) circle (\vertexsize);
\draw[fill=white] (0,0) circle (.075);
\draw[fill=white] (2,0) circle (.075);
\draw[fill=white] (0,1) circle (.075);
\draw[fill=white] (2,1) circle (.075);
\draw[fill=VertexColor,VertexColor] (1,1) circle (\vertexsize);
\node[] at (-.25,1) {\footnotesize $1$};
\node[] at (-.25,0) {\footnotesize $2$};
\node[] at (2.25,0) {\footnotesize $3$};
\node[] at (2.25,1) {\footnotesize $4$};
\end{tikzpicture}}

\newcommand{\DiagramOneSwap}{\begin{tikzpicture}[baseline={([yshift=-.5ex]current bounding box.center)}]
\draw[scalar] (0,0) -- (1,0);
\draw[scalar] (1,0) -- (1,1);
\draw[scalar] (0,1) -- (1,1);
\draw[scalar] (1,0) -- (2,1);
\draw[white,fill=white] (1.5,.5) circle (.1);
\draw[scalar] (1,1) -- (2,0);
\draw[-Latex] (.55,0) -- (.65,0);
\draw[-Latex] (.5,1) -- (.4,1);
\draw[-Latex] (1,.5) -- (1,.6);
\draw[fill=white] (0,0) circle (.075);
\draw[fill=white] (2,0) circle (.075);
\draw[fill=white] (0,1) circle (.075);
\draw[fill=white] (2,1) circle (.075);
\draw[fill=VertexColor,VertexColor] (1,0) circle (\vertexsize);
\draw[fill=VertexColor,VertexColor] (1,1) circle (\vertexsize);
\node[] at (-.25,1) {\footnotesize $1$};
\node[] at (-.25,0) {\footnotesize $2$};
\node[] at (2.25,0) {\footnotesize $3$};
\node[] at (2.25,1) {\footnotesize $4$};
\end{tikzpicture}}

\newcommand{\DiagramSEOneSwap}{\begin{tikzpicture}[baseline={([yshift=-.5ex]current bounding box.center)}]
\draw[scalar] (0,0) -- (1,0);
\draw[scalar] (1,0) -- (1,1);
\draw[scalar] (0,1) -- (1,1);
\draw[scalar] (1,0) -- (2,1);
\draw[white,fill=white] (1.500000,0.500000) circle (.1);
\draw[scalar] (1,1) -- (2,0);
\draw[-Latex] (.55,0) -- (.65,0);
\draw[-Latex] (.5,1) -- (.4,1);
\draw[-Latex] (1,.5) -- (1,.6);
\begin{scope}[shift={(1.72,.28)},rotate=-45]
\draw[scalar,fill=white] (0,0) circle (.15);
\draw[-Latex] (0,.14) -- (.1,.14);
\draw[-Latex] (0,-.14) -- (-.1,-.14);
\draw[fill=VertexColor,VertexColor] (-.15,0) circle (\vertexsize);
\draw[fill=VertexColor,VertexColor] (.15,0) circle (\vertexsize);
\end{scope}
\draw[fill=white] (0,0) circle (.075);
\draw[fill=white] (2,0) circle (.075);
\draw[fill=white] (0,1) circle (.075);
\draw[fill=white] (2,1) circle (.075);
\draw[fill=VertexColor,VertexColor] (1,0) circle (\vertexsize);
\draw[fill=VertexColor,VertexColor] (1,1) circle (\vertexsize);
\node[] at (-.25,1) {\footnotesize $1$};
\node[] at (-.25,0) {\footnotesize $2$};
\node[] at (2.25,0) {\footnotesize $3$};
\node[] at (2.25,1) {\footnotesize $4$};
\end{tikzpicture}}

\newcommand{\DiagramSETwoSwap}{\begin{tikzpicture}[baseline={([yshift=-.5ex]current bounding box.center)}]
\draw[scalar] (0,0) -- (1,0);
\draw[scalar] (1,0) -- (1,1);
\draw[scalar] (0,1) -- (1,1);
\draw[scalar] (1,0) -- (2,1);
\draw[white,fill=white] (1.500000,0.500000) circle (.1);
\draw[scalar] (1,1) -- (2,0);
\draw[-Latex] (.55,0) -- (.65,0);
\draw[-Latex] (.5,1) -- (.4,1);
\draw[-Latex] (1,.5) -- (1,.6);
\begin{scope}[shift={(1.72,.72)},rotate=45]
\draw[scalar,fill=white] (0,0) circle (.15);
\draw[-Latex] (0,.14) -- (.1,.14);
\draw[-Latex] (0,-.14) -- (-.1,-.14);
\draw[fill=VertexColor,VertexColor] (-.15,0) circle (\vertexsize);
\draw[fill=VertexColor,VertexColor] (.15,0) circle (\vertexsize);
\end{scope}
\draw[fill=white] (0,0) circle (.075);
\draw[fill=white] (2,0) circle (.075);
\draw[fill=white] (0,1) circle (.075);
\draw[fill=white] (2,1) circle (.075);
\draw[fill=VertexColor,VertexColor] (1,0) circle (\vertexsize);
\draw[fill=VertexColor,VertexColor] (1,1) circle (\vertexsize);
\node[] at (-.25,1) {\footnotesize $1$};
\node[] at (-.25,0) {\footnotesize $2$};
\node[] at (2.25,0) {\footnotesize $3$};
\node[] at (2.25,1) {\footnotesize $4$};
\end{tikzpicture}}

\newcommand{\DiagramSEThreeSwap}{\begin{tikzpicture}[baseline={([yshift=-.5ex]current bounding box.center)}]
\draw[scalar] (0,0) -- (1,0);
\draw[scalar] (1,0) -- (1,1);
\draw[scalar] (0,1) -- (1,1);
\draw[scalar] (1,0) -- (2,1);
\draw[white,fill=white] (1.500000,0.500000) circle (.1);
\draw[scalar] (1,1) -- (2,0);
\draw[-Latex] (.55,0) -- (.65,0);
\draw[-Latex] (.20,1) -- (.10,1);
\draw[-Latex] (.84,1) -- (.74,1);
\draw[-Latex] (1,.5) -- (1,.6);
\draw[scalar,fill=white] (.5,1) circle (.15);
\draw[-Latex] (.5,1.14) -- (.4,1.14);
\draw[fill=VertexColor,VertexColor] (.35,1) circle (\vertexsize);
\draw[fill=VertexColor,VertexColor] (.65,1) circle (\vertexsize);
\draw[fill=white] (0,0) circle (.075);
\draw[fill=white] (2,0) circle (.075);
\draw[fill=white] (0,1) circle (.075);
\draw[fill=white] (2,1) circle (.075);
\draw[fill=VertexColor,VertexColor] (1,0) circle (\vertexsize);
\draw[fill=VertexColor,VertexColor] (1,1) circle (\vertexsize);
\node[] at (-.25,1) {\footnotesize $1$};
\node[] at (-.25,0) {\footnotesize $2$};
\node[] at (2.25,0) {\footnotesize $3$};
\node[] at (2.25,1) {\footnotesize $4$};
\end{tikzpicture}}

\newcommand{\DiagramSEFourSwap}{\begin{tikzpicture}[baseline={([yshift=-.5ex]current bounding box.center)}]
\draw[scalar] (0,0) -- (1,0);
\draw[scalar] (1,0) -- (1,1);
\draw[scalar] (0,1) -- (1,1);
\draw[scalar] (1,0) -- (2,1);
\draw[white,fill=white] (1.500000,0.500000) circle (.1);
\draw[scalar] (1,1) -- (2,0);
\draw[-Latex] (.16,0) -- (.26,0);
\draw[-Latex] (.81,0) -- (.91,0);
\draw[-Latex] (.5,1) -- (.4,1);
\draw[-Latex] (1,.5) -- (1,.6);
\draw[scalar,fill=white] (.5,0) circle (.15);
\draw[-Latex] (.5,-.14) -- (.6,-.14);
\draw[fill=VertexColor,VertexColor] (.35,0) circle (\vertexsize);
\draw[fill=VertexColor,VertexColor] (.65,0) circle (\vertexsize);
\draw[fill=white] (0,0) circle (.075);
\draw[fill=white] (2,0) circle (.075);
\draw[fill=white] (0,1) circle (.075);
\draw[fill=white] (2,1) circle (.075);
\draw[fill=VertexColor,VertexColor] (1,0) circle (\vertexsize);
\draw[fill=VertexColor,VertexColor] (1,1) circle (\vertexsize);
\node[] at (-.25,1) {\footnotesize $1$};
\node[] at (-.25,0) {\footnotesize $2$};
\node[] at (2.25,0) {\footnotesize $3$};
\node[] at (2.25,1) {\footnotesize $4$};
\end{tikzpicture}}

\newcommand{\DiagramSEFiveSwap}{\begin{tikzpicture}[baseline={([yshift=-.5ex]current bounding box.center)}]
\draw[scalar] (0,0) -- (1,0);
\draw[scalar] (1,0) -- (1,1);
\draw[scalar] (0,1) -- (1,1);
\draw[scalar] (1,0) -- (2,1);
\draw[white,fill=white] (1.500000,0.500000) circle (.1);
\draw[scalar] (1,1) -- (2,0);
\draw[-Latex] (.55,0) -- (.65,0);
\draw[-Latex] (.5,1) -- (.4,1);
\draw[-Latex] (1,.16) -- (1,.26);
\draw[-Latex] (1,.81) -- (1,.91);
\draw[scalar,fill=white] (1,.5) circle (.15);
\draw[-Latex] (1.14,.5) -- (1.14,.6);
\draw[fill=VertexColor,VertexColor] (1,.35) circle (\vertexsize);
\draw[fill=VertexColor,VertexColor] (1,.65) circle (\vertexsize);
\draw[fill=white] (0,0) circle (.075);
\draw[fill=white] (2,0) circle (.075);
\draw[fill=white] (0,1) circle (.075);
\draw[fill=white] (2,1) circle (.075);
\draw[fill=VertexColor,VertexColor] (1,0) circle (\vertexsize);
\draw[fill=VertexColor,VertexColor] (1,1) circle (\vertexsize);
\node[] at (-.25,1) {\footnotesize $1$};
\node[] at (-.25,0) {\footnotesize $2$};
\node[] at (2.25,0) {\footnotesize $3$};
\node[] at (2.25,1) {\footnotesize $4$};
\end{tikzpicture}}

\newcommand{\DiagramFourSwap}{\begin{tikzpicture}[baseline={([yshift=-.5ex]current bounding box.center)}]
\draw[scalar] (0,0) -- (1.33,0);
\draw[scalar] (.66,0) -- (.66,1);
\draw[scalar] (1.33,0) -- (1.33,1);
\draw[scalar] (0,1) -- (1.33,1);
\draw[scalar] (1.33,0) -- (2,1);
\draw[white,fill=white] (1.665,.5) circle (.1);
\draw[scalar] (1.33,1) -- (2,0);
\draw[-Latex] (.375,0) -- (.475,0);
\draw[-Latex] (.325,1) -- (.225,1);
\draw[-Latex] (.375+.66,0) -- (.475+.66,0);
\draw[-Latex] (.325+.66,1) -- (.225+.66,1);
\draw[-Latex] (1.33,.5) -- (1.33,.6);
\draw[fill=white] (0,0) circle (.075);
\draw[fill=white] (2,0) circle (.075);
\draw[fill=white] (0,1) circle (.075);
\draw[fill=white] (2,1) circle (.075);
\draw[fill=VertexColor,VertexColor] (.66,0) circle (\vertexsize);
\draw[fill=VertexColor,VertexColor] (.66,1) circle (\vertexsize);
\draw[fill=VertexColor,VertexColor] (1.33,0) circle (\vertexsize);
\draw[fill=VertexColor,VertexColor] (1.33,1) circle (\vertexsize);
\node[] at (-.25,1) {\footnotesize $1$};
\node[] at (-.25,0) {\footnotesize $2$};
\node[] at (2.25,0) {\footnotesize $3$};
\node[] at (2.25,1) {\footnotesize $4$};
\end{tikzpicture}}

\newcommand{\DiagramSixSwap}{\begin{tikzpicture}[baseline={([yshift=-.5ex]current bounding box.center)}]
\draw[scalar] (0,0) -- (1,0);
\draw[scalar] (1,0) -- (1,.5);
\draw[scalar] (0,1) -- (1.3,1);
\draw[scalar] (1,0) -- (2,1);
\draw[white,fill=white] (1.588235,0.588235) circle (.1);
\draw[scalar] (1.3,1) -- (2,0);
\draw[-Latex] (.55,0) -- (.65,0);
\draw[-Latex] (.5,1) -- (.4,1);
\draw[-Latex] (1,.24) -- (1,.34);
\draw[scalar] (.7,1) -- (1,.5) -- (1.3,1);
\draw[-Latex] (1.03,1) -- (.93,1);
\draw[-Latex] (1.135,.725) -- (1.195,.825);
\draw[fill=VertexColor,VertexColor] (.7,1) circle (\vertexsize);
\draw[fill=VertexColor,VertexColor] (1,.5) circle (\vertexsize);
\draw[fill=VertexColor,VertexColor] (1.3,1) circle (\vertexsize);
\draw[fill=white] (0,0) circle (.075);
\draw[fill=white] (2,0) circle (.075);
\draw[fill=white] (0,1) circle (.075);
\draw[fill=white] (2,1) circle (.075);
\draw[fill=VertexColor,VertexColor] (1,0) circle (\vertexsize);
\node[] at (-.25,1) {\footnotesize $1$};
\node[] at (-.25,0) {\footnotesize $2$};
\node[] at (2.25,0) {\footnotesize $3$};
\node[] at (2.25,1) {\footnotesize $4$};
\end{tikzpicture}}

\newcommand{\PsibPsiPhiSqOne}{\begin{tikzpicture}[baseline={([yshift=-.8ex]current bounding box.center)}]
\draw[scalar] (0,1) -- (.65,1) -- (.65,0) -- (0,0);
\draw[scalar] (.65,1) -- (1.5,.5) -- (.65,0);
\draw[-Latex] (.335,1) -- (.235,1);
\draw[-Latex] (.315,0) -- (.415,0);
\draw[-Latex] (.65,.49) -- (.65,.59);
\draw[fill=VertexColor,VertexColor] (.65,1) circle (\vertexsize);
\draw[fill=VertexColor,VertexColor] (.65,0) circle (\vertexsize);
\draw[fill=white] (0,1) circle (.075);
\draw[fill=white] (0,0) circle (.075);
\draw[fill=white] (1.5,.5) circle (.075);
\end{tikzpicture}}

\newcommand{\DiagramSevenSwap}{\begin{tikzpicture}[baseline={([yshift=-.5ex]current bounding box.center)}]
\draw[scalar] (0,0) -- (1.3,0);
\draw[scalar] (1,.5) -- (1,1);
\draw[scalar] (0,1) -- (1,1);
\draw[scalar] (1.3,0) -- (2,1);
\draw[white,fill=white] (1.588235,0.411765) circle (.1);
\draw[scalar] (1,1) -- (2,0);
\draw[-Latex] (.45,0) -- (.55,0);
\draw[-Latex] (.5,1) -- (.4,1);
\draw[-Latex] (1,.74) -- (1,.84);
\draw[scalar] (.7,0) -- (1,.5) -- (1.3,0);
\draw[-Latex] (.97,0) -- (1.07,0);
\draw[-Latex] (1.165,.225) -- (1.105,.325);
\draw[fill=VertexColor,VertexColor] (.7,0) circle (\vertexsize);
\draw[fill=VertexColor,VertexColor] (1,.5) circle (\vertexsize);
\draw[fill=VertexColor,VertexColor] (1.3,0) circle (\vertexsize);
\draw[fill=white] (0,0) circle (.075);
\draw[fill=white] (2,0) circle (.075);
\draw[fill=white] (0,1) circle (.075);
\draw[fill=white] (2,1) circle (.075);
\draw[fill=VertexColor,VertexColor] (1,1) circle (\vertexsize);
\node[] at (-.25,1) {\footnotesize $1$};
\node[] at (-.25,0) {\footnotesize $2$};
\node[] at (2.25,0) {\footnotesize $3$};
\node[] at (2.25,1) {\footnotesize $4$};
\end{tikzpicture}}
\input{./figures/imagesCT.tex}
\graphicspath{{./figures/}}

\definecolor{navyblue}{rgb}{0.0, 0.0, 0.5}
\newcommand{\spinor}{\mathsf{s}}
\newcommand{\chiral}{\mathsf{c}}
\newcommand{\antich}{\mathsf{a}}

\title{Scalar-fermion correlators across dimensions}

\author[a]{Julien Barrat,}
\author[b]{Ilija Buri\'c,}
\author[c,d]{Philine van Vliet,}
\author[e,f]{and Volker Schomerus}
\affiliation[a]{Department of Physics, Princeton University, Princeton, NJ 08544, USA}
\affiliation[b]{School of Mathematics and Hamilton Mathematics Institute, Trinity College, Dublin 2, Ireland}
\affiliation[c]{Department of Physics and Astronomy, Uppsala University, Box 516, SE-751 20 Uppsala, Sweden}
\affiliation[d]{Laboratoire de Physique, \'Ecole Normale Sup\'erieure, Universit{\'e} PSL, CNRS, Sorbonne Universit{\'e}, Universit{\'e} Paris Cit{\'e}, 24 rue Lhomond, F-75005 Paris, France}
\affiliation[e]{Deutsches Elektronen-Synchrotron DESY, Notkestr. 85, 22607 Hamburg, Germany}
\affiliation[f]{II. Institut f\"ur Theoretische Physik, 
Universit\"at Hamburg, 22761 Hamburg, Germany}
\emailAdd{julien.barrat@princeton.edu}
\emailAdd{burici@tcd.ie}
\emailAdd{philine.vanvliet@physics.uu.se}
\emailAdd{volker.schomerus@desy.de}
\abstract{Conformal field theories with interacting scalars and fermions describe a variety of critical phenomena, and the $\varepsilon$-expansion  provides a systematic way to study them across dimensions. The conformal block expansion separates dynamical data, i.e., scaling dimensions and OPE coefficients, from kinematics fixed by conformal symmetry. Extracting these data from correlation functions in the $\varepsilon$-expansion therefore requires conformal blocks across dimensions. For four-point functions of two scalars and two fermions, we construct such blocks from Casimir equations whose coefficients, eigenvalues and boundary conditions depend analytically on the dimension $d$. In the fermion--antifermion channel, they reduce to scalar blocks in $d$ and $d+2$ dimensions, while in the fermion--scalar channel we construct their radial expansions. As an application, we compute the mixed four-point function in the Gross--Neveu--Yukawa model with $N_f$ four-component fermions at the Wilson--Fisher--Yukawa fixed point in $d=4-\varepsilon$ through $\mathrm{O}(\varepsilon^2)$ and expand it in these blocks in both channels. This tests the continued blocks against independently computed results and yields new CFT data, including closed-form leading-twist OPE data for bosonic and fermionic exchanged operators and the coefficients of the two lowest scalars in the fermion--antifermion OPE. Combining these with the scalar four-point function and with stress-tensor Ward identities, we determine individual spin-two OPE coefficients. At $N_f=1/4$, the data are consistent with the $\mathcal{N}=1$ super-Ising model in $d=3$: through $\mathrm{O}(\varepsilon^2)$, the supercurrent remains conserved and OPE coefficients obey continued supersymmetric relations, while bosonic and fermionic leading-twist operators pair into supermultiplets at one loop.}

\begin{document}
\maketitle

\section{Introduction}
\label{sec:Introduction}

Critical systems in three dimensions, such as the Ising and $O(N)$ models, describe a number of real-world statistical and quantum phase transitions, from liquid-vapor transitions to the classical Heisenberg ferromagnet.
They can be studied by a variety of methods including numerical conformal bootstrap \cite{Rattazzi:2008pe,Poland:2018epd,Rychkov:2023wsd}, the $\veps$-expansion \cite{Wilson:1973jj,Pelissetto:2000ek,Rychkov:2015naa,Schnetz:2016fhy,Kompaniets:2017yct,Henriksson:2022rnm}, analytic bootstrap \cite{Fitzpatrick:2012yx,Komargodski:2012ek,Simmons-Duffin:2016wlq,Caron-Huot:2017vep}, the large-$N$ expansion \cite{Moshe:2003xn}, and the fuzzy sphere regularization \cite{Zhu:2022gjc}. 
When one also considers fermions in the theory, various new universality classes can be described, 
e.g. the phase transitions occurring in graphene and Dirac materials \cite{Herbut:2006cs,Herbut:2009vu,Classen:2015ssa,Wang:2023tza}.
Notable examples are the Gross--Neveu--Yukawa (GNY), Nambu--Jona-Lasinio--Yukawa (NJLY) and chiral Heisenberg (cH) models \cite{Zinn-Justin:1991ksq,Rosenstein:1993zf}, which are scalar-fermion CFTs with 1, 2 or 3 scalar fields, respectively, and $N_f$ fermions.
All of the above methods have been extended from scalar theories to their fermionic cousins, leading to a number of results \cite{Fei:2016sgs,Zerf:2017zqi,Gao:2025vho,Tang:2025wtj,Mitchell:2025oao}.
Some of these studies focus on anomalous dimensions of several low-lying operators \cite{Atanasov:2022bpi,Mitchell:2024hix,Gracey:2025aoj} and leading-twist families \cite{Giombi:2017rhm,Chakraborty:2026efj}, with generally good agreement between different methods.
Others analyze four-point functions of fermions in fixed dimensions $d = 3,4$ \cite{Iliesiu:2017nrv,Karateev:2019pvw,Albayrak:2019gnz}, mixed scalar-fermion four-point functions in $d=3,4$ \cite{Elkhidir:2017iov,Erramilli:2022kgp}, or four-point functions of scalars and fermion bilinears across dimensions \cite{vanLoon:2017xlq}.
A large-$N_f$ OPE analysis of a four-point function of fundamental fermions in $2<d<4$ was given in \cite{Petkou:1996np}.
It turns out that studying such models in exactly three dimensions without relying on numerical methods is not an easy task. A common approach is to start close to four dimensions, where the models mentioned above are free theories, and continue them across dimensions. Setting $\veps =1$ produces results that, after resummation, can be compared with numerical data in $3d$. Especially for the Ising model this agreement is quite decent, making the $\veps$-expansion a good method to obtain benchmark results \cite{Kompaniets:2017yct,Bonanno:2022ztf,ElShowk:2012ht,Zhu:2022gjc}. Continuation across dimensions has been studied extensively in the literature for scalar correlators, but is much less explored for fermionic correlators, especially beyond leading order.

Here we ask how to continue mixed scalar-fermion correlators across dimensions and decompose them into conformal blocks in the different OPE channels.  To answer this, we focus on a perturbative (in $\veps = 4-d$) computation of four-point functions involving fermions which, through conformal block decomposition, contain a wealth of CFT data. Such correlation functions are particularly interesting because they give access to CFT data for exchanged fermionic operators in the scalar-fermion OPE channel, which is not accessible through four-fermion or four-scalar correlators. To our knowledge, they have not been studied across dimensions in the literature. To go beyond leading order in $\veps$ one needs fermionic conformal blocks in non-integer dimensions, which are also unknown.\footnote{For a general discussion of CFTs in non-integer dimensions, see \cite{El-Showk:2013nia}.\ Violation of unitarity of theories in non-integer dimensions was discussed in \cite{Hogervorst:2015akt,Ji:2018yaf} and interpolation of CFT data across dimensions in \cite{Fei:2016sgs,Henriksson:2022gpa}.}
\smallskip

The present work aims to fill this gap.
We study four-point functions of two scalar and two fermionic fields in a $d$-dimensional conformal field theory, with $d$ an arbitrary integer dimension as a starting point.
The fermions entering the four-point function are assumed to be either chiral, anti-chiral or Dirac.
An immediate observation is that the number of four-point tensor structures for such a correlator does not grow with $d$; depending on the choice of two fermions, it can be either 2, 4 or 8 in any dimension.
Moreover, using the formulation of Casimir equations satisfied by conformal blocks from \cite{Buric:2022ucg}, we show that the latter may be written in a way that depends analytically on $d$.
More precisely, we obtain analytic-in-$d$ expressions for the expansion of blocks in radial variables of \cite{Hogervorst:2013sma}.
Thereby, we propose the same expansion of scalar-fermion blocks to be valid in non-integer dimensions as well.
\smallskip

To exemplify the meaning of our proposal, as well as to test it, we study the Gross--Neveu--Yukawa model of a real scalar and $N_f$ Dirac fermions in $4-\veps$ dimensions.
We compute the four-point function
\begin{equation}\label{4pt-function-intro}
    \langle \bar\Psi(x_1) \Psi(x_2) \Phi(x_3) \Phi(x_4) \rangle\,,
\end{equation}
involving two scalars and two fermions through $\mathrm{O}(\veps^2)$ and expand it in the dimensionally continued conformal blocks.
We find that, in both inequivalent channels, such a decomposition is possible and we extract the corresponding anomalous dimensions and OPE coefficients.
Wherever a comparison is possible, our CFT data agree with known results from the literature.
In addition, we obtain a number of new OPE coefficients through $\mathrm{O}(\veps^2)$.
We discuss how these compare with numerical bootstrap results \cite{Erramilli:2022kgp} in $d=3$ and also comment on the emergence of supersymmetry at $N_f=1/4$.
\smallskip

Let us now summarize the main results of this work in more detail.

\subsection*{Summary of results}

In order to analytically continue scalar-fermion blocks between dimensions, we appeal to \cite{Buric:2022ucg}, which gives a formulation of Casimir equations that is ‘universal in spin'.
The precise formulation is reviewed in Section \ref{sec:ConfBlocks}, but in short, there is an operator written directly in the cross-ratio space, given in equation \eqref{universal-Hamiltonian}, whose eigenfunctions are spinning conformal blocks.
The operator depends on two representations $\rho,\sigma$ of the group of dilations and rotations and, upon focusing on scalar representations, becomes equivalent to the Dolan-Osborn Casimir \cite{Dolan:2003hv}.
What is important for the present paper is that the spin dependence of the operator is simple and allows us to write concrete expressions once $\rho$ and $\sigma$ are chosen.
\smallskip

For the case of scalar-fermion blocks, we distinguish two channels: the $s$-channel in which the two fermions are fused together, i.e. (12)(34) in \eqref{4pt-function-intro}, and the $u$-channel in which a fermion is fused with a scalar, (14)(23).
Upon restricting to the appropriate parity sector, the four-point function that we study has two tensor structures, so the Casimir operator is a differential operator in cross ratios with coefficients that are $2\times 2$ matrices.
The $s$-channel operator is particularly simple.
As we show below, the equation splits into two scalar equations, becoming the eigenvalue problem for the operator
\begin{equation}\label{final-s-channel-Hamiltonian-intro}
    \mathcal{H}^{(d)}_s = \partial_{t_1}^2 + \partial_{t_2}^2 + \mathcal{V}^{(d)}_s\,, \qquad \mathcal{V}_s^{(d)} = V_{\mathrm{sc},0}^{(d)} \oplus \left(V_{\mathrm{sc},0}^{(d+2)} + 2d\right)\ .
\end{equation}
Here, $t_{1,2}$ are variables related to cross ratios in a simple manner and $V_{\mathrm{sc},0}^{(d)}$ are ‘potentials' given in equation \eqref{scalar-Hamiltonian}.
From \eqref{final-s-channel-Hamiltonian-intro} it follows that the $s$-channel scalar-fermion blocks are given by pairs of scalar blocks in $d$ and $(d+2)$ dimensions, which are well understood.
In the $u$-channel, the situation is more complicated.
In this case, we obtain the Casimir
\begin{equation}\label{final-u-channel-Hamiltonian-intro}
    \mathcal{H}^{(d)}_u = \partial_{t_1}^2 + \partial_{t_2}^2 + V_{u,+}^{(d)}\,,
\end{equation}
with $V_{u,+}^{(d)}$ given in \eqref{eq:minus}.
The $u$-channel Hamiltonian does not split into two scalar Hamiltonians as in \eqref{final-s-channel-Hamiltonian-intro}, although the corresponding seed blocks in three and four dimensions admit differential representations in terms of scalar blocks \cite{Karateev:2017jgd}.
It is straightforward to obtain series expansions for eigenfunctions of \eqref{final-u-channel-Hamiltonian-intro} by working in radial coordinates $(r,\eta)$, which are related to $t_i$ by
\begin{equation}\label{radial-to-ti-intro}
  r = -e^{-t_1} \,, \qquad \eta = \cosh t_2\ .
\end{equation}
In $d=4$, the equation \eqref{final-u-channel-Hamiltonian-intro} may be solved in closed form in terms of hypergeometric functions and recovers the (dual) seed blocks of \cite{CastedoEcheverri:2016dfa}, while in $d=3$ it also reduces to known Casimir equations \cite{Iliesiu:2015akf}.
The derivation of \eqref{final-s-channel-Hamiltonian-intro} and \eqref{final-u-channel-Hamiltonian-intro} from the universal Casimir \eqref{universal-Hamiltonian} assumes that $d$ is an (arbitrary) integer, but the resulting expressions make sense for non-integer $d$ and we propose that they should be used for computation of fermion-scalar blocks between integer dimensions. A summary of our prescription is given in Section \ref{SS:Analytic continuation and radial coordinates}. In Appendix \ref{app:More on Spinor Hamiltonians}, we provide an alternative, position-space based, derivation of \eqref{final-s-channel-Hamiltonian-intro} and \eqref{final-u-channel-Hamiltonian-intro}.
\smallskip

In Section \ref{sec:ApplicationsInYukawaCFTs}, we apply these blocks to the GNY model at the Wilson--Fisher--Yukawa fixed point.
We calculate the connected correlator \eqref{4pt-function-intro} through $\mathrm{O}(\veps^2)$ for arbitrary $N_f$, expressing its two reduced functions in terms of scalar one- and two-loop integrals, see \eqref{eq:FourPoint_f1_OneLoop}-\eqref{eq:FourPoint_f2_TwoLoop}.
The resulting correlator provides a perturbative test of the continued conformal blocks in both OPE channels.
Its conformal block decomposition yields OPE products and anomalous dimensions weighted by these products.
In this way, we obtain new OPE data which are collected in Section \ref{subsec:CFTData}.
These include closed-form expressions for leading-twist families through $\mathrm{O}(\veps^2)$ in the $s$-channel and through $\mathrm{O}(\veps)$ in the $u$-channel.
We also derive a closed-form expression for $\mathrm{O}(\veps)$ data in the $s$-channel, as well as data for a number of low-lying operators in either channel.
In most of these cases, the free-theory operators in $d=4$ are degenerate and our results are sums over operators that have the same classical dimension and spin.
In some instances, the degeneracies are resolved.
In particular, the nondegenerate scalar $\phi^2$ and the elementary fermion give access to the three-point coefficient $\lambda_{\psib\psi\phi^2}$ and the squared three-point coefficient $\lambda_{\psib\psi\phi}^2$ through $\mathrm{O}(\veps^2)$,
\begin{align}\label{PsibPsiPhi2-intro}
    \lambda_{\psib\psi\phi^2} & = -\frac{\veps}{\sqrt{2}(3+2N_f)} + \frac{45-168N_f+368N_f^2+(32N_f-12)Q_f}{216\sqrt{2}(3+2N_f)^3}\,\veps^2 + \mathrm{O}(\veps^3)\,,\\[3pt]
    \lambda_{\psib\psi\phi}^2 & = \frac{\veps}{2(3+2N_f)} + \frac{117+816N_f-8N_f^2+(66+4N_f)Q_f}{432(3+2N_f)^3}\,\veps^2 + \mathrm{O}(\veps^3)\,.
    \label{PsibPsiPhiSquared-intro}
\end{align}
The constant $Q_f$ appearing in these expressions is given in \eqref{eq:WFY_Qf}.
The second-order coefficients at arbitrary $N_f$ are, to the best of our knowledge, new.
In the large-$N_f$ limit, \eqref{PsibPsiPhi2-intro}-\eqref{PsibPsiPhiSquared-intro} agree with the Gross--Neveu \cite{Gross:1974jv} three-point results of \cite{Goykhman:2020ffn,Goykhman:2020tsk}.
Furthermore, we resolve the CFT data for leading spin-two contributions, see \eqref{eq:MixedOtherSpinTwoFirstStructureTwoLoop}-\eqref{eq:MixedOtherSpinTwoSecondStructureTwoLoop}, by performing a complementary calculation of the scalar four-point function (Appendix \ref{app:scalar4pt}) and using stress-tensor Ward identities.
For the lowest higher-twist spinor in the $u$-channel, which approaches $:\!\phi^2\psi^a\!:$ in the free limit, we obtain its OPE product through $\mathrm{O}(\veps^2)$ in \eqref{eq:CFTDataULowestHigherTwistOneLoop} and \eqref{eq:CFTDataULowestHigherTwistTwoLoop}, and its scaling dimension through $\mathrm{O}(\veps)$ in \eqref{eq:CFTDataULowestHigherTwistDimension}.
We also observe that some $\mathrm{O}(\varepsilon)$ and $\mathrm{O}(\varepsilon^2)$ results grow like $\log J$ at large spin, consistent with a large-spin power law controlled by the scaling dimensions $\Delta_\phi, \Delta_{\psi}$. We comment on this for the second-order leading-twist $s$-channel OPE products in the second tensor structure. 
Our results provide explicit data for comparison with analytic studies of weakly broken higher-spin symmetry \cite{Alday:2016jfr,Giombi:2017rhm,Alday:2017zzv}.
\smallskip

Finally, we specialize to $N_f=1/4$, for which the continued GNY model is expected to describe the $\Nm=1$ supersymmetric Ising fixed point in three dimensions \cite{Fei:2016sgs,Zerf:2017zqi}.
The perturbative data satisfy several relations consistent with this interpretation, including the appearance of the supercurrent, the pairing of bosonic and fermionic higher-spin operators, and relations between three-point coefficients.
These checks do not require assuming a superconformal algebra in non-integer dimensions.
The precise three-dimensional bootstrap results provide additional benchmarks for extrapolating our perturbative expressions \cite{Atanasov:2022bpi,Erramilli:2022kgp}.
\smallskip

We conclude in Section \ref{sec:Conclusions} with a discussion of possible applications and extensions.
The appendices collect further details on the conformal blocks, our spinor conventions, the integral identities used in the perturbative calculation, and complementary two-, three- and four-point functions.

\paragraph{Remark on notation.} Throughout the text, we use several sets of variables to parametrise conformal invariants of four points $x_1,\dots,x_4$. Variables $(u,v)$ always assume the same meaning
\begin{equation}
    u =  \frac{x_{12}^2 x_{34}^2}{x_{13}^2 x_{24}^2}\,,\qquad v = \frac{x_{14}^2 x_{23}^2}{x_{13}^2 x_{24}^2}\ .
\end{equation}
Two other sets of variables $(t_1,t_2)$ and $(r,\eta)$ that are used are defined depending on the channel under consideration. Given any fixed channel, they are related to one another by \eqref{radial-to-ti-intro}. Finally, in the two channels, we define
\begin{equation}
    \begin{aligned}
        &\text{$s$-channel}:\quad u=\frac{1}{\sinh^2 \frac{t_1+t_2}{2}\sinh^2 \frac{t_1-t_2}{2}}\,, \quad && v=\coth^2\frac{t_1+t_2}{2}\coth^2\frac{t_1-t_2}{2}\,, \\
    &\text{$u$-channel}:\quad  u=\tanh^2\frac{t_1+t_2}{2}\tanh^2\frac{t_1-t_2}{2}\,, \quad && v=\frac{1}{\cosh^2\frac{t_1+t_2}{2}\cosh^2\frac{t_1-t_2}{2}}\, .
    \end{aligned}
\end{equation}
When there is a risk of confusion, the coordinates are denoted with an additional channel index, e.g. $(r_s,\eta_s)$.
\section{Fermionic conformal blocks across dimensions}
\label{sec:ConfBlocks}

In this section, we compute conformal blocks relevant for the four-point function of two scalars and two fermions for any real value of the dimension $d$. It may seem a bit surprising that one can define fermionic blocks smoothly in dimension since fermion representations (chiral, anti-chiral or Dirac) are constructed in integer dimensions $d$. So, how can the corresponding blocks be smooth? The key is to observe that the associated Casimir equations for blocks act in the space of four-point tensor structures, not in the representation spaces of the fermion representations, and the (dimensionality of the) space of four-point tensor structures turns out to only depend on the type of fermion representation, not on the dimension $d$. After working out the Casimir operators, we will then also see that their coefficients are smooth in $d$, as well as are the Casimir eigenvalues and the boundary conditions we need to impose. In this way, we shall end up with a theory of fermionic blocks that is analytic in $d$. The blocks can then be 
obtained order by order in the radial expansion.
\smallskip

We begin by collecting some properties of spinors in various dimensions, including a choice of $d$-dimensional gamma matrices and branching rules, in Section \ref{SS:Spinor representation}. This is followed by a presentation of the universal-in-spin Casimir operator from \cite{Buric:2022ucg} in Section \ref{SS:General Casimir equations}. This operator is explicitly evaluated in the $s$- and $u$-channels for the correlator \eqref{4pt-function-intro} in Sections \ref{SS:Spinor Casimir operator: s-channel} and \ref{SS:Spinor Casimir operator: u-channel}, respectively. Finally, we perform the analytic continuation in $d$ and display the final Casimir operators in Section \ref{SS:Analytic continuation and radial coordinates}. The $s$-channel operator and the corresponding blocks reduce to the case of scalar fields. For the $u$-channel, this subsection also introduces appropriate radial variables in which a systematic expansion of blocks is obtained. In Section \ref{SS:Analytic continuation and radial coordinates}, we also write how position-space correlators are decomposed in the obtained conformal blocks. Therefore, this subsection is self-contained and suffices for the extraction of CFT data in the following sections. A detailed position-space analysis that provides an alternative approach to this section is presented in Appendix \ref{app:More on Spinor Hamiltonians}.
\smallskip

Let us stress that, in integer dimensions, Casimir equations involving fermions have been studied extensively before; see e.g. \cite{Isono:2017grm,Kravchuk:2017dzd}. An embedding-space OPE construction of the blocks for both orderings of two scalars and two fermions was given in \cite{Fortin:2020ncr}.

\subsection{Background on spinor representations}
\label{SS:Spinor representation}

We start by collecting some properties of spinor representations in general (integer) dimensions. There are two cases that we need to consider separately, of even dimensions $d=2n$, and odd dimensions $d=2n+1$. In the former, the rotation algebra is $D_n = \mathfrak{so}(2n)$, while in the latter it is $B_n = \mathfrak{so}(2n+1)$. In the even case, there are two spinor representations, chiral $\chiral$ and anti-chiral $\antich$. In the odd case, there is the unique spinor representation that we shall denote by $\spinor$. These representations are characterized by the Gelfand-Tsetlin (GT) labels
\begin{equation}
    \chiral = \left(\frac12,\dots,\frac12,\frac12\right), \qquad \antich = \left(\frac12,\dots,\frac12,-\frac12\right), \qquad \spinor = \left(\frac12,\dots,\frac12,\frac12\right)\ .
\end{equation}
If we use the alternative Dynkin labels, the above representations have a single non-vanishing label that is equal to one. From these expressions, we may read off the well-known restriction rules between groups in consecutive dimensions
\begin{equation}
    \spinor\downarrow^{\mathfrak{so}(2n+1)}_{\mathfrak{so}(2n)}\ = \chiral \oplus \antich\,, \qquad \chiral\downarrow^{\mathfrak{so}(2n)}_{\mathfrak{so}(2n-1)}\ = \spinor\,, \qquad \antich\downarrow^{\mathfrak{so}(2n)}_{\mathfrak{so}(2n-1)}\ = \spinor\ .
\end{equation}
Restrictions in steps of two, which we need in the following, are therefore
\begin{equation}\label{two-step-restrictions}
    \spinor\downarrow^{\mathfrak{so}(2n+1)}_{\mathfrak{so}(2n-1)}\ = \spinor \oplus \spinor\,, \qquad \chiral\downarrow^{\mathfrak{so}(2n)}_{\mathfrak{so}(2n-2)}\ = \chiral\oplus \antich\,, \qquad \antich\downarrow^{\mathfrak{so}(2n)}_{\mathfrak{so}(2n-2)}\ = \chiral\oplus \antich\ .
\end{equation}
Finally, we denote the Dirac spinor in even dimensions by $\spinor = \chiral \oplus \antich$, so that $\spinor$ is the Dirac spinor in any dimension.
\smallskip

In the analysis below, we will also make use of an explicit realization of the spinor representations. For $d=2n$, we define the following $\gamma$-matrices, each involving $d/2=n$ tensor factors 
\begin{align*}
    & \gamma_1 = \sigma_1 \otimes 1 \otimes \dots \otimes 1\,, && \gamma_{2n-3} = \sigma_3 \otimes \sigma_3 \otimes \dots \otimes \sigma_1 \otimes 1\,,\\[1mm]
    & \gamma_2 = \sigma_2 \otimes 1 \otimes \dots \otimes 1\,, && \gamma_{2n-2} = \sigma_3 \otimes \sigma_3 \otimes \dots \otimes \sigma_2 \otimes 1\,, \\[1mm]
    & \gamma_3 = \sigma_3 \otimes \sigma_1 \otimes 1 \otimes \dots \otimes 1\,, & \dots \quad & \gamma_{2n-1} = \sigma_3 \otimes \sigma_3 \otimes \dots \otimes \sigma_3 \otimes \sigma_1\,,\\[1mm]
    & \gamma_4 = \sigma_3 \otimes \sigma_2 \otimes 1 \otimes \dots \otimes 1\,, && \gamma_{2n} \quad = \sigma_3 \otimes \sigma_3 \otimes \dots \otimes \sigma_3 \otimes \sigma_2\ , 
\end{align*}
which are obtained by inserting an increasing number of $\sigma_3$ matrices on the left. For $d=2n+1$, one needs one more $\gamma$-matrix $\gamma_{2n+1}$, which we choose to be of the form 
\begin{equation*}
    \gamma_{2n+1} = \sigma_3 \otimes \dots \otimes \sigma_3\ .
\end{equation*}
All of the above are $2^n \times 2^n$ matrices satisfying the standard relations of the Clifford algebra
\begin{equation}\label{Clifford-algebra}
    \{\gamma_\mu,\gamma_\nu\} = 2\delta_{\mu\nu}\ .
\end{equation}
From the set of $\gamma$-matrices one can obtain the Dirac spinor representation of $\mathfrak{so}(d)$ 
by taking commutators,  
\begin{equation}\label{spin-representation-matrices}
    M_{ij} = \frac14 [\gamma_i,\gamma_j]\ .
\end{equation}
This construction works for both even and odd dimensions. But in even spacetime dimensions, the resulting representation can be further decomposed into chiral and anti-chiral spinors which are 
defined with the help of the matrix
\begin{equation}\label{Gamma-star}
    \Gamma_\ast = (-i)^n\, \gamma_1 \dots \gamma_{2n} = \sigma_3^{\otimes n}\ .
\end{equation}
Explicitly, the chiral and anti-chiral projectors are given by
\begin{equation}
    P_\chiral = \frac{1+\Gamma_\ast}{2}\,, \qquad P_a = \frac{1-\Gamma_\ast}{2}\ .
\end{equation}
{\bf Remark.} In $d=4$ dimensions, the $\gamma$-matrices we have introduced above read 
\begin{equation}
    \gamma_1 = \begin{pmatrix}
        0 & 1\\
        1 & 0
    \end{pmatrix}, \quad \gamma_2 = \begin{pmatrix}
        0 & -i\\
        i & 0
    \end{pmatrix}, \quad
    \gamma_3 = \begin{pmatrix}
        \sigma_1 & 0\\
        0 & -\sigma_1
    \end{pmatrix},\quad 
    \gamma_4 = \begin{pmatrix}
        \sigma_2 & 0\\
        0 & -\sigma_2
    \end{pmatrix}\,,
\end{equation}
where, in $\gamma_1$ and $\gamma_2$, the entries of the matrix should be regarded as $2\times 2$ matrices, i.e. $1 = \id_2$ and $i = i \id_2$. Note that our conventions differ from the usual ones written in the Dirac or Weyl basis.

\subsection{Spinning Casimir operators: General case}
\label{SS:General Casimir equations}

In order to derive Casimir equations for four-point functions involving two fermions and two scalars, we will use the approach that identifies $d$-dimensional spinning conformal blocks with certain classes of spherical functions on the conformal group \cite{Schomerus:2016epl,Schomerus:2017eny,Buric:2019dfk}. In this framework, the equations follow from the universal-in-spin form of the group Laplacian, which is identified with the Casimir operator \cite{Buric:2022ucg}.

\paragraph{Four-point tensor structures.} As we have stressed in the introductory paragraph to this section, it is rather critical for us to understand the number of four-point tensor structures before writing down the Casimir equations. Consider a four-point function of fields transforming in representations $\lambda_1,\dots,\lambda_4$ of $\mathfrak{so}(d)$. We will denote carrier spaces of these representations by $V_1,\dots,V_4$. The space of four-point tensor structures is that of invariants
\begin{equation}\label{4-pt-tensor-structures}
   I_4 = \left( V_1 \otimes V_2^w \otimes V_3 \otimes V_4^w\right)^{\mathfrak{so}(d-2)}\,,
\end{equation}
under the $\mathfrak{so}(d-2)$ subalgebra, see \cite{Kravchuk:2016qvl,Schomerus:2016epl}. Here, $V^w$ denotes the representation of $\mathfrak{so}(d)$ obtained from $V$ by Weyl inversion, see \cite{Buric:2020buk} for a precise definition. Representations $V$ and $V^w$ have the same dimension, but are not necessarily isomorphic to one another. In the following, we will only require the action of Weyl inversion on various spinor representations,
\begin{equation}\label{Weyl-inversion-on-spinors}
    \chiral^w = \antich\,, \qquad \antich^w = \chiral\,, \qquad \spinor^w = \spinor\ .
\end{equation}
Let us apply this counting to the four-point function of two spinors and two scalars. We start with odd dimensions, $d=2n+1$, where there is a unique spinor representation $\spinor$. In this case one finds 
\begin{equation}
    \text{Res}^{\mathfrak{so}(2n+1)}_{\mathfrak{so}(2n-1)} (\spinor \otimes \spinor) = (\spinor\oplus \spinor) \otimes (\spinor \oplus \spinor)\ .
\end{equation}
Each product $\spinor\otimes \spinor$ on the right hand side contains a trivial representation with multiplicity one, giving four $\mathfrak{so}(d-2)$ invariants in total. So, as anticipated, we see that the number of four-point tensor structures is indeed independent of $d$, at least 
as long as $d$ is odd. 

For even spacetime dimensions, $d=2n$, we must consider several types of fermions. For Dirac spinors,
\begin{equation}
    \text{Res}^{\mathfrak{so}(2n)}_{\mathfrak{so}(2n-2)} \left(\spinor \otimes \spinor\right) = \text{Res}^{\mathfrak{so}(2n)}_{\mathfrak{so}(2n-2)} \left( (\chiral \oplus \antich) \otimes (\chiral \oplus \antich) \right) = (2\chiral \oplus 2\antich) \otimes (2\chiral \oplus 2\antich)\ .
\end{equation}
If $n$ is odd, each product $\chiral\otimes \chiral$ or $\antich\otimes\antich$ on the right contains a single trivial representation of $\mathfrak{so}(d-2)$, giving eight invariants in total. If $n$ is even, the products containing the singlet are $\chiral\otimes\antich$ and $\antich\otimes\chiral$, leading again to eight invariants. So, once again the number of tensor structures does not depend on $d=2n$, but it is twice as large as in the family 
$d=2n+1$ we considered before. 

For even $d$, one may also consider the $\mathfrak{so}(d-2)$-invariants in $\chiral\otimes\chiral$, $\chiral\otimes\antich$ or $\antich\otimes\antich$. All these cases result in two invariants. Indeed, using \eqref{two-step-restrictions}, we have
\begin{equation}
    \text{Res}^{\mathfrak{so}(2n)}_{\mathfrak{so}(2n-2)} \left(\chiral\otimes\chiral\right) = \text{Res}^{\mathfrak{so}(2n)}_{\mathfrak{so}(2n-2)} \left(\chiral\otimes\antich\right) = \text{Res}^{\mathfrak{so}(2n)}_{\mathfrak{so}(2n-2)}(\antich\otimes\antich) = \left(\chiral\oplus\antich\right) \otimes (\chiral\oplus\antich)\ .
\end{equation}
Hence, while the number of four-point tensor structures depends on the spacetime dimension and the type of spinor representations, it is always given by one of the above small number of options.

\paragraph{General Casimir operator.} Let us now describe the Casimir operator for general spinning four-point functions. We denote by $\Delta_i$ the scaling dimensions of the four fields. Out of the four representations $(\Delta_i,\lambda_i)$ of $K = SO(1,1) \times \text{Spin}(d)$, we construct two representations $\rho$, $\sigma$ of the same group by
\begin{equation}\label{reps-rho-sigma}
    \rho = \left(\Delta_1 - \Delta_2,\lambda_1\otimes\lambda_2^w\right), \qquad \sigma = \left(\Delta_3 - \Delta_4,\lambda_3\otimes\lambda_4^w\right)\ .
\end{equation}
Carrier spaces of $\rho$ and $\sigma$ shall be denoted by $W_l$ and $W_r$, respectively. In addition, we will write $2\alpha = \Delta_2 - \Delta_1$ and $2\beta = \Delta_3 - \Delta_4$. Conformal blocks may be regarded as functions
\begin{equation}\label{wavefunctions}
    \psi : A \to (W_l \otimes W_r)^{SO(d-2)}\,,
\end{equation}
where $A$ is the two-dimensional space parametrized by the cross ratios $u$ and $v$. We will find it convenient to use another set of coordinates $(t_1,t_2)$, which in the $s$-channel are related to $(u,v)$ by
\begin{equation}\label{coordinate-changes-1}
    u=\frac{1}{\sinh^2\left(\frac{t_1+t_2}{2}\right)\sinh^2\left(\frac{t_1-t_2}{2}\right)}\,, \qquad v=\coth^2\left(\frac{t_1+t_2}{2}\right)\coth^2\left(\frac{t_1-t_2}{2}\right)\,.
\end{equation}
The $t_i$ are closely related to radial variables $(r,\eta)$ of \cite{Hogervorst:2013sma},
\begin{equation}\label{relation-to-radial-variables}
    r = - e^{-t_1}\,, \qquad \eta = \cosh(t_2)\ .
\end{equation}
In these conventions, the blocks \eqref{wavefunctions} are eigenfunctions of the following Casimir operator
\begin{align}
     H^{\rho,\sigma} &= \partial_{t_1}^2 + \partial_{t_2}^2 +\frac{1 - D'^2_+ - 2\cosh(t_1+t_2)
     D'_+D_+ -  D^2_+}{2\sinh^2(t_1+t_2)}
     + \frac{1 - D'^2_- - 2\cosh(t_1-t_2)D'_-D_- - D^2_-}{2\sinh^2(t_1-t_2)}\nonumber\\[2mm]
       & + \frac{M'_{1a}M'_{1a} + 2\cosh(t_1) M'_{1a}M_{1a}+M_{1a}M_{1a}-\frac14(d-2)(d-4)}{\sinh^2(t_1)}
       \label{universal-Hamiltonian}\\[2mm]
       & + \frac{M'_{2a}M'_{2a} + 2\cosh(t_2) M'_{2a}M_{2a}+M_{2a}M_{2a} - \frac14 (d-2)(d-4)}{\sinh^2(t_2)}-
       \frac12 M^{ab} M_{ab}- \frac{d^2-2d+2}{2}\ .\nonumber
\end{align}
The last equation requires some explanation. Firstly, $\{D,P_\mu,K_\mu,M_{\mu\nu}\}$, $\mu,\nu = 1,\dots,d$, are generators of the conformal group and indices $a,b$ run from 3 to $d$. Every generator $X$ without a prime is interpreted as the matrix $\rho(X)\otimes1$, while a generator with a prime, $X'$, stands for the matrix $1\otimes\sigma(X)$. Finally, we denoted
\begin{equation}
    D_\pm = D \pm i M_{12}\,, \qquad D'_\pm = D' \pm i M'_{12} \ .
\end{equation}
With these rules, $H^{\rho,\sigma}$ is to be viewed as a differential operator in $(t_1,t_2)$ with matrix coefficients. Since the $\mathfrak{so}(d-2)$-indices $a,b$ are always contracted, the operator $H^{\rho,\sigma}$ commutes with $M_{ab} + M'_{ab}$ and is therefore well-defined on the space of invariant functions \eqref{wavefunctions}. We will denote the potential term in the Hamiltonian by $V^{\rho,\sigma}$, i.e. we write the Hamiltonian as 
\begin{equation}
    H^{\rho,\sigma} = \partial_{t_1}^2 + \partial_{t_2}^2 + V^{\rho,\sigma}\ .
\end{equation}
Our next goal now is to spell out explicit formulas for the potentials $V$ in the cases we are interested in, i.e. when two of the 
external representations are fermionic and the other two are scalar. In doing so we must distinguish between the $s$-channel in 
which intermediate bosonic fields are exchanged, and the $u$-channel which involves the exchange of intermediate fermionic 
fields. 

\subsection{Spinor Casimir operator: \texorpdfstring{$s$}{s}-channel}
\label{SS:Spinor Casimir operator: s-channel}

In the $s$-channel, we fuse the fields in \eqref{4pt-function-intro} as $(12)(34)$. Since the scalar fields are identical, \eqref{reps-rho-sigma} implies that $\sigma$ is a trivial representation. Therefore, we may set the primed conformal generators in \eqref{universal-Hamiltonian} to zero to get
\begin{align}\label{s-channel-Hamiltonian}
     H^{(d)}_s &= \partial_{t_1}^2 + \partial_{t_2}^2 +\frac{1 - D^2_+}{2\sinh^2(t_1+t_2)} + \frac{1 - D^2_-}{2\sinh^2(t_1-t_2)}\\
       & + \frac{M_{1a}M_{1a}-\frac14(d-2)(d-4)}{\sinh^2(t_1)} + \frac{M_{2a}M_{2a} - \frac14 (d-2)(d-4)}{\sinh^2(t_2)}- \frac{d^2-2d+2}{2}\ .\nonumber
\end{align}
We wish to compute this operator by evaluating conformal generators in the representation $\rho$. Since there are several cases 
to consider, it pays off to first introduce some building blocks. It will be useful for us to denote the potential appearing in the case of scalar representations (first written in \cite{Isachenkov:2016gim}) by
\begin{equation}\label{scalar-Hamiltonian}
        V^{(d)}_{\text{sc},k} = \frac{1 - 4k^2}{2\sinh^2(t_1+t_2)} + \frac{1 - 4k^2}{2\sinh^2(t_1-t_2)} - \frac{(d-2)(d-4)}{4\sinh^2(t_1)} - \frac{(d-2)(d-4)}{4\sinh^2(t_2)}- \frac{d^2-2d+2}{2}\ .
\end{equation}
In addition, let us also introduce the following two matrix-valued potentials:
\begin{align}
 V_{s,-}^{(d)}&= \frac{1-4\alpha^2}{2}\left(\frac{1}{\sinh^2(t_1+t_2)}+\frac{1}{\sinh^2(t_1-t_2)}\right)\label{eq:Uminus} \\[2pt]
 &- \frac14\begin{pmatrix}(d-2)(d-4)&0\\0&d(d-2)\end{pmatrix}\left(\frac{1}{\sinh^2(t_1)}+\frac{1}{\sinh^2(t_2)}\right) - \frac{d^2-2d+2}{2}\,, \nonumber\\[2pt]
 V_{s,+}^{(d)}&= -2\alpha^2\left(\frac{1}{\sinh^2(t_1+t_2)}+\frac{1}{\sinh^2(t_1-t_2)}\right)
                      -\left(\frac{d-2}{2}\right)^2\left(\frac{1}{\sinh^2(t_1)}+\frac{1}{\sinh^2(t_2)}\right)\label{eq:Uplus}\\[2pt]
 & + 2\alpha \left(\frac{1}{\sinh^2(t_1+t_2)} - \frac{1}{\sinh^2(t_1-t_2)}\right)\sigma_3
                  +\frac{d-2}{2} \left(\frac{1}{\sinh^2(t_1)}-\frac{1}{\sinh^2(t_2)}\right)\sigma_1 - \frac{d^2-2d+2}{2} \ , \nonumber
\end{align}
where one should recall that $2\alpha=\Delta_2-\Delta_1$. According to the previous discussion on spinor representations and the space of four-point tensor structures there are several cases to consider. In particular, we treat odd and even dimensions separately.  

\subsection*{Odd dimensions}

In odd dimensions $d=2n+1$, spinors are Dirac so that in the $s$-channel we have $\lambda_1,\lambda_2 = \spinor$. Inserting explicit formulas for the representations, we obtain the matrix-valued potential
\begin{equation} \label{s-channel-odd-d-potential}
 V_s^{(2n+1)}(t_1,t_2) = V_{s,+}^{(2n+1)}(t_1,t_2)\oplus V_{s,-}^{(2n+1)}(t_1,t_2)\ .
\end{equation}
It consists of two blocks of $2\times 2$ matrices. Our definition of the latter still involves one parameter $\alpha$. In the case of identical fermions considered in the rest of this work, we set $\alpha=0$. For this special value, the potential can be diagonalized. In a basis in which it is diagonal, it reads
\begin{equation}
    V_s^{(2n+1)} = V_{\mathrm{sc},0}^{(2n+1)} \oplus \left(V_{\mathrm{sc},0}^{(2n+3)} + 4n + 2\right) \oplus \left(V_{\mathrm{sc},1/2}^{(2n+1)} - \frac{2n-1}{\sinh^2(t_1)}\right) \oplus \left(V_{\mathrm{sc},1/2}^{(2n+1)} - \frac{2n-1}{\sinh^2(t_2)}\right)\,,
\end{equation}
i.e. the associated Casimir equations come fairly close to splitting into four independent Casimir equations for scalar 
four-point blocks. We will discuss the precise relation below. 

\subsection*{Even dimensions}

Next, we consider $d=2n$ with $n\geq2$. There are several possibilities for the representations $\lambda_1$ and $\lambda_2^w$ to consider, all of which give Hamiltonians that are simply expressed in terms of \eqref{eq:Uminus} and \eqref{eq:Uplus}. We write the potential as $V_s = V_s^{(2n)}$. Then, the matrices $V_s$ for various cases are collected in Table \ref{table-potentials}, with the upper index $d=2n$ being understood. Again, the result is particularly simple for $\alpha=0$. Looking at Table \ref{table-potentials}, it suffices to consider the first two rows, as all the other ones are obtained from them by permutations and direct sums. These are shown in Table \ref{table-potentials-zero-alpha}.

\begin{table}[]
    \centering
\begin{tabular}{| c | c | c | c | c |}
\hline
$\lambda_1$ & $\lambda_2^w$ & number of invariants & $V_s^{(2n)}$, $n$ even & $V_s^{(2n)}$, $n$ odd\\
\hline
$\chiral$ & $\chiral$ & 2 & $V_{s,-}$ & $V_{s,+}$\\[1mm]
$\chiral$ & $\antich$ & 2 & $V_{s,+}$ & $V_{s,-}$\\[1mm]
$\chiral$ & $\spinor$ & 4 & $V_{s,+}\oplus V_{s,-}$ & $V_{s,+}\oplus V_{s,-}$\\[1mm]
$\antich$ & $\chiral$ & 2 & $V_{s,+}$ & $V_{s,-}$\\[1mm]
$\antich$ & $\antich$ & 2 & $V_{s,-}$ & $V_{s,+}$\\[1mm]
$\antich$ & $\spinor$ & 4 & $V_{s,+}\oplus V_{s,-}$ & $V_{s,+}\oplus V_{s,-}$\\[1mm]
$\spinor$ & $\chiral$ & 4 & $V_{s,+}\oplus V_{s,-}$ & $V_{s,+}\oplus V_{s,-}$\\[1mm]
$\spinor$ & $\antich$ & 4 & $V_{s,+}\oplus V_{s,-}$ & $V_{s,+}\oplus V_{s,-}$\\[1mm]
$\spinor$ & $\spinor$ & 8 & $(V_{s,+}\oplus V_{s,-})^{\oplus2}$ & $(V_{s,+}\oplus V_{s,-})^{\oplus2}$\\[1mm]
\hline
\end{tabular}
    \caption{Potentials for various choices of fermions, $s$-channel}
    \label{table-potentials}
\end{table}

\begin{table}[]
    \centering
\begin{tabular}{| c | c | c | c |}
\hline
$\lambda_1$ & $\lambda_2^w$ & $V_s^{(2n)}$, $n$ even & $V_s^{(2n)}$, $n$ odd\\[1mm]
\hline 
$\chiral$ & $\chiral$ &  $V_{\mathrm{sc},0}^{(2n)}\oplus \left(V_{\mathrm{sc},0}^{(2n+2)} + 4n\right)$ & $\left(V_{\mathrm{sc},1/2}^{(2n)} - \frac{2n-2}{\sinh^2(t_1)}\right) \oplus \left(V_{\mathrm{sc},1/2}^{(2n)} - \frac{2n-2}{\sinh^2(t_2)}\right)$\\[3mm]
$\chiral$ & $\antich$ & $\left(V_{\mathrm{sc},1/2}^{(2n)} - \frac{2n-2}{\sinh^2(t_1)}\right) \oplus \left(V_{\mathrm{sc},1/2}^{(2n)} - \frac{2n-2}{\sinh^2(t_2)}\right)$ & $V_{\mathrm{sc},0}^{(2n)} \oplus \left(V_{\mathrm{sc},0}^{(2n+2)} + 4n\right)$\\[3mm]
\hline
\end{tabular}
    \caption{Potentials for various choices of fermions, $\alpha=0$}
    \label{table-potentials-zero-alpha}
\end{table}

\subsection{Spinor Casimir operator: \texorpdfstring{$u$}{u}-channel}
\label{SS:Spinor Casimir operator: u-channel}

We turn to the $u$-channel, in which we fuse the fields in \eqref{4pt-function-intro} as $(14)(23)$. As in the $s$-channel, it is useful to introduce the following two building blocks first: 
\begin{align}
 V_{u,-}^{(d)}& = b_d+\frac{1-4(\alpha-\beta)^2}{8} \left(\frac{1}{\sinh^2\left(\frac{t_1+t_2}{2}\right)} + \frac{1}{\sinh^2\left(\frac{t_1-t_2}{2}\right)}\right) +\frac{(\alpha+\beta)^2}{2} \left(\frac{1}{\cosh^2\left(\frac{t_1+t_2}{2}\right)} + \frac{1}{\cosh^2\left(\frac{t_1-t_2}{2}\right)}\right)\nonumber\\[-2pt]
 &+\frac{\alpha+\beta}{2}\left(\frac{1}{\cosh^2\left(\frac{t_1+t_2}{2}\right)} - \frac{1}{\cosh^2\left(\frac{t_1-t_2}{2}\right)}\right)\,\sigma_3
       +\frac{d-2}{2}\left(\frac{\cosh(t_2)}{\sinh^2(t_2)} + \frac{\cosh(t_1)}{\sinh^2(t_1)}\right)\sigma_1\,,
 \label{eq:plus}\\
 V_{u,+}^{(d)}& =
 b_d-\frac{(\alpha-\beta)^2}{2} \left(\frac{1}{\sinh^2\left(\frac{t_1+t_2}{2}\right)} + \frac{1}{\sinh^2\left(\frac{t_1-t_2}{2}\right)}\right) 
                +\frac{4(\alpha+\beta)^2-1}{8}\left(\frac{1}{\cosh^2\left(\frac{t_1+t_2}{2}\right)} + \frac{1}{\cosh^2\left(\frac{t_1-t_2}{2}\right)}\right)
 \nonumber\\[2pt]
 &-\frac{\alpha-\beta}{2} \left(\frac{1}{\sinh^2\left(\frac{t_1+t_2}{2}\right)} - \frac{1}{\sinh^2\left(\frac{t_1-t_2}{2}\right)}\right) \,\sigma_3
       +\frac{d-2}{2}\left(\frac{\cosh(t_2)}{\sinh^2(t_2)} - \frac{\cosh(t_1)}{\sinh^2(t_1)}\right)\sigma_1\,,
 \label{eq:minus}
\end{align} 
where the first term $b_d$ is a shorthand for 
\begin{equation}
    b_d=-\frac{(d-2)^2}{4}\left(\frac{1}{\sinh^2(t_1)} + \frac{1}{\sinh^2(t_2)}\right)-\frac{3d^2-3d+2}{8} \ .
\end{equation}
We consider representations
\begin{equation}
    \rho = \left(-2\alpha, \lambda_1\right)\,, \qquad \sigma = \left(2\beta, \lambda_2\right)\,,
\end{equation}
where $\lambda_1,\lambda_2\in\{\chiral,\antich,\spinor\}$. The conformal field theory case has $2\alpha = -2\beta = \Delta_\phi - \Delta_\psi$, and we shall specialize to these values later. We use the general formula for the spinning Hamiltonian \eqref{universal-Hamiltonian}. Once again we need to distinguish between odd and even $d$. 

\subsection*{Odd dimensions}

In odd dimensions $d=2n+1$, spinors are Dirac and we have $\lambda_1,\lambda_2 = \spinor$. Inserting the explicit constructions 
of the relevant representation matrices, the $u$-channel potential becomes 
\begin{equation}\label{u-channel-odd-d-potential}
 V_u^{(2n+1)}(t_1,t_2) = V_{u,+}^{(2n+1)}(t_1,t_2)\oplus V_{u,-}^{(2n+1)}(t_1,t_2)\ .
\end{equation}
The case $\alpha=-\beta$, which occurs in our application, is particularly simple. Indeed, with this choice, the two building 
blocks become 
\begin{equation}
    V_{u,-}^{(d)}(t_1,t_2) \cong \bigoplus_\pm \left(\frac14\left(V_{\textrm{sc},2\alpha}^{(2)}\left(\frac{t_1}{2},\frac{t_2}{2}\right)+1\right) \pm \frac{d-2}{2}\left(\frac{\cosh(t_2)}{\sinh^2(t_2)} + \frac{\cosh(t_1)}{\sinh^2(t_1)}\right) + b_d\right)\,,
\end{equation}
and
\begin{align}
    V_{u,+}^{(d)} = & -\frac{(d-2)^2}{4}\left(\frac{1}{\sinh^2(t_1)} + \frac{1}{\sinh^2(t_2)}\right) \nonumber\\
    & - 2\alpha^2 \left(\frac{1}{\sinh^2\left(\frac{t_1+t_2}{2}\right)} + \frac{1}{\sinh^2\left(\frac{t_1-t_2}{2}\right)}\right) 
            -\frac18\left(\frac{1}{\cosh^2\left(\frac{t_1+t_2}{2}\right)} + \frac{1}{\cosh^2\left(\frac{t_1-t_2}{2}\right)}\right) \label{potential-general-d}\\[2pt]
 & - \alpha\left(\frac{1}{\sinh^2\left(\frac{t_1+t_2}{2}\right)} - \frac{1}{\sinh^2\left(\frac{t_1-t_2}{2}\right)}\right) \,\sigma_3
       +\frac{d-2}{2}\left(\frac{\cosh(t_2)}{\sinh^2(t_2)} - \frac{\cosh(t_1)}{\sinh^2(t_1)}\right)\sigma_1 -\frac{3d^2-3d+2}{8} \ .\nonumber
\end{align}

\subsection*{Even dimensions}

Next, we consider $d=2n$ with $n\geq2$. Again, there are nine possible Hamiltonians corresponding to different choices of $\lambda_1$ and $\lambda_2$. The resulting potentials are collected in Table \ref{table-potentials-u-channel}.

\begin{table}[]
    \centering
\begin{tabular}{| c | c | c | c | c |}
\hline
$\lambda_1$ & $\lambda_2$ & number of invariants & $V^{(2n)}$, $n$ even & $V^{(2n)}$, $n$ odd\\
\hline
$\chiral$ & $\chiral$ & 2 & $V_{u,-}$ & $V_{u,+}$\\
$\chiral$ & $\antich$ & 2 & $V_{u,+}$ & $V_{u,-}$\\
$\chiral$ & $\spinor$ & 4 & $V_{u,+}\oplus V_{u,-}$ & $V_{u,+}\oplus V_{u,-}$\\
$\antich$ & $\chiral$ & 2 & $V_{u,+}$ & $V_{u,-}$\\
$\antich$ & $\antich$ & 2 & $V_{u,-}$ & $V_{u,+}$\\
$\antich$ & $\spinor$ & 4 & $V_{u,+}\oplus V_{u,-}$ & $V_{u,+}\oplus V_{u,-}$\\
$\spinor$ & $\chiral$ & 4 & $V_{u,+}\oplus V_{u,-}$ & $V_{u,+}\oplus V_{u,-}$\\
$\spinor$ & $\antich$ & 4 & $V_{u,+}\oplus V_{u,-}$ & $V_{u,+}\oplus V_{u,-}$\\
$\spinor$ & $\spinor$ & 8 & $(V_{u,+}\oplus V_{u,-})^{\oplus2}$ & $(V_{u,+}\oplus V_{u,-})^{\oplus2}$\\
\hline
\end{tabular}
    \caption{Potentials for various choices of fermions for $d$ even, $u$-channel}
    \label{table-potentials-u-channel}
\end{table}

\subsection{Conformal blocks and their analytic continuation in dimension}
\label{SS:Analytic continuation and radial coordinates}

We summarize the findings of previous sections and write the prescription for scalar-fermion conformal blocks in non-integer dimensions, as well as how position-space conformal correlators are to be expanded in them. Consider the four-point function
\begin{equation}\label{eq:FourPoint_Structure}
    \vev{\Psib^a(x_1)\Psi^b(x_2)\Phi(x_3)\Phi(x_4)} = \delta^{ab}\, \left(\Tds_1\,f_1(u,v) + \Tds_2\,f_2(u,v)  \right)\ .
\end{equation}
We included the flavor indices $a,b$ in view of the analysis of the GNY model in the following sections. These indices play no role in the present section. The expression \eqref{eq:FourPoint_Structure} applies to all fermion types when restricted to the appropriate subset of indices, see Appendix \ref{AA:Other spinor types} for more details. The two tensor structures $\mathbb{T}_{1,2}$ are given by
\begin{equation}\label{eq:FourPoint_TensorStructures}
        \Tds_1 = \frac{\slashed{x}_{12}}{(x_{12}^2)^{\Delta_\psi+1/2}(x_{34}^2)^{\Delta_\phi}}\,, \qquad \Tds_2 = \frac{\slashed{x}_{24}\slashed{x}_{43}\slashed{x}_{31}}{(x_{12}^2)^{\Delta_\psi}(x_{34}^2)^{\Delta_\phi+1/2}|x_{13}||x_{24}|}\,,
\end{equation}
where the slash denotes contraction with $\gamma$-matrices. The two reduced functions $f_{1,2}$ do not yet decompose into wavefunctions $\psi$ - for this an appropriate ‘change of basis' is required. Following the standard conventions, we set
\begin{equation}\label{eq:CrossRatios}
    u = \frac{x_{12}^2 x_{34}^2}{x_{13}^2 x_{24}^2}\,,\qquad v = \frac{x_{14}^2 x_{23}^2}{x_{13}^2 x_{24}^2}\ .
\end{equation}

\subsection*{\texorpdfstring{$s$}{s}-channel}

For the above correlator, $s$-channel blocks that we are interested in are eigenfunctions of the operator
\begin{equation}\label{final-s-channel-Hamiltonian}
    \mathcal{H}^{(d)}_s = \partial_{t_1}^2 + \partial_{t_2}^2 + \mathcal{V}^{(d)}_s\,, \qquad \mathcal{V}_s^{(d)} = V_{\mathrm{sc},0}^{(d)} \oplus \left(V_{\mathrm{sc},0}^{(d+2)} + 2d\right)\ .
\end{equation}
They correspond to parity-invariant blocks in three dimensions and to blocks involving one chiral and one anti-chiral field in $d=4$. The form of the potential makes it clear that these blocks are simply the scalar conformal blocks in $d$ and $(d+2)$ dimensions. Making the appropriate change of basis between wavefunctions $\psi$ and position-space conformal blocks, see Appendix \ref{AA:Position space Casimir equations in the s-channel}, we learn that the reduced correlator decomposes simply as
\begin{equation}
    \binom{f_1}{f_2} = \begin{pmatrix}
        1 & \frac{v-u-1}{2u}\\
        0 & \frac{1}{\sqrt{u}}
    \end{pmatrix} \sum_{\mathcal{O}_{\Delta,J}} 2^{-J}  \begin{pmatrix}
       \bigl( (\lambda_{\phi\phi\mathcal{O}_{\Delta,J}} \lambda_{\bar\psi\psi\mathcal{O}_{\Delta,J}})_1 + (\lambda_{\phi\phi\mathcal{O}_{\Delta,J}} \lambda_{\bar\psi\psi\mathcal{O}_{\Delta,J}})_2 \bigl)g^{(d)}_{\Delta,J}\\
        2 (\lambda_{\phi\phi\mathcal{O}_{\Delta,J}} \lambda_{\bar\psi\psi\mathcal{O}_{\Delta,J}})_2\, g^{(d+2)}_{\Delta+1,J-1}
    \end{pmatrix}\,,
\end{equation}
where the scalar conformal blocks $g^{(d)}_{\Delta,J}$ are those of \cite{Hogervorst:2013sma}, normalized as in equation \eqref{eq:ScalarBlockNormalization}. Indices on the products of OPE coefficients correspond to the two three-point tensor structures for $\langle\bar\psi\psi\mathcal{O}\rangle$, see the discussion around equation \eqref{eq:CFTDataSOPEExpansion}. As anticipated, we observe that the dimension $d$ only enters through the $d$-dependence of the scalar four-point blocks and hence our $s$-channel blocks are indeed smooth. 

\subsection*{\texorpdfstring{$u$}{u}-channel}

In the $u$-channel, the blocks are eigenfunctions of the operator
\begin{equation}\label{final-u-channel-Hamiltonian}
    \mathcal{H}^{(d)}_u = \partial_{t_1}^2 + \partial_{t_2}^2 + V_{u,+}^{(d)}\ .
\end{equation}
The formula \eqref{potential-general-d} for the potential provides an analytic continuation of Casimir equations to non-integer dimensions. To find eigenfunctions of \eqref{final-u-channel-Hamiltonian}, we first pass to radial coordinates \eqref{relation-to-radial-variables}, in which the operator becomes
\begin{align}
 \mathcal{H}_u^{(d)}
 &= r^2\partial_r^2+r\partial_r
 +(\eta^2-1)\partial_\eta^2+\eta\partial_\eta \nonumber \\[2pt]
 &+\frac{16\alpha^2r\bigl[(1+r^2)\eta+2r\bigr]}{\left(1+r^2+2r\eta\right)^2}+\frac{r\bigl[(1+r^2)\eta-2r\bigr]}{\left(1+r^2-2r\eta\right)^2}+(d-2)^2\left( \frac{1}{4(1-\eta^2)} -\frac{r^2}{(1-r^2)^2}\right)\label{radial-u-channel-Hamiltonian}\\[2pt]
 & - (d-2) \left(\frac{\eta}{2(1-\eta^2)} - \frac{r(1+r^2)}{(1-r^2)^2}\right) \sigma_1 + \frac{8i\alpha r(1-r^2)\sqrt{1-\eta^2}}{\left(1+r^2+2r\eta\right)^2}\sigma_3 -\frac{3d^2-3d+2}{8}\ . \nonumber
\end{align}
To write \eqref{radial-u-channel-Hamiltonian}, we used the inverse change of variables
\begin{equation}
    t_1 = -\log(r) + i\pi\,, \qquad t_2 = -i\theta\,, \qquad \eta = \cos(\theta)\,, \qquad \sqrt{1-\eta^2} = \sin(\theta)\ .
\end{equation}
Making different choices for branches of $\log$ and the square root leads to a slightly different operator. The eigenvalue problem for \eqref{radial-u-channel-Hamiltonian},
\begin{equation}\label{eigenvalue-problem-Hu}
    \mathcal{H}_u^{(d)} \psi = \left( \Delta(\Delta-d) + \ell (\ell+d-1) + \frac{d(d-1)}{8}\right)\psi\,,
\end{equation}
is supplemented by the boundary conditions for two linearly independent solutions
\begin{align}\label{psi1-boindary-cond}
    & \psi_1 =  \frac{1}{\sqrt{2}} \binom{1}{1} r^{\Delta-\frac{d}{2}} \left(\frac{1-\eta}{2}\right)^{\frac{d-2}{4}} \left(\frac{1+\eta}{2}\right)^{\frac{d}{4}} P^{\left(\frac{d-3}{2},\frac{d-1}{2}\right)}_\ell(\eta) + \dots\equiv \psi_1^{(0)} + \dots\,,\\[4pt]
    & \psi_2 = \frac{1}{\sqrt{2}} \binom{1}{-1} r^{\Delta-\frac{d}{2}} \left(\frac{1-\eta}{2}\right)^{\frac{d}{4}} \left(\frac{1+\eta}{2}\right)^{\frac{d-2}{4}} P^{\left(\frac{d-1}{2},\frac{d-3}{2}\right)}_\ell(\eta) + \dots \equiv \psi_2^{(0)} + \dots\,,\label{psi2-boindary-cond}
\end{align}
where $P^{(a,b)}_n$ denote Jacobi polynomials. The expansion multiplying the leading solution is in integer powers of $r$. The Casimir differential operator, its eigenvalues and the boundary conditions we impose uniquely characterize the block. We see that each of these three ingredients is analytic in the dimension parameter $d$ and therefore our $u$-channel blocks possess a smooth extension to non-integer $d$. 
\smallskip

\paragraph{Example.} We display the first-order expansion for the $\psi_1$ block with $\ell=0$. As a component-wise product,
\begin{align*}
    \psi_1 & = \psi_1^{(0)} \Big( 1 + \frac{r}{(2\Delta+1)(d-2\Delta-1)}\Big(\bigl(16\alpha^2 + 2d\Delta + d - 4\Delta -1\\[3pt]
    & -\left(16 \alpha ^2+1\right) (d-2 \Delta -1)\eta \bigl)\binom{1}{1} + 8i\alpha ((2\Delta+1-d)\eta + 2\Delta) \sqrt{\frac{1-\eta}{1+\eta}} \binom{1}{-1}\Big) + O(r^2)\Big) \ .
\end{align*}
To decompose the four-point function \eqref{eq:FourPoint_Structure}, we make the change of coordinates
\begin{equation}\label{u1u2-zzb-change-of-variables}
     u=\tanh^2\left(\frac{t_1+t_2}{2}\right)\tanh^2\left(\frac{t_1-t_2}{2}\right)\,, \qquad v=\frac{1}{\cosh^2\left(\frac{t_1+t_2}{2}\right)\cosh^2\left(\frac{t_1-t_2}{2}\right)}\ .
\end{equation}
Then, the relation between conformal blocks and functions $\psi$ is given by $f = S_d \psi$, where
\begin{align}\label{Sd-transformation}
S_d & = \frac{e^{i\pi\frac{d+2}{4}}\,\left(\frac{\cosh(t_2)-\cosh(t_1)}{2}\right)^{\Delta_\phi+\Delta_\psi}}{2^{\frac52}\,(\sinh(t_1)\sinh(t_2))^{\frac d2}\sqrt{\cosh(t_1)+\cosh(t_2)}}\\
& \hskip3cm\begin{pmatrix}
(\sinh(t_1) + \sinh(t_2))\cosh\left(\frac{t_1-t_2}{2}\right) & (\sinh(t_2) - \sinh(t_1))\cosh\left(\frac{t_1+t_2}{2}\right)\\
(\sinh(t_2) - \sinh(t_1))\cosh\left(\frac{t_1-t_2}{2}\right) & (\sinh(t_1) + \sinh(t_2))\cosh\left(\frac{t_1+t_2}{2}\right)
\end{pmatrix} \ . \nonumber
\end{align}
More precisely, the CFT data that we extract in Section \ref{subsubsec:CFTDataUChannel} are defined by
\begin{equation}
    \binom{f_1}{f_2} = \sum_{\mathcal{O}} \sum_{\chi=\pm} \left(\lambda_{\bar\psi\phi\mathcal{O}} \lambda_{\phi\psi\mathcal{\bar O}}\right)_\chi N_\chi S_d \psi_\chi\,, \qquad N_+ = \frac{(-1)^\ell 2^{2\Delta+\frac12} \ell!}{\left(\frac{d-1}{2}\right)_\ell}\,, \quad N_- = \frac{(-1)^{\ell+1} 2^{2\Delta+\frac32} \ell!}{\left(\frac{d-1}{2}\right)_\ell + \left(\frac{d+1}{2}\right)_\ell} \,,
\end{equation}
where $\psi_\pm = \psi_1\mp i\psi_2$ are linear combinations of solutions given in our equations \eqref{psi1-boindary-cond}-\eqref{psi2-boindary-cond}. This concludes the discussion of blocks and we can now turn to applications. 
\section{Correlation functions in Yukawa CFTs}
\label{sec:ApplicationsInYukawaCFTs}

As we explained in the introduction, the previous analysis of fermionic conformal blocks for non-integer 
dimension $d$ is mostly motivated by applications in Yukawa CFTs. We will introduce this class of theories
in the first subsection and review some of their salient features. Most importantly, we shall discuss the 
Wilson--Fisher--Yukawa (WFY) fixed points which can be accessed perturbatively by considering the model in $d=4-
\varepsilon$ dimensions. The main result of this section is a complete calculation of the four-point 
correlation function with two bosonic and two fermionic fields, presented in the second subsection. We will 
perform this computation to $\mathrm{O}(\varepsilon^2)$. The contributions from all relevant Feynman 
integrals are finally collected in the third subsection to obtain explicit expressions for the 
four-point correlator at the WFY fixed point.

\subsection{Review of Yukawa CFTs}
\label{subsec:YukawaCFTs}

We first review Yukawa CFTs and their WFY fixed point. In some of the explicit formulas below we 
shall focus on the special case of the Gross--Neveu--Yukawa (GNY) model for simplicity.

\subsubsection{The action of Yukawa models}
\label{subsubsec:TheAction}

Our starting point is the following Euclidean action with $N$ real scalars and $N_f$ four-component Dirac fermions:
\begin{equation}
    S
    =
    \int d^d x\,
    \biggl(
    \frac{1}{2} \pd_\mu \phi^I \pd_\mu \phi^I
    +
    \psib^a \spd \psi^a
    +
    \frac{1}{4!} \lambda_0^{IJKL} \phi^I \phi^J \phi^K \phi^L
    +
    g_0\, \psib^a ( \Gamma^I )^{ab} \phi^I \psi^b
    \biggr)\,,
    \label{eq:Action}
\end{equation}
where $I=1, \ldots, N$ and $a=1, \ldots, N_f$. The fields in \eqref{eq:Action} are bare fields, and the scalar mass is tuned to criticality. These models have been extensively studied in the literature; see, e.g., \cite{Zinn-Justin:1991ksq,Fei:2016sgs,Zerf:2017zqi,Erramilli:2022kgp,Pannell:2023tzc,Jack:2024sjr,Mitchell:2025oao}. The Yukawa interactions are controlled by the matrices $\Gamma^I$, which we decompose as
\begin{equation}
    (\Gamma^I)^{ab} = \mathds{1}_4\, (\Sigma_S^I)^{ab} + i\, \gamma_5\, (\Sigma_P^I)^{ab}\,.
    \label{eq:GammaMatrices}
\end{equation}
With the quartic interaction \eqref{eq:ONCoupling}, the scalar sector of \eqref{eq:Action}, obtained by setting $g_0=0$ or formally taking $N_f\to0$, reduces to the familiar $\mathrm{O}(N)$ model. We take the flavor $\Sigma$-matrices to be Hermitian,
\begin{equation}
    \bigl(\Sigma_S^I\bigr)^\dagger=\Sigma_S^I\,,
    \qquad
    \bigl(\Sigma_P^I\bigr)^\dagger=\Sigma_P^I\,.
    \label{eq:YukawaFlavorHermiticity}
\end{equation}
For the parity-invariant models considered here, we choose fields of definite parity, so that
\begin{align}
    & \Sigma_S^I = 0\,, \text{ if } \phi^I \text{ is a pseudoscalar}\,,
    \label{eq:SigmaPseudoscalar} \\
    & \Sigma_P^I = 0\,, \text{ if } \phi^I \text{ is a scalar}\,.
    \label{eq:SigmaScalar}
\end{align}
The $\Sigma$-matrices have dimension $N_f \times N_f$ and carry flavor indices $a,b$, allowing mixing between fermions.
Using \eqref{eq:GammaMatrices} and the Hermiticity assumptions, the $\Gamma$-matrices obey the following identity:\footnote{See Appendix \ref{app:SpinorConventions} for our conventions, in particular regarding $\gamma$-matrices.}
\begin{equation}
    \Gamma\, \gamma_\mu = \gamma_\mu\, \Gamma^{\dagger}\,,
    \label{eq:CommutationRule}
\end{equation}
where we have suppressed the indices for compactness.
We label the $N_S$ scalars first:
\begin{equation}
    I=1,\ldots,N_S,N_S+1,\ldots,N_S+N_P\,,
    \qquad
    N=N_S+N_P\,,
    \label{eq:ScalarIndices}
\end{equation}
with $N_S$ ($N_P$) the number of scalars (pseudoscalars).
Important models are encoded in \eqref{eq:Action} through the matrices $\Gamma^I$:
\begin{align}
    & \text{Gross--Neveu--Yukawa (GNY):} && (N_S,N_P)=(1,0) \text{ with } \Sigma_S = \mathds{1}_{N_f}\,,
    \label{eq:GNY_Sigma} \\
    & \text{Nambu--Jona-Lasinio--Yukawa (NJLY):} && (N_S,N_P)=(1,1) \text{ with } \Sigma_S^1 = \Sigma_P^2 = \mathds{1}_{N_f}\,,
    \label{eq:NJLY_Sigma} \\
    & \text{Chiral Heisenberg (cH):} && (N_S,N_P)=(3,0) \text{ with } \Sigma_S^I = \sigma^I \otimes \mathds{1}_{N_f/2}\,,
    \label{eq:cH_Sigma}
\end{align}
where the remaining matrices vanish and $\sigma^I$ are the Pauli matrices; the displayed cH realization requires even integer $N_f$.
We restrict the quartic interaction to the $\mathrm{O}(N)$-invariant form
\begin{equation}\label{eq:ONCoupling}
    \lambda_0^{IJKL} = \frac{\lambda_0}{3} \left(\delta^{IJ} \delta^{KL} + \delta^{IK} \delta^{JL} + \delta^{IL} \delta^{JK}\right)\,.
\end{equation}
In $d=4-\veps$, the dimensionless renormalized couplings are defined by
\begin{equation}
    g_0=\mu^{\veps/2}Z_g g\,,
    \qquad
    \lambda_0=\mu^{\veps}Z_\lambda\lambda\,.
    \label{eq:BareCouplings}
\end{equation}
Here, $\mu$ is the renormalization scale. We set $\mu=1$ in the coordinate-space expressions below.

\subsubsection{The Wilson--Fisher--Yukawa fixed point}
\label{subsubsec:TheWilsonFisherYukawaFixedPoint}

In the following sections, we study \eqref{eq:Action} at the WFY fixed point. A perturbative description is obtained by working in $d=4-\veps$, with $0<\veps\ll 1$ \cite{Zinn-Justin:1991ksq,Rosenstein:1993zf,Fei:2016sgs}. The interacting fixed point approaches the Gaussian fixed point as $\veps\to0$. The resulting expansion can be formally extrapolated to $\veps=1$ to study the three-dimensional critical theory.

The $\beta$-functions for the couplings $g$ and $\lambda$ are known beyond the two-loop order required here \cite{Zerf:2017zqi,Jack:2024sjr}; the two-loop expressions can be found, e.g., in \cite{Fei:2016sgs}.
For simplicity, we focus on the GNY case $N=1$ from now on, while keeping $N_f$ arbitrary.
The other models can be treated similarly.
The associated fixed point in the minimal-subtraction scheme and with the coupling normalization of \eqref{eq:Action} is given by
\begin{align}
    \frac{g_\star^2}{16 \pi^2}
    &=
    \frac{\veps}{2} \frac{1}{3+2 N_f}
    +
    \frac{\veps^2}{432} \frac{441 + 66 Q_f + 4 N_f (258 - 2 N_f + Q_f)}{(3+2N_f)^3}
    +
    \mathrm{O}(\veps^3)\,,
    \label{eq:WFY_gstar} \\
    \frac{\lambda_\star}{16 \pi^2}
    &=
    \frac{\veps}{6} \frac{3-2N_f + Q_f}{3 + 2N_f}
    +
    \frac{\veps^2}{108(3+2N_f)^3} \notag \\
    &\phantom{=\ } \times
    \Biggl[
        306+1545N_f+172N_f^2-48N_f^3
        +\frac{
            918-1269N_f+5490N_f^2+1240N_f^3+96N_f^4
        }{Q_f}
    \Biggr]
    +
    \mathrm{O}(\veps^3)\,,
    \label{eq:WFY_lambdastar}
\end{align}
where we have defined for compactness
\begin{equation}\label{eq:WFY_Qf}
    Q_f = \sqrt{9 + 4N_f (33 + N_f)}\,.
\end{equation}
We select the positive-quartic branch, which is infrared stable on the mass-tuned critical surface for sufficiently small positive $\veps$.

\subsubsection{Correlation functions of local operators}
\label{subsubsec:CorrelationFunctionsOfLocalOperators}

We are interested in correlation functions involving the lowest-lying scalar and fermionic operators of the theory.
We introduce renormalized, unit-normalized operators through
\begin{equation}
    \Phi (x) = \frac{Z_{\phi}^{-1/2}}{\sqrt{n_\phi}} \phi (x)\,,
    \label{eq:Phi_Definition}
\end{equation}
for the scalar field, and
\begin{equation}
    \Psi^a (x) = \frac{Z_{\psi}^{-1/2}}{\sqrt{n_\psi}} \psi^a (x)\,,
    \qquad
    \Psib^a (x) = \frac{Z_{\psi}^{-1/2}}{\sqrt{n_\psi}} \psib^a (x)\,,
    \label{eq:PsiAndPsib_Definition}
\end{equation}
for the fermions, with $n_{\phi}, n_{\psi}$ normalization constants.
We introduce independent commuting polarization spinors through
\begin{equation}
    \psib^a (x) = \bar{s}^A \psib^a_A(x)\,,
    \qquad
    \psi^a (x) = \psi^{a,A}(x)s_A\,,
    \label{eq:PolarizationSpinors_Definition}
\end{equation}
where $A=1,\ldots,4$ labels the spinor indices.
Spinor matrices carry the index at the fermion point on the left and the index at the antifermion point on the right.
We use the shorthand
\begin{equation}
    \bar{s}_1 M s_2
    =
    \bar{s}_1^A M^B{}_{A} \, s_{2,B}\,.
    \label{eq:SpinorMatrixContraction}
\end{equation}
Thus the matrix products below are ordered from the fermion point to the antifermion point.
The positive constants $n_\phi$ and $n_\psi$ fix the two-point functions to
\begin{align}
    \vev{\Phi (x_1) \Phi (x_2)}
    &=
    \frac{1}{x_{12}^{2\Delta_\phi}}\,,
    \label{eq:Phi_TwoPoint} \\
    \vev{\Psib^a (x_1) \Psi^b (x_2)}
    &=
    \delta^{ab}
    \frac{\left(\bar{s}_1\,\slashed{x}_{12}\,s_2\right)}
         {x_{12}^{2(\Delta_\psi+1/2)}}\,.
    \label{eq:Psi_TwoPoint}
\end{align}
These conventions are consistent with the free fermion propagator defined in \eqref{eq:Fermions_Propagator}.
The normalization constants and scaling dimensions are gathered in Appendix \ref{app:OtherCorrelators}.

\subsection{Four-point function \texorpdfstring{$\vev{\Psib \Psi \Phi \Phi}$}{<Psib Psi Phi Phi>} to order \texorpdfstring{$\mathrm{O}(\varepsilon^2)$}{O(e2)}}
\label{subsec:FourPointFunctionOfScalarsAndFermions}

We now consider the four-point function \eqref{eq:FourPoint_Structure} involving two elementary scalars and two elementary fermions.

\subsubsection{Connected correlator and perturbative expansion}
\label{subsubsec:ConnectedCorrelatorAndPerturbativeExpansion}

Parity and the discrete chiral symmetry of the GNY model restrict the correlator to the form \eqref{eq:FourPoint_Structure}. The two tensor structures \eqref{eq:FourPoint_TensorStructures} depend on $\veps$ through the physical scaling dimensions $\Delta_\phi$ and $\Delta_\psi$. Our goal is to determine the reduced correlation functions $f_1(u,v)$ and $f_2(u,v)$ perturbatively around $\veps=0$. They admit the expansion
\begin{equation}
    f_i(u,v)
    =
    \sum_{\ell=0}^{\infty}
    \veps^\ell f_i^{(\ell)}(u,v)\,.
    \label{eq:f_PerturbativeExpansion}
\end{equation}

The correlator splits into disconnected and connected contributions,
\begin{equation}
    \vev{\Psib^a_1\Psi^b_2\Phi_3\Phi_4}
    =
    \vev{\Psib^a_1\Psi^b_2\Phi_3\Phi_4}_{\text{disc}}
    +
    \vev{\Psib^a_1\Psi^b_2\Phi_3\Phi_4}_{\text{conn}}\,,
    \label{eq:FourPoint_ConnectedAndDisconnected}
\end{equation}
where $(\Phi_i,\Psi_i,\Psib_i) = (\Phi(x_i),\Psi(x_i),\Psib(x_i))$.
For unit-normalized operators, the disconnected contribution is
\begin{equation}
    \vev{\Psib^a_1\Psi^b_2\Phi_3\Phi_4}_{\text{disc}}
    =
    \vev{\Psib^a_1\Psi^b_2}\vev{\Phi_3\Phi_4}
    =
    \delta^{ab}\left(\bar{s}_1\Tds_1s_2\right)\,.
    \label{eq:FourPoint_Disconnected}
\end{equation}
This is the correlator of independent generalized free fields with physical scaling dimensions $\Delta_\phi$ and $\Delta_\psi$.
Since the connected contribution starts at $g_\star^2=\mathrm{O}(\veps)$, we have
\begin{equation}
    f_1^{(0)}(u,v)
    =
    f_1^{\text{(disc)}}(u,v)
    =
    1\,,
    \qquad
    f_2^{(0)}(u,v)
    =
    f_2^{\text{(disc)}}(u,v)
    =
    0\,.
    \label{eq:f_LeadingOrder}
\end{equation}
The disconnected reduced functions are exact, with their dependence on the physical dimensions contained entirely in $\Tds_1$.

The scaling dimensions admit expansions around their $d$-dimensional free values,
\begin{equation}
    \Delta_\phi
    =
    \frac{d-2}{2}+\veps\gamma_\phi^{(1)}+\mathrm{O}(\veps^2)\,,
    \qquad
    \Delta_\psi
    =
    \frac{d-1}{2}+\veps\gamma_\psi^{(1)}+\mathrm{O}(\veps^2)\,,
    \label{eq:ScalingDimensions}
\end{equation}
with $d=4-\veps$.
At the WFY fixed point, the first-order anomalous dimensions are
\begin{equation}
    \gamma_\phi^{(1)}
    =
    \frac{N_f}{3+2N_f}\,,
    \qquad
    \gamma_\psi^{(1)}
    =
    \frac{1}{4(3+2N_f)}\,.
    \label{eq:ExternalAnomalousDimensions_OneLoop}
\end{equation}
Only these first-order shifts are needed to extract the connected reduced functions through $\mathrm{O}(\veps^2)$.

We retain the full scaling dimensions in the tensor structures and perform the final expansion in $\veps$ after projecting the connected correlator.
To this end, we define the spinor matrix $\Ads$ by
\begin{equation}
    \vev{\Psib^a_1\Psi^b_2\Phi_3\Phi_4}_{\text{conn}}
    =
    \delta^{ab}\, \left( \bar{s}_1\Ads s_2 \right)\,.
    \label{eq:ShorthandConnectedCorrelator_Definition}
\end{equation}
It satisfies the exact decomposition
\begin{equation}
    \Ads
    =
    \Tds_1\bigl(f_1(u,v)-1\bigr)
    +
    \Tds_2 f_2(u,v)\,.
    \label{eq:Ads_Definition}
\end{equation}
Using the projectors \eqref{projectors}, we obtain
\begin{equation}
    f_i(u,v)-\delta_{i1}
    =
    \tau\left(P_i\Ads\right)\,,
    \qquad i=1,2\,.
    \label{eq:f_AsAFunctionOfAds}
\end{equation}
The coefficients $f_i^{(\ell)}$ are obtained by inserting the fixed-point data and expanding these expressions in $\veps$.
For separated noncollinear points, we use the Euclidean conformal frame 
\begin{equation}
    (x_1,x_3,x_4)\to(0,1,\infty)\,,
    \qquad
    x_2\to
    \biggl(
        \frac{1+ u - v}{2},
        \frac{\sqrt{|(1 + u -v)^2 - 4 u|}}{2},
        0,0
    \biggr)\,.
    \label{eq:ConformalFrame}
\end{equation}
Here $1$ denotes $(1,0,0,0)$, and the insertion at infinity is understood as the limit $\lim_{|x_4|\to\infty}(x_4^2)^{\Delta_\phi}\Phi(x_4)$ in the renormalized correlator.

\begin{table}[t]
\centering
\caption{
The following Feynman diagrams contribute to the connected correlator up to $\mathrm{O}(\veps^2)$ at the fixed point, for one real scalar.
}
\begin{tabular}{ccc}
\hline
Designation & Diagrams & Coupling order \\
\hline
$H$ & \DiagramOne $\ +\ (3 \leftrightarrow 4)$ & $g^2 \sim \veps$ \\
\hline
Self-energy & \DiagramSEOne \DiagramSETwo $\ +\ (3 \leftrightarrow 4)$ & $g^4 \sim \veps^2$ \\
 & \DiagramSEThree \DiagramSEFour $\ +\ (3 \leftrightarrow 4)$ & $g^4 \sim \veps^2$ \\
 & \DiagramSEFive $\ +\ (3 \leftrightarrow 4)$ & $g^4 \sim \veps^2$ \\ \hline
Vertex diagrams & \DiagramSix \DiagramSeven $\ +\ (3 \leftrightarrow 4)$ & $g^4 \sim \veps^2$ \\ \hline
$H^2$ & \DiagramFour $\ +\ (3 \leftrightarrow 4)$ & $g^4 \sim \veps^2$ \\
\hline
$XH$ & \DiagramThree & $g^2 \lambda \sim \veps^2$ \\ \hline
\end{tabular}
\label{table:Diagrams}
\end{table}

\subsubsection{Feynman diagrams}
\label{subsubsec:FeynmanDiagrams}

Up to $\mathrm{O}(\veps^2)$, the connected correlator is obtained from the diagrams listed in Table \ref{table:Diagrams}, together with the required renormalization counterterms.
After renormalization, it takes the form
\begin{equation}
    \vev{\Psib^a_1\Psi^b_2\Phi_3\Phi_4}_{\text{conn}}
    =
    \frac{\delta^{ab}}{n_\psi n_\phi}
    \left(g^2 A+g^4 B+g^2\lambda C+\ldots\right)\,,
    \label{eq:FourPoint_PerturbativeExpansion}
\end{equation}
where $A$, $B$ and $C$ include the polarization spinors.
Since $g_\star^2=\mathrm{O}(\veps)$, we retain
\begin{equation}
    A=A_0+\veps A_1+\mathrm{O}(\veps^2)\,.
    \label{eq:FourPoint_A_PerturbativeExpansion}
\end{equation}
Below, we give bare diagram amplitudes, before external field renormalization and normalization, in the frame \eqref{eq:ConformalFrame}.
The symbol $\sim$ denotes their leading $x_4\to\infty$ behavior, keeping the displayed large-distance factors explicit.
Individual diagrams need not be conformal away from $d=4$; conformal covariance applies to their renormalized sum at the fixed point.

\paragraph{$H$-diagrams.}
The first diagram is
\begin{equation}
    \DiagramOne
    =
    -\delta^{ab}g_0^2\,\bar{s}_1
    \int d^d x_5\int d^d x_6\,
    \spd_6\Delta_{26}\,
    \spd_5\Delta_{56}\,
    \spd_1\Delta_{15}\,
    \Delta_{36}\Delta_{45}\,s_2\,.
    \label{eq:H_Diagram}
\end{equation}
Using the conformal frame \eqref{eq:ConformalFrame} and the identity \eqref{eq:SlashedDerivative_IntegralIdentity} gives
\begin{equation}
    \DiagramOne
    \sim
    -\delta^{ab}g_0^2\Delta_{34}\left(\bar{s}_1\,\spd_2 s_2\right)Y_{123}\,.
    \label{eq:H_Diagram_Frame}
\end{equation}
Here $Y_{123}$ is defined in \eqref{eq:Y123_Definition}.
Its four-dimensional value $Y_{123}^{(0)}$ is given in \eqref{eq:Y123_4d_Result}, and its expansion through first order in $\veps$ is assembled in \eqref{eq:Y123_Decomposition2}.
The diagram with $3\leftrightarrow4$ follows by replacing $\spd_2$ with $-\spd_1$.
Defining $\spd_{12} = \spd_1-\spd_2$, their sum is
\begin{equation}
    \DiagramOne + \DiagramOneSwap\
    \sim
    \delta^{ab} g_0^2 \Delta_{34}
    \left(\bar{s}_1\, \spd_{12} s_2\right) Y_{123}\,.
    \label{eq:H_Result}
\end{equation}
This pair is finite for separated external points, and its contribution at $d=4$ is
\begin{equation}
    A_0
    =
    I_{34} \left( \bar{s}_1\, \spd_{12} s_2 \right) Y_{123}^{(0)}\,.
    \label{eq:FourPoint_A0}
\end{equation}
The propagator $\Delta_{34}$ and the triangle $Y_{123}$ must both be expanded through $\mathrm{O}(\veps)$ to obtain $A_1$:
\begin{equation}
    A_1
    =
    \frac{I_{34}}{2}
    \left(\bar{s}_1\,\spd_{12}s_2\right)
    \left[
        Y_{123}^{(1)}
        +
        \bigl(
            3\kappa_E+\log(x_{34}^2)
            +\log(x_{12}^2)+\log(x_{23}^2)
        \bigr)Y_{123}^{(0)}
    \right]\,.
    \label{eq:FourPoint_A1}
\end{equation}
The derivative acts on the entire bracket before the conformal frame \eqref{eq:ConformalFrame} is imposed.

\paragraph{Self-energy diagrams.}
We now compute the self-energy diagrams shown in Table \ref{table:Diagrams}.
After Wick contraction, the first one reads
\begin{equation}
    \DiagramSEOne
    =
    2\delta^{ab}N_f g_0^4\,\bar{s}_1
    \int d^d x_5\int d^d x_6\,
    \spd_6\Delta_{26}\,
    \spd_5\Delta_{56}\,
    \spd_1\Delta_{15}\,
    \Delta_{36} Y_{445}\,s_2\,.
    \label{eq:SEOne_Integral}
\end{equation}
In the $x_4\to\infty$ limit, $Y_{445}\sim Y_{334}$, and \eqref{eq:SlashedDerivative_IntegralIdentity} evaluates the $x_5$-integral.
We obtain
\begin{equation}
    \DiagramSEOne
    \sim
    2\delta^{ab}g_0^4N_fY_{334}
    \left(\bar{s}_1\,\spd_2s_2\right)Y_{123}\,.
    \label{eq:SEOne_Frame}
\end{equation}
For the second diagram, the same self-energy insertion gives
\begin{equation}
    \DiagramSETwo
    =
    2\delta^{ab}N_f g_0^4\,\bar{s}_1
    \int d^d x_5\int d^d x_6\,
    \spd_6\Delta_{26}\,
    \spd_5\Delta_{56}\,
    \spd_1\Delta_{15}\,
    Y_{336}\Delta_{45}\,s_2\,.
    \label{eq:SETwo_Integral}
\end{equation}
In the $x_4\to\infty$ limit, $\Delta_{45}\sim\Delta_{34}$, and we evaluate the $x_5$-integral using \eqref{eq:SlashedDerivative_IntegralIdentity}.
We obtain
\begin{equation}
    \DiagramSETwo
    \sim
    2\delta^{ab}N_f g_0^4\Delta_{34}
    \left(\bar{s}_1\,\spd_2s_2\right)H_{33,12}\,,
    \label{eq:SETwo_Frame}
\end{equation}
where $H_{ab,cd}$ is defined in \eqref{eq:HGeneral_Definition}.

The remaining diagrams and their $3\leftrightarrow4$ exchanges reduce similarly:
\begin{align}
    \DiagramSEOne+\DiagramSETwoSwap
    &\sim
    -2\delta^{ab}N_f g_0^4Y_{334}
    \left(\bar{s}_1\,\spd_{12}s_2\right)Y_{123}\,,
    \label{eq:SEOne}\\
    \DiagramSETwo+\DiagramSEOneSwap
    &\sim
    -2\delta^{ab}N_f g_0^4\Delta_{34}
    \left(\bar{s}_1\,\spd_{12}s_2\right)H_{33,12}\,,
    \label{eq:SETwo}\\
    \DiagramSEThree+\DiagramSEThreeSwap
    &\sim
    -\frac{\delta^{ab}g_0^4}{2}\Delta_{34}
    \left(\bar{s}_1\,\spd_{12}s_2\right)H_{11,23}\,,
    \label{eq:SEThree}\\
    \DiagramSEFour+\DiagramSEFourSwap
    &\sim
    -\frac{\delta^{ab}g_0^4}{2}\Delta_{34}
    \left(\bar{s}_1\,\spd_{12}s_2\right)H_{22,13}\,,
    \label{eq:SEFour}\\
    \DiagramSEFive+\DiagramSEFiveSwap
    &\sim
    \frac{\delta^{ab}g_0^4}{2}\Delta_{34}
    \left[
        \left(\bar{s}_1\,\spd_2s_2\right)H_{11,23}
        -\left(\bar{s}_1\,\spd_1s_2\right)H_{22,13}
    \right]\,.
    \label{eq:SEFive}
\end{align}
The repeated-point integrals contain logarithmic poles, whereas $Y_{123}$ is finite.
Their regulated expansions must be combined before taking $d=4$.

\paragraph{Vertex diagrams.}
We now calculate the diagrams in which one Yukawa vertex is decorated.
We use integration by parts to isolate the divergent repeated-point triangle $Y_{aab}$.
The finite terms can then be evaluated at $d=4$ using the fermionic star-triangle identity \eqref{eq:FermionicStarTriangle}.
Putting everything together, we obtain
\begin{align}
    &\DiagramSix+\DiagramSixSwap+\DiagramSeven+\DiagramSevenSwap
    \notag\\
    &\quad\sim
    -\delta^{ab}g_0^4\Delta_{34}
    \left[
        \left(\bar{s}_1\,\spd_{12}s_2\right)
        \left(H_{11,23}+H_{22,13}\right)
        +\left(\bar{s}_1\,\spd_3s_2\right)
        \left(H_{11,23}-H_{22,13}\right)
    \right]
    \notag\\
    &\quad\phantom{\sim\ }
    +\frac{\delta^{ab}g_0^4}{2}I_{34}
    \left[
        \left(\bar{s}_1\,\slashed{x}_{23}s_2\right)I_{23}
        -\left(\bar{s}_1\,\slashed{x}_{13}s_2\right)I_{13}
    \right]Y_{123}^{(0)}\,.
    \label{eq:VertexDiagrams_Paired}
\end{align}
The sum $H_{11,23}+H_{22,13}$ contains logarithmic poles, whereas their difference and the second line are finite at $d=4$.

\paragraph{$H^2$-diagrams.}
These diagrams are finite and can be evaluated directly at $d=4$.
Using \eqref{eq:SlashedDerivative_Identity2} and \eqref{eq:FermionicStarTriangle}, we obtain
\begin{align}
    \DiagramFour+\DiagramFourSwap
    &\sim
    -\delta^{ab}g_0^4I_{34}
    \biggl[
        \left(\bar{s}_1\,\slashed{x}_{12}s_2\right)I_{12}Y_{123}^{(0)}
    \notag\\
    &\qquad
        +\frac{1}{2}\left(\bar{s}_1\,\spd_{12}s_2\right)
        \left(H_{12,23}^{(0)}+H_{12,13}^{(0)}\right)
    \notag\\
    &\qquad
        -\frac{1}{2}\left(\bar{s}_1\,\spd_3s_2\right)
        \left(H_{12,23}^{(0)}-H_{12,13}^{(0)}\right)
    \biggr]\,.
    \label{eq:H2Diagrams_Paired}
\end{align}
Combining the self-energy, vertex, and $H^2$ diagrams with the one-loop counterterms from \eqref{eq:PhiPhi_Zphi}, \eqref{eq:PsibPsi_Zpsi}, and \eqref{eq:PsibPsiPhi_Zg}, we find that the poles cancel, and we obtain
\begin{align}
    B
    &=
    -\frac{I_{34}}{8\pi^2}
    \left(\bar{s}_1\,\spd_{12}s_2\right)
    \biggl[
        \left(
            4N_f+\frac{7}{2}
            +\left(2N_f+\frac{7}{4}\right)\kappa_E
            +N_f\log(x_{34}^2)
        \right)Y_{123}^{(0)}
    \notag\\
    &\qquad\qquad
        +N_fY_{12,3}^{(0)}
        +\frac{7}{8}\left(Y_{23,1}^{(0)}+Y_{31,2}^{(0)}\right)
    \biggr]
    -\frac{5I_{34}}{64\pi^2}
    \left(\bar{s}_1\,\spd_3s_2\right)
    \left(Y_{23,1}^{(0)}-Y_{31,2}^{(0)}\right)
    \notag\\
    &\quad
    +\frac{I_{34}}{2}
    \left[
        \left(\bar{s}_1\,\slashed{x}_{23}s_2\right)I_{23}
        -\left(\bar{s}_1\,\slashed{x}_{13}s_2\right)I_{13}
    \right]Y_{123}^{(0)}
    \notag\\
    &\quad
    -I_{34}
    \biggl[
        \left(\bar{s}_1\,\slashed{x}_{12}s_2\right)I_{12}Y_{123}^{(0)}
        +\frac{1}{2}\left(\bar{s}_1\,\spd_{12}s_2\right)
        \left(H_{12,23}^{(0)}+H_{12,13}^{(0)}\right)
    \notag\\
    &\qquad\qquad
        -\frac{1}{2}\left(\bar{s}_1\,\spd_3s_2\right)
        \left(H_{12,23}^{(0)}-H_{12,13}^{(0)}\right)
    \biggr]\,.
    \label{eq:FourPoint_B}
\end{align}

\paragraph{The $XH$-diagram.}
The same two star-triangle integrations reduce the finite diagram containing the quartic vertex to
\begin{equation}
    \DiagramThree
    \sim
    \frac{\delta^{ab}g_0^2\lambda_0}{2}I_{34}
    \left(\bar{s}_1\,\slashed{x}_{12}s_2\right)I_{12}Y_{123}^{(0)}\,.
    \label{eq:XHDiagram}
\end{equation}
At the required order, this gives
\begin{equation}
    C
    =
    \frac{I_{34}}{2}
    \left(\bar{s}_1\,\slashed{x}_{12}s_2\right)
    I_{12}Y_{123}^{(0)}\,.
    \label{eq:FourPoint_C}
\end{equation}
Further $\mathrm{O}(\veps)$ corrections to the finite $g^4$ and $g^2\lambda$ coefficients contribute only at $\mathrm{O}(\veps^3)$ at the fixed point.

\subsection{Collecting the results: The reduced correlator}
\label{subsubsec:ReducedCorrelator}

We now combine the preceding renormalized coefficients with the fixed-point couplings and two-point normalizations to extract the functions $f_1(u,v)$ and $f_2(u,v)$ using \eqref{eq:f_AsAFunctionOfAds}.

\paragraph{Order $\mathrm{O}(\veps)$.}
The first connected contribution comes from the two $H$-diagrams in \eqref{eq:H_Result}.
Using the tensor structures \eqref{eq:FourPoint_TensorStructures} and the fixed-point coupling, we obtain
\begin{align}
    f_1^{(1)}(u,v)
    &=
    \frac{u^2}{2(3+2N_f)}
    \left(2\partial_u+\partial_v\right)\Phi^{(1)}(u,v)\,, \label{eq:FourPoint_f1_OneLoop}\\
    f_2^{(1)}(u,v)
    &=
    -\frac{u^{3/2}}{2(3+2N_f)}
    \left[1+u\partial_u+(1+v)\partial_v\right]\Phi^{(1)}(u,v)\,. \label{eq:FourPoint_f2_OneLoop}
\end{align}
The one-loop triangle function $\Phi^{(1)}(u,v)$ is given explicitly in \eqref{eq:Phi1_Result}, and the cross ratios $u,v$ are defined in \eqref{eq:CrossRatios}. 

\begingroup
\allowdisplaybreaks

\paragraph{Order $\mathrm{O}(\veps^2)$.}
At the next order, we find
\begin{align}
    f_1^{(2)}(u,v)
    &=
    \frac{
        (4N_f+66)Q_f-440N_f^2-372N_f-693
    }{
        216(3+2N_f)^2
    }
    f_1^{(1)}(u,v)
    \notag\\
    &\phantom{=\ }
    +\frac{u^2}{16(3+2N_f)^2}
    \biggl\{
        (2\partial_u+\partial_v)
        \bigl[
            4(3+2N_f)\Psi^{(1)}(u,v)
            -3\log(u)\Phi^{(1)}(u,v)
        \bigr]
    \notag\\
    &\phantom{=\ }
        +\bigl[(15+8N_f)\partial_u+(9+4N_f)\partial_v\bigr]
        \bigl[\log(v)\Phi^{(1)}(u,v)\bigr]
        +
        \frac{4(Q_f+10N_f+6)}{3u}\Phi^{(1)}(u,v)
    \biggr\}
    \notag\\
    &\phantom{=\ }
    +\frac{u^2}{
        4(3+2N_f)^2\bigl[4u-(1+u-v)^2\bigr]
    }
    \biggl\{
        \Bigl[
            \bigl(3u^2-4u(1+v)+(1-v)^2\bigr)\partial_u
    \notag\\
    &\phantom{=\ }
            +2v(1+u-v)\partial_v+2(u-v)
        \Bigr]
        \biggl[
            \Phi^{(2)}(u,v)
            +\frac{1}{v}\Phi^{(2)}\!\left(\frac{u}{v},\frac{1}{v}\right)
        \biggr]
    \notag\\
    &\phantom{=\ }
        -\bigl[
            2\bigl(4u-(1+u-v)^2\bigr)\partial_v+1+u-v
        \bigr]
        \biggl[
            \frac{1}{v}\Phi^{(2)}\!\left(\frac{u}{v},\frac{1}{v}\right)
        \biggr]
    \notag\\
    &\phantom{=\ }
        -\frac{1-u+3v}{2v}
        \bigl[
            (u-1-v)\Phi^{(1)}(u,v)
            +\log(u)\log(v)-\log^2(u)
        \bigr]
    \notag\\
    &\phantom{=\ }
        +\frac{1+u-v}{2u}
        \bigl[
            2(v-1)\Phi^{(1)}(u,v)
            +2\log(u)\log(v)-\log^2(v)
        \bigr]
    \biggr\}\,,
    \label{eq:FourPoint_f1_TwoLoop}
\end{align}
and
\begin{align}
    f_2^{(2)}(u,v)
    &=
    \frac{
        (4N_f+66)Q_f-440N_f^2-372N_f-693
    }{
        216(3+2N_f)^2
    }
    f_2^{(1)}(u,v)
    \notag\\
    &\phantom{=\ }
    -\frac{u^{3/2}}{16(3+2N_f)^2}
    \biggl\{
        \bigl[1+u\partial_u+(1+v)\partial_v\bigr]
        \biggl[
            4(3+2N_f)\Psi^{(1)}(u,v)
    \notag\\
    &\phantom{=\ }
            +\bigl[2(3+2N_f)\log(v)-3\log(u)\bigr]
            \Phi^{(1)}(u,v)
        \biggr]
        +3\partial_v\bigl[\log(v)\Phi^{(1)}(u,v)\bigr]
    \biggr\}
    \notag\\
    &\phantom{=\ }
    -\frac{u^{3/2}}{
        4(3+2N_f)^2\bigl[4u-(1+u-v)^2\bigr]
    }
    \biggl\{
        \bigl[
            2\bigl((u-v)^2-u-v\bigr)
            (1+u\partial_u+v\partial_v)
    \notag\\
    &\phantom{=\ }
            +(1+u-v)(1+2v\partial_v)
        \bigr]
        \biggl[
            \Phi^{(2)}(u,v)
            +\frac{1}{v}\Phi^{(2)}\!\left(\frac{u}{v},\frac{1}{v}\right)
        \biggr]
    \notag\\
    &\phantom{=\ }
        +\Bigl[
            2\bigl(4u-(1+u-v)^2\bigr)
            \bigl(1+u\partial_u+(v-1)\partial_v\bigr)-2u
        \Bigr]
        \biggl[
            \frac{1}{v}\Phi^{(2)}\!\left(\frac{u}{v},\frac{1}{v}\right)
        \biggr]
    \notag\\
    &\phantom{=\ }
        +\frac{(1-v)(u-1-v)}{2v}
        \bigl[
            (u-1-v)\Phi^{(1)}(u,v)
            +\log(u)\log(v)-\log^2(u)
        \bigr]
    \notag\\
    &\phantom{=\ }
        +2(v-1)\Phi^{(1)}(u,v)
        +2\log(u)\log(v)-\log^2(v)
    \biggr\}\,.
    \label{eq:FourPoint_f2_TwoLoop}
\end{align}
These expressions use the Euclidean branches specified in Appendix \ref{app:IntegralsAndIdentities}.
At separated collinear configurations, they are understood by continuity after combining the terms with denominator $4u-(1+u-v)^2$.
Here $Q_f$ is defined in \eqref{eq:WFY_Qf}, and the integral functions $\Psi^{(1)}$ and $\Phi^{(2)}$ are given in \eqref{eq:Psi1_Result} and \eqref{eq:Phi2_Result}, respectively.

\endgroup

\section{Extracting CFT data from Yukawa CFTs}
\label{subsec:CFTData}

\begingroup
\allowdisplaybreaks[4]

In this section we shall bring our general discussions of fermionic blocks and the explicit calculation in the GNY model together.
Expanding the correlator of Section~\ref{sec:ApplicationsInYukawaCFTs} in the blocks of Section~\ref{SS:Analytic continuation and radial coordinates} serves two purposes.
First, it tests the continued blocks.
The external dimensions, the tensor prefactors and the blocks all depend on $d$, so the $d$-dependence of the blocks enters the extraction of CFT data in the $u$-channel already at $\mathrm{O}(\varepsilon)$, through the generalized-free part, and in both channels at $\mathrm{O}(\varepsilon^2)$.
Wherever independent results are available, such as the three-point coefficients computed in Appendix~\ref{app:OtherCorrelators} and the scaling dimensions of the elementary fields and of $\phi^2$, they are reproduced.
The most direct test is the $\mathrm{O}(\varepsilon^2)$ coefficient of the elementary fermion in the fermion--scalar OPE, \eqref{eq:CFTDataUElementaryProductTwoLoop}, whose extraction requires the $d$-dependence of the $u$-channel blocks.
Second, the expansion yields new CFT data.
Since many operators are degenerate at $\varepsilon=0$, these are in general sums over degenerate operators, see equation~\eqref{eq:CFTDataWeightedProducts}.
Individual data are obtained for nondegenerate operators, namely $\phi^2$, the elementary fermion $\psi$, the leading-twist scalar--fermion family and the lowest higher-twist spinor ${:}\phi^2\psi^a{:}$. For the two spin-two operators with $\Delta^{(0)}=4$, we also use the scalar four-point function of Appendix~\ref{app:scalar4pt} and the stress-tensor Ward identities.
Section~\ref{subsubsec:CFTDataSChannel} treats the $s$-channel, in which bosonic operators are exchanged, and Section~\ref{subsubsec:CFTDataUChannel} the $u$-channel, in which fermionic operators are exchanged.
Both are organized by order in $\varepsilon$, and in both we comment on the large-spin behavior of the closed-form results.
In Section~\ref{subsec:SuperIsing}, we specialize to $N_f=1/4$ and compare with the $\mathcal{N}=1$ super-Ising model in $d=3$.

\subsection{Conformal data: \texorpdfstring{$s$}{s}-channel}
\label{subsubsec:CFTDataSChannel}

We start with the $s$-channel.  
For each exchanged operator $\Om$, we label the OPE products by the independent tensor structures in $\vev{\psib\psi\Om}$.
There are two structures ($i=1,2$) for even $J\geq2$, while only the first is present at $J=0$.
The normalization of the two three-point tensor structures is fixed by the $s$-channel conformal block decomposition of Section~\ref{SS:Analytic continuation and radial coordinates}, with the scalar--scalar--spin-$J$ OPE coefficients normalized as in Appendix~\ref{app:scalar4pt}.
Perturbatively, we write
\begin{equation}\label{eq:CFTDataSOPEExpansion}
    (\lambda_{\psib\psi\Om}\lambda_{\phi\phi\Om})_i = \sum_{\ell=0}^\infty \veps^\ell  (\lambda_{\psib\psi\Om}\lambda_{\phi\phi\Om})_i^{(\ell)}\,.
\end{equation}
In the following, brackets denote sums over operators with the same dimension $\Delta_\Om^{(0)}$ and spin $J$ at $\veps=0$:
\begin{equation}
    \vev{
        \lambda_{\psib\psi(\Delta_\Om^{(0)},J)}
        \lambda_{\phi\phi(\Delta_\Om^{(0)},J)}
    }_i^{(\ell)}
    =
    \sum_{\Om':(\Delta_{\Om'}^{(0)},J_{\Om'})=(\Delta_\Om^{(0)},J)}
    (\lambda_{\psib\psi\Om'}\lambda_{\phi\phi\Om'})_i^{(\ell)}\,.
    \label{eq:CFTDataWeightedProducts}
\end{equation}
We expand the anomalous dimensions as
\begin{equation}\label{eq:CFTDataAnomalousExpansion}
    \gamma_{\Om}=\sum_{m=1}^{\infty}\veps^m \gamma_{\Om}^{(m)}\,.
\end{equation}
For the leading-twist operators considered below, the anomalous dimension is measured relative to the free $d$-dimensional value:
\begin{equation}
    \Delta_{\Om} = J + d - 2 + \gamma_{\Om}\,,
    \qquad
    \Delta_{\Om}^{(0)} = J + 2\,.
    \label{eq:CFTDataSLeadingTwistDimensions}
\end{equation}
The weighted products with anomalous dimensions are defined, for $\ell\geq 1$, by
\begin{equation}
    \vev{
        \lambda_{\psib\psi(\Delta_\Om^{(0)},J)}
        \lambda_{\phi\phi(\Delta_\Om^{(0)},J)}
        \gamma_{(\Delta_\Om^{(0)},J)}
    }_i^{(\ell)}
    =
    \sum_{\Om':(\Delta_{\Om'}^{(0)},J_{\Om'})=(\Delta_\Om^{(0)},J)}
    \sum_{m=1}^{\ell}
    (\lambda_{\psib\psi\Om'}\lambda_{\phi\phi\Om'})_i^{(\ell-m)}
    \gamma_{\Om'}^{(m)}\,.
    \label{eq:CFTDataWeightedAnomalousProducts}
\end{equation}
Note that the second-order moment contains both $(\lambda_{\psib\psi\Om}\lambda_{\phi\phi\Om})_i^{(0)}\gamma_{\Om}^{(2)}$ and $(\lambda_{\psib\psi\Om}\lambda_{\phi\phi\Om})_i^{(1)}\gamma_{\Om}^{(1)}$.

\paragraph{Tree level.}
The disconnected correlator corresponds to exchanging only the identity:
\begin{align}
    (\lambda_{\psib\psi\mathds{1}}\lambda_{\phi\phi\mathds{1}})_1
    &=
    1\,, \label{eq:CFTDataSTree1} \\
    \vev{
        \lambda_{\psib\psi(\Delta_\Om^{(0)},J)}
        \lambda_{\phi\phi(\Delta_\Om^{(0)},J)}
    }_i^{(0)}
    &=
    0
    \quad\text{for }(\Delta_\Om^{(0)},J)\neq(0,0)\,.
    \label{eq:CFTDataSTree2}
\end{align}
The vanishing sums do not imply that the individual products vanish.
Since the external operators are not identical, the products can have different signs and cancel within a degenerate sector.

\paragraph{Order $\mathrm{O}(\veps)$.}
We now extract the CFT data at one loop.
The functions \eqref{eq:FourPoint_f1_OneLoop} and \eqref{eq:FourPoint_f2_OneLoop} can be expanded in the radial variables of \eqref{coordinate-changes-1} and \eqref{relation-to-radial-variables} as \footnote{For brevity we have defined $f_i^{(j)} (r_s,\eta_s) \equiv f_i^{(j)} \big(u(r_s,\eta_s), v(r_s,\eta_s) \big)$.}
\begin{align}
    f_1^{(1)}(r_s,\eta_s)
    &=
    -\frac{1}{3+2N_f}\biggl[
        16r_s^2+\frac{32r_s^4}{9}\left(1+6\eta_s^2-12\log(4r_s)\right)
        +\frac{256\eta_s r_s^5}{9}\left(7-12\log(4r_s)\right)
    \notag\\[2mm]
    &\phantom{=\ }
        +\frac{16r_s^6}{225}\left(
            779+6656\eta_s^2+720\eta_s^4
            +(480-12480\eta_s^2)\log(4r_s)
        \right)
    \biggr]
    +
    \mathrm{O}\!\left(r_s^7\log(4r_s)\right)\,,
    \label{eq:f1_RadialFirstOrder}\\[2mm]
    f_2^{(1)}(r_s,\eta_s)
    &=\frac{1}{3+2N_f}\biggl[
        \frac{128\eta_s r_s^4}{9}\left(7-12\log(4r_s)\right)
        +\frac{256\eta_s^2r_s^5}{9}\left(7-12\log(4r_s)\right)
    \notag\\[2mm]
    &\phantom{=\ }
        +\frac{512\eta_s r_s^6}{225}\left(
            122+333\eta_s^2-(60+540\eta_s^2)\log(4r_s)
        \right)
    \biggr]
    +
    \mathrm{O}\!\left(r_s^7\log(4r_s)\right)\,.
    \label{eq:f2_RadialFirstOrder}
\end{align}
The first-order OPE products can be determined in closed form:
\begin{align}
    \vev{
        \lambda_{\psib\psi(\Delta_\Om^{(0)},J)}
        \lambda_{\phi\phi(\Delta_\Om^{(0)},J)}
    }_1^{(1)}
    &=
    -\frac{\delta_{\Delta_\Om^{(0)},2}\delta_{J,0}}{3+2N_f}
    +
    \frac{2^{J-2}(J!)^2}
    {(3+2N_f)(J+2)(2J+1)!}
    \delta_{\Delta_\Om^{(0)},J+4}\,,
    \qquad && (J=0,2,4,\ldots)\,,
    \label{eq:CFTDataSOneLoopProductsFirst}\\
    \vev{
        \lambda_{\psib\psi(\Delta_\Om^{(0)},J)}
        \lambda_{\phi\phi(\Delta_\Om^{(0)},J)}
    }_2^{(1)}
    &=
    \frac{2^J(J!)^2\left(H_{2J}-H_J\right)}
    {(3+2N_f)(2J)!}
    \delta_{\Delta_\Om^{(0)},J+2}
    \notag\\[2mm]
    &\quad
    +
    \frac{2^{J-3}J(J+3)(J!)^2}
    {(3+2N_f)(J+2)(2J+1)!}
    \delta_{\Delta_\Om^{(0)},J+4}\,,
    \qquad && (J=2,4,6,\ldots)\,.
    \label{eq:CFTDataSOneLoopProductsSecond}
\end{align}
Here, $H_n$ denotes the $n$th harmonic number. Odd spins vanish since we are considering the OPE between identical scalars. As mentioned above, only the first tensor structure exists for scalar exchanges.
In particular, for the lowest-lying scalar $\phi^2$ we have
\begin{equation}\label{eq:OPECoefficient_eps1_phi2}
    (\lambda_{\psib\psi\phi^2}\lambda_{\phi\phi\phi^2})_1^{(1)}
    =
    -\frac{1}{3+2N_f}\,.
\end{equation}
This result agrees with the product of the independently computed three-point coefficients \eqref{eq:PsibPsiPhi2_OPE} and \eqref{eq:phiphiphi2_OPE} in Appendix \ref{app:OtherCorrelators}.

The logarithmic terms in \eqref{eq:f1_RadialFirstOrder} and \eqref{eq:f2_RadialFirstOrder} correspond to weighted products of tree-level OPE coefficients with one-loop anomalous dimensions. Their closed forms are
\begin{align}
    \vev{
        \lambda_{\psib\psi(J+2,J)}
        \lambda_{\phi\phi(J+2,J)}
        \gamma_{(J+2,J)}
    }_1^{(1)}
    &=0\,,
    \qquad && (J=0,2,4,\ldots)\,,
    \label{eq:CFTDataSOneLoopMomentFirst}\\[2mm]
    \vev{
        \lambda_{\psib\psi(J+2,J)}
        \lambda_{\phi\phi(J+2,J)}
        \gamma_{(J+2,J)}
    }_2^{(1)}
    &=
    -\frac{2^J(J!)^2}{(3+2N_f)(2J)!}\,,
    \qquad && (J=2,4,6,\ldots)\,.
    \label{eq:CFTDataSOneLoopMomentSecond}
\end{align}
At this order, the logarithms are entirely accounted for by the leading-twist currents.

\paragraph{Order $\mathrm{O}(\veps^2)$.}
At the next order, the expansion takes the form
\begin{align}
    f_1^{(2)}(r_s,\eta_s)
    &
    =
    \frac{2r_s^2}{27(3+2N_f)^3}\biggl[
        207-168N_f+296N_f^2+(42+68N_f)Q_f
    \notag\\
    &\phantom{=\ }
        +36(3+2N_f)(15+2N_f-Q_f)\log(4r_s)
    \biggr]
    \notag\\
    &\phantom{=\ }
    -\frac{4r_s^4}{243(3+2N_f)^3}\biggl[
        25605+30444N_f+8416N_f^2-(528+392N_f)Q_f
    \notag\\[2mm]
    &\phantom{=\ }
        -6\eta_s^2\left(
            2421+1344N_f+320N_f^2+(24+56N_f)Q_f
        \right)
    \notag\\[2mm]
    &\phantom{=\ }
        -12\Bigl[
            1116+1968N_f+316N_f^2+(39-14N_f)Q_f
    \notag\\[2mm]
    &\phantom{=\ }
            +18\eta_s^2(3+2N_f)(7+2N_f-Q_f)
        \Bigr]\log(4r_s)
    \notag\\[2mm]
    &\phantom{=\ }
        +432(3+2N_f)(17+6N_f)\log^2(4r_s)
    \biggr]
    +\mathrm{O}\!\left(r_s^5\log^2(4r_s)\right)\,,
    \label{eq:f1_RadialSecondOrder}\\[2mm]
    f_2^{(2)}(r_s,\eta_s)
    &
    =
    \frac{16\eta_s r_s^4}{243(3+2N_f)^3}\biggl[
        2331+11040N_f+2824N_f^2+(462+28N_f)Q_f
    \notag\\[2mm]
    &\phantom{=\ }
        -12\left(
            117+924N_f+64N_f^2+(66+4N_f)Q_f
        \right)\log(4r_s)
    \notag\\[2mm]
    &\phantom{=\ }
        +432(3+2N_f)(17+6N_f)\log^2(4r_s)
    \biggr]
    +
    \mathrm{O}\!\left(r_s^5\log^2(4r_s)\right)\,.
    \label{eq:f2_RadialSecondOrder}
\end{align}
At this order, we do not have a closed form for every twist.
For the leading-twist currents with even $J\geq2$, we find
\begin{align}
    \vev{\lambda_{\psib\psi(J+2,J)}\lambda_{\phi\phi(J+2,J)}}_1^{(2)}
    &=
    \frac{2^J(J!)^2}
    {(3+2N_f)^2J(J+1)(2J)!}
    \left[
        H_{2J}-H_J+\frac{2J+1}{2J(J+1)}+\frac54
    \right]\,,
    \label{eq:CFTDataSLeadingTwistTwoLoopFirst}\\[2mm]
    \vev{\lambda_{\psib\psi(J+2,J)}\lambda_{\phi\phi(J+2,J)}}_2^{(2)}
    &=
    \frac{2^{J-2}(J!)^2}{(3+2N_f)^2(2J)!}
    \biggl\{
        \left(11+4N_f+\frac{2}{J(J+1)}\right)
        \left[
            (H_{2J}-H_J)^2
            +H_{2J}^{(2)}-\frac12H_J^{(2)}
        \right]
    \notag\\[2mm]
    &\phantom{=\ }
        +\biggl[
            \frac{(4N_f+66)Q_f-440N_f^2-372N_f-693}
            {54(3+2N_f)}
            -6H_J
    \notag\\[2mm]
    &\phantom{=\ }
            +\frac{(3J+1)(J+2)}{J^2(J+1)^2}
        \biggr](H_{2J}-H_J)
        -3H_J^{(2)}-\frac{5J+2}{J(J+1)^2}
    \biggr\}\,.
    \label{eq:CFTDataSLeadingTwistTwoLoopSecond}
\end{align}
Here, $H_n^{(2)}$ denotes the generalized harmonic number of order two.
The case $J=0$, corresponding to $\phi^2$, does not fit \eqref{eq:CFTDataSLeadingTwistTwoLoopFirst} or \eqref{eq:CFTDataSLeadingTwistTwoLoopSecond} and must be treated separately.
We obtain
\begin{equation}\label{eq:CFTDataSLeadingScalarTwoLoop}
    (\lambda_{\psib\psi\phi^2} \lambda_{\phi\phi\phi^2})_1^{(2)}
    =
    \frac{207-168N_f+296N_f^2+(42+68N_f)Q_f}
    {216(3+2N_f)^3}\,.
\end{equation}
Combining \eqref{eq:CFTDataSLeadingScalarTwoLoop} with the first-order result \eqref{eq:OPECoefficient_eps1_phi2} and the coefficient $\lambda_{\phi\phi\phi^2}$ in \eqref{eq:phiphiphi2_OPE}, we extract
\begin{equation}\label{eq:PsibPsiPhi2_TwoLoopPrediction}
    \lambda_{\psib\psi\phi^2}
    =
    -\frac{\veps}{\sqrt{2}(3+2N_f)}
    +
    \frac{45-168N_f+368N_f^2+(32N_f-12)Q_f}
    {216\sqrt{2}(3+2N_f)^3}\veps^2 + \mathrm{O}(\veps^3)\,.
\end{equation}
To the best of our knowledge, the full finite-$N_f$ coefficient at this order is new. As a check, its large-$N_f$ expansion gives
\begin{equation}
    \lambda_{\psib\psi\phi^2}
    =
    -\frac{\veps}{2\sqrt{2}N_f}
    +\frac{3\veps}{4\sqrt{2}N_f^2}
    +\frac{\veps^2}{4\sqrt{2}N_f}
    + \ldots \,.
    \label{eq:PsibPsiPhi2_LargeNCheck}
\end{equation}
The leading-$1/N_f$ terms agree with the result of \cite{Goykhman:2020ffn} expanded around $d=4-\veps$, while the $\veps/N_f^2$ term agrees with the next-to-leading correction of \cite{Goykhman:2020tsk}. The fermion-component count denoted $N$ in those works equals $4N_f$ in our conventions.

For the product of OPE coefficients and anomalous dimensions, we also find a closed form for the leading-twist operators with even $J\geq2$:
\begin{align}
    \vev{\lambda_{\psib\psi(J+2,J)}\lambda_{\phi\phi(J+2,J)}\gamma_{(J+2,J)}}_1^{(2)}
    &=
    -\frac{2^J(J!)^2}
    {(3+2N_f)^2J(J+1)(2J)!}\,,
    \label{eq:CFTDataSTwoLoopMomentFirst}\\
    \vev{
        \lambda_{\psib\psi(J+2,J)}
        \lambda_{\phi\phi(J+2,J)}\gamma_{(J+2,J)}
    }_2^{(2)}
    &=
    -\frac{2^{J-2}(J!)^2}{(3+2N_f)^2(2J)!}
    \biggl[
        \frac{(4N_f+66)Q_f-440N_f^2-372N_f-693}
        {54(3+2N_f)}
    \notag\\
    &\phantom{=\ }
        +\left(10+\frac{4}{J(J+1)}\right)(H_{2J}-H_J)
        -6H_J
        +\frac{(3J+1)(J+2)}{J^2(J+1)^2}
    \biggr]\,.
    \label{eq:CFTDataSTwoLoopMomentSecond}
\end{align}
The scalar case $J=0$ must again be treated separately. Matching the $r_s^2\log(4r_s)$ term in \eqref{eq:f1_RadialSecondOrder} to the expansion of the scalar block, including the $d$-dependence of its free dimension, gives
\begin{equation}\label{eq:CFTDataSScalarMomentTwoLoop}
    (\lambda_{\psib\psi\phi^2}\lambda_{\phi\phi\phi^2}\gamma_{\phi^2})_1^{(2)} = -\frac{Q_f+3+10N_f}{6(3+2N_f)^2}\,.
\end{equation}
This agrees with the product of \eqref{eq:OPECoefficient_eps1_phi2} and the first-order anomalous dimension obtained from \eqref{eq:phi2phi2_Dimension}.

\paragraph{Individual spin-two OPE coefficients.}
The scalar data in Appendix \ref{subsec:CFTData_Scalars} allow us to disentangle the two singlet operators with $(\Delta_\Om^{(0)},J)=(4,2)$: the stress tensor $T$ and the nonconserved primary $\Om_{4,2}$.
We take $N_f>0$ and choose their signs so that $\lambda_{\phi\phi T}>0$ and $\lambda_{\phi\phi\Om_{4,2}}>0$.
We use the same tensor basis as above, keeping its leading collinear normalization fixed as $d$ varies.
The dilation and rotation Ward identities determine both stress-tensor coefficients:
\begin{align}
    (\lambda_{\psib\psi T})_1
    &=
    2\gamma_\psi
    \sqrt{\frac{d}{d-1}\frac{C_{T,S}}{C_T}}\,,
    \label{eq:MixedStressFirstWard}\\
    (\lambda_{\psib\psi T})_2
    &=
    \sqrt{d(d-1)\frac{C_{T,S}}{C_T}}\,.
    \label{eq:MixedStressSecondWard}
\end{align}
Here, $\gamma_\psi=\Delta_\psi-(d-1)/2$, and $C_{T,S}$ is the central charge of one free real scalar, as in \eqref{eq:CFTDataScalarStressWard}.
Subtracting the stress-tensor contribution from the summed products gives
\begin{equation}
    (\lambda_{\psib\psi\Om_{4,2}})_i
    =
    \frac{
        \vev{\lambda_{\psib\psi(4,2)}\lambda_{\phi\phi(4,2)}}_i
        -(\lambda_{\psib\psi T})_i\lambda_{\phi\phi T}
    }{
        \lambda_{\phi\phi\Om_{4,2}}
    }\,,
    \qquad i=1,2\,.
    \label{eq:MixedOtherSpinTwoExtraction}
\end{equation}
Combining this relation with \eqref{eq:ScalarStressTensorOPE} and \eqref{eq:ScalarOtherSpinTwoOPE}, we obtain the individual coefficients through second order:
\begin{align}
    (\lambda_{\psib\psi\Om_{4,2}})_1 & = -\frac{\veps}{3(3+2N_f)\sqrt{2N_f(1+6N_f)}}
    \biggl[  1+\frac{\veps}{216(3+2N_f)^2(1+6N_f)}
        \bigl(
            423+2748N_f-14516N_f^2
    \notag\\
    &\phantom{=\ }
            -13440N_f^3+2(33+2N_f)(1+6N_f)Q_f
        \bigr)
    \biggr]
    +\mathrm{O}(\veps^3)\,,
    \label{eq:MixedOtherSpinTwoFirstStructureTwoLoop}\\
    (\lambda_{\psib\psi\Om_{4,2}})_2
    &=
    -\sqrt{\frac{2}{N_f(1+6N_f)}}
    \biggl[
        1-\frac{432N_f^2-60N_f+25}
        {72(3+2N_f)(1+6N_f)}\,\veps
    \notag\\
    &\phantom{=\ }
        +\frac{\veps^2}{31104(3+2N_f)^3(1+6N_f)^2}
        \bigl(
            5265-126N_f+685696N_f^2-8309232N_f^3
    \notag\\
    &\phantom{=\ }
            -13053888N_f^4-2229120N_f^5
            +8(1+6N_f)(33-412N_f-7698N_f^2-108N_f^3)Q_f
        \bigr)
    \biggr]
    +\mathrm{O}(\veps^3)\,.
    \label{eq:MixedOtherSpinTwoSecondStructureTwoLoop}
\end{align}
As a check, the separate contributions reproduce the summed OPE products and, using $\gamma_T=0$ and \eqref{eq:ScalarOtherSpinTwoDimension}, the anomalous-dimension moments through $\mathrm{O}(\veps^2)$ in both tensor structures.

\paragraph{Large-spin behavior.}
Having obtained closed-form expressions in $J$ for OPE coefficients, anomalous dimensions, and their products for the leading-twist family, we can analyze them in the limit $J\to\infty$.
Some observables show logarithmic behavior at higher order in $\veps$, e.g.\ the $\mathrm{O}(\veps^2)$ OPE products of the leading-twist operators in the second tensor structure~\eqref{eq:CFTDataSLeadingTwistTwoLoopSecond}:
\begin{equation}
    \vev{\lambda_{\psib\psi(J+2,J)}\lambda_{\phi\phi(J+2,J)}}_2^{(2)}
    \overset{J\to\infty}{\sim}
    -\frac{3\sqrt{\pi J}\log(2)}{2^{J+1}(3+2N_f)^2}\log(J)\,.
    \label{eq:CFTDataSLargeSpin}
\end{equation}
After removing the common factor $2^{-J}\sqrt{\pi J}$, the first tensor structure~\eqref{eq:CFTDataSLeadingTwistTwoLoopFirst} instead decays as $1/J^2$.
The coefficient of $\log(J)$ in~\eqref{eq:CFTDataSLargeSpin} is fixed by the first-order result: the twist-two term of~\eqref{eq:CFTDataSOneLoopProductsSecond} behaves as $\sqrt{\pi J}\,2^{-J}\log(2)/(3+2N_f)$, so that~\eqref{eq:CFTDataSOneLoopProductsSecond} and~\eqref{eq:CFTDataSLargeSpin} are the first two terms in the expansion of
\begin{equation}
    \vev{\lambda_{\psib\psi(J+2,J)}\lambda_{\phi\phi(J+2,J)}}_2
    \overset{J\to\infty}{\sim}
    \veps\,\frac{\sqrt{\pi J}\log(2)}{2^{J}(3+2N_f)}\,J^{\Delta_\phi-1}\,,
    \qquad
    \Delta_\phi-1=-\frac{3\veps}{2(3+2N_f)}+\mathrm{O}(\veps^2)\,.
    \label{eq:CFTDataSLargeSpinPowerLaw}
\end{equation}
This power law is consistent with lightcone power counting~\cite{Fitzpatrick:2012yx,Komargodski:2012ek}.
At large spin, the products are generated by the exchange of the elementary fermion in the $u$-channel, see~\eqref{eq:CFTDataUElementaryProduct} below, which gives a factor $J^{\Delta_\phi+\Delta_\psi-\tau_\psi}$ up to an $\veps$-independent power of $J$.
Here $\tau_\psi=\Delta_\psi-\frac12$ is the twist of $\psi$, so the dependence on $\Delta_\psi$ drops out.
No logarithm appears in the first tensor structure at this order, since its twist-two products vanish at $\mathrm{O}(\veps)$, see~\eqref{eq:CFTDataSOneLoopProductsFirst}.\footnote{Note that this is a different mechanism than the one leading to $\log(J)$ behavior in anomalous dimensions of operators in gauge theories~\cite{Alday:2007mf,Alday:2013cwa,Henriksson:2017eej}.}
The scaling of $J$ to the power of the twist was also found for the scalar-fermion CFT data in $4d$~\cite{Elkhidir:2017iov,Karateev:2019pvw}.
Note that the twist-two trajectories become higher-spin currents for $\veps=0$, and hence their large-spin behavior for higher orders in $\veps$ also resembles that of the slightly broken higher-spin currents in~\cite{Alday:2015ota}.

\subsection{Conformal data: \texorpdfstring{$u$}{u}-channel}
\label{subsubsec:CFTDataUChannel}

We next consider the $(14)(23)$ channel, in which conjugate fermionic primaries are exchanged. We label the two fermionic block branches by $\chi=\pm$, with $\chi=+$ containing the free $\Phi\Psi$ tower. Each branch contributes to both tensor components of the correlator. Following the conventions of the $s$-channel, we expand the OPE products as
\begin{equation}
    \left(
        \lambda_{\psib\phi\Om}
        \lambda_{\phi\psi\bar{\Om}}
    \right)_\chi
    =
    \sum_{k=0}^{\infty}
    \veps^k
    \left(
        \lambda_{\psib\phi\Om}
        \lambda_{\phi\psi\bar{\Om}}
    \right)_\chi^{(k)}\,.
    \label{eq:CFTDataUProductExpansion}
\end{equation}
The bar on the exchanged operator indicates that the two three-point functions contain conjugate primaries. Brackets again denote sums over operators with the same classical dimension and spin:
\begin{equation}
    \vev{
        \lambda_{\psib\phi(\Delta_\Om^{(0)},J)}
        \lambda_{\phi\psi(\Delta_\Om^{(0)},J)}
    }_\chi^{(k)}
    =
    \sum_{\Om':(\Delta_{\Om'}^{(0)},J_{\Om'})=(\Delta_\Om^{(0)},J)}
    \left(
        \lambda_{\psib\phi\Om'}
        \lambda_{\phi\psi\bar{\Om'}}
    \right)_\chi^{(k)}\,.
    \label{eq:CFTDataUWeightedProducts}
\end{equation}
Weighted products involving anomalous dimensions are defined analogously to \eqref{eq:CFTDataWeightedAnomalousProducts}, using the corresponding $u$-channel OPE products. We first reproduce the disconnected correlator at tree level and then extract the leading-twist data through $\mathrm{O}(\veps^2)$.

\paragraph{Tree level.}
The disconnected correlator is reproduced by a tower of free scalar--fermion bilinear primaries, transforming as symmetric gamma-traceless rank-$\ell$ spinor-tensors.\footnote{The two Spin(4)$\cong SU(2)\times SU(2)$ quantum numbers of this representation, written as two $SU(2)$-spins, are $(\frac{\ell}{2},\frac{\ell+1}{2})$.}
Their dimensions and spins are
\begin{equation}
    \Delta_\Om^{(0)}=\ell+\frac{5}{2}\,,
    \qquad
    J=\ell+\frac{1}{2}\,,
    \qquad
    \ell=0,1,2,\ldots\,.
    \label{eq:CFTDataUTreeSpectrum}
\end{equation}
With our block normalization, their tree-level OPE products are
\begin{equation}
    \begin{aligned}
        \vev{
            \lambda_{\psib\phi(\Delta_\Om^{(0)},J)}
            \lambda_{\phi\psi(\Delta_\Om^{(0)},J)}
        }_+^{(0)}
        &=
        \frac{\Gamma(J+3/2)\Gamma(J+5/2)}
        {2\Gamma(2J+1)}
        \delta_{\Delta_\Om^{(0)},J+2}\,,
        \\
        \vev{
            \lambda_{\psib\phi(\Delta_\Om^{(0)},J)}
            \lambda_{\phi\psi(\Delta_\Om^{(0)},J)}
        }_-^{(0)}
        &=0\,,
    \end{aligned}
    \qquad \left( J=\frac{1}{2},\frac{3}{2},\ldots \right)\,.
    \label{eq:CFTDataUTree}
\end{equation}
All half-integer spins contribute, and all other tree-level products in this OPE vanish. The lowest member is the operator $\Phi\Psi^a$. At $J=1/2$, its OPE product equals one, as required by the unit-normalized disconnected contraction. The generalized-free scalar--fermion tower was also studied in \cite{Elkhidir:2017iov}. At nonzero coupling, $\Phi\Psi^a$ recombines with the elementary fermion multiplet through $\spd\Psi^a\propto\Phi\Psi^a$.

\paragraph{Order $\mathrm{O}(\veps)$.} In the $u$-channel radial variables $(r_u,\eta_u)$, the first-order reduced functions \eqref{eq:FourPoint_f1_OneLoop}-\eqref{eq:FourPoint_f2_OneLoop} have the following expansions as $r_u\to0$ at fixed $\eta_u\in[-1,1]$,
\begin{equation}
    \begin{aligned}
        (3+2N_f)f_1^{(1)}(r_u,\eta_u) = {}&-\frac{1}{32r_u^2}-\frac{\eta_u}{4r_u} + \frac56\log(4r_u)-\frac{73+114\eta_u^2}{144}+r_u\eta_u\left(4\log(4r_u)-\frac{27+16\eta_u^2}{12}\right)\\
        &+r_u^2\left[\frac{32(2+3\eta_u^2)}{15}\log(4r_u)-\frac{24529+20256\eta_u^2+11520\eta_u^4}{7200}\right]+O(r_u^3\log (4r_u))\,,
    \end{aligned}
    \label{eq:CFTDataUf1OneLoopRadial}
\end{equation}
and
\begin{equation}
    \begin{aligned}
        (3+2N_f)f_2^{(1)}(r_u,\eta_u) = & \frac{1}{32r_u^2}+\frac{\eta_u}{8r_u} +\frac23\log(4r_u)-\frac{35-6\eta_u^2}{144} + r_u\eta_u\left(4\log(4r_u)-\frac{45+8\eta_u^2}{24}\right)\\
        &+r_u^2\left[\frac{8(7+18\eta_u^2)}{15}\log(4r_u)-\frac{19871+39744\eta_u^2+2880\eta_u^4}{7200}\right] + O(r_u^3\log (4r_u))\ .
    \end{aligned}
    \label{eq:CFTDataUf2OneLoopRadial}
\end{equation}
Expanding the two functions $f_i$ in the fermion--scalar blocks gives the leading-twist OPE products
\begin{align}
    \vev{
        \lambda_{\psib\phi(J+2,J)}
        \lambda_{\phi\psi(J+2,J)}
    }_+^{(1)}
    &=
    \frac{\Gamma(J+3/2)\Gamma(J+5/2)}
    {8(3+2N_f)\Gamma(2J+1)}
    \biggl\{
        12N_f+17+(4N_f+11)H_{2J}
    \notag\\
    &\phantom{=\ }
        -4(3N_f+7)H_{J+1/2}
        +\frac{12}{2J+1}
        -\frac{8(3+2N_f)}{2J+3}
    \notag\\
    &\phantom{=\ }
        -\frac{8(-1)^{J-1/2}}{2J+1}
        \left(
            H_{2J}-H_{J+1/2}+\frac{1}{2J+1}
        \right)
    \biggr\}\,,
    \label{eq:CFTDataULeadingOneLoopProducts}
    \\
    \vev{
        \lambda_{\psib\phi(J+2,J)}
        \lambda_{\phi\psi(J+2,J)}
    }_-^{(1)}
    &=0\,,
    \label{eq:CFTDataULeadingMinusOneLoopProducts}
\end{align}
where both expressions hold for $J=3/2,5/2,\ldots$.
The case $J=1/2$ is excluded due to the multiplet recombination discussed above.
The elementary fermion is exchanged in the $-$ branch, with
\begin{equation}
    \left(
        \lambda_{\psib\phi\psi}\lambda_{\phi\psi\psib}
    \right)_-^{(1)}
    =
    \frac{1}{2(3+2N_f)}\,.
    \label{eq:CFTDataUElementaryProduct}
\end{equation}
Additional higher-twist OPE products occur at $\mathrm{O}(\veps)$, but we have not obtained closed forms for all their coefficients.
The lowest higher-twist spinor $\Om^a$ lies in the $-$ branch, has $(\Delta_\Om^{(0)},J_\Om)=(7/2,1/2)$ and approaches $:\!\phi^2\psi^a\!:$ at the free point.
It is nondegenerate per flavor, modulo descendants and equations of motion, and its first-order OPE product is
\begin{equation}
    \left(\lambda_{\psib\phi\Om}\lambda_{\phi\psi\bar{\Om}}\right)_-^{(1)}
    =
    \frac{1}{4(3+2N_f)}\,.
    \label{eq:CFTDataULowestHigherTwistOneLoop}
\end{equation}

The logarithmic terms determine the weighted products of tree-level OPE coefficients and one-loop anomalous dimensions, after accounting for the dimension dependence of the external tensor prefactors and blocks.
For the $+$ family, the dimensions are
\begin{equation}
    \Delta_{\Om}
    =J+d-2+\veps\gamma_{(J+2,J),+}^{(1)}
    +\mathrm{O}(\veps^2)\,.
    \label{eq:CFTDataULeadingDimensions}
\end{equation}
There is one such primary per flavor for $J=3/2,5/2,\ldots$, so its anomalous dimension is determined individually:
\begin{equation}
    \gamma_{(J+2,J),+}^{(1)}
    =
    \frac{4N_f+1}{4(3+2N_f)}
    +
    \frac{2(-1)^{J-1/2}}{(3+2N_f)(2J+1)}\,.
    \label{eq:CFTDataULeadingAnomalousDimensions}
\end{equation}
As a check, its large-spin limit equals the sum of the external anomalous dimensions,
\begin{equation}
    \lim_{J\to\infty}\gamma_{(J+2,J),+}^{(1)}
    =
    \gamma_\phi^{(1)}+\gamma_\psi^{(1)}
    =
    \frac{4N_f+1}{4(3+2N_f)}\,.
    \label{eq:CFTDataULargeSpinCheck}
\end{equation}
From the correlator, we obtain
\begin{align}
    \vev{
        \lambda_{\psib\phi(J+2,J)}
        \lambda_{\phi\psi(J+2,J)}
        \gamma_{(J+2,J)}
    }_+^{(1)}
    &=
    \frac{\Gamma(J+3/2)\Gamma(J+5/2)}
    {8(3+2N_f)\Gamma(2J+1)}
    \left(
        4N_f+1+\frac{8(-1)^{J-1/2}}{2J+1}
    \right)\,,
    \label{eq:CFTDataUWeightedAnomalousDimensionsPlus}
    \\
    \vev{
        \lambda_{\psib\phi(J+2,J)}
        \lambda_{\phi\psi(J+2,J)}
        \gamma_{(J+2,J)}
    }_-^{(1)}
    &=0\,,
    \qquad J=\frac{3}{2},\frac{5}{2},\ldots\,.
    \label{eq:CFTDataUWeightedAnomalousDimensions}
\end{align}
The $+$-branch expression agrees with the product of \eqref{eq:CFTDataUTree} and \eqref{eq:CFTDataULeadingAnomalousDimensions}.

\paragraph{Order $\mathrm{O}(\veps^2)$.}
At the next order, we have not obtained closed forms for the OPE products, but they can be extracted spin by spin.
For the elementary fermion exchange, we find
\begin{equation}
    \left(
        \lambda_{\psib\phi\psi}\lambda_{\phi\psi\psib}
    \right)_-^{(2)}
    =
    \frac{117+816N_f-8N_f^2+(66+4N_f)Q_f}
    {432(3+2N_f)^3}\,.
    \label{eq:CFTDataUElementaryProductTwoLoop}
\end{equation}
The corresponding $+$-branch product vanishes.
Together with \eqref{eq:CFTDataUElementaryProduct}, this result agrees with the square of the independently computed three-point coefficient \eqref{eq:PsibPsiPhi_OPE}.

After accounting for the external dimensions and subtracting the known lower-order OPE and block contributions, including the recombined elementary-fermion contribution, the single logarithms determine the anomalous dimensions of the leading-twist family through second order:
\begin{equation}
    \Delta_{\Om}
    =
    J+d-2+\veps\gamma_{(J+2,J),+}^{(1)}
    +\veps^2\gamma_{(J+2,J),+}^{(2)}
    +\mathrm{O}(\veps^3)\,,
    \qquad J=\frac{3}{2},\frac{5}{2},\ldots\,.
    \label{eq:CFTDataULeadingDimensionsTwoLoop}
\end{equation}
We obtain
\begin{align}
    \gamma_{(J+2,J),+}^{(2)}
    &=
    \frac{234-339N_f+920N_f^2+(51+134N_f)Q_f}
    {432(3+2N_f)^3}
    +
    \frac{2\bigl[(3+2N_f-Q_f)(2J+1)-6\bigr]}
    {3(3+2N_f)^2(2J+1)^3}
    \notag\\
    &\phantom{=\ }
    +\frac{(-1)^{J-1/2}}
    {108(3+2N_f)^3(2J+1)}
    \biggl[
        (66+4N_f)Q_f-1503-1560N_f-872N_f^2
    \notag\\
    &\phantom{=\ }
        +54(3+2N_f)(5+4N_f)H_{J-1/2}
        +\frac{432(3+2N_f)(N_f+2)}{2J+1}
    \biggr]\,.
    \label{eq:CFTDataULeadingTwoLoopAnomalousDimensions}
\end{align}
Matching the remaining nonlogarithmic terms then gives, for the first two spins,
\begin{align}
    \vev{
        \lambda_{\psib\phi(7/2,3/2)}
        \lambda_{\phi\psi(7/2,3/2)}
    }_+^{(2)}
    &=
    \frac{
        2277+4362N_f+5032N_f^2-576N_f^3
        +(606+724N_f)Q_f
    }{2592(3+2N_f)^3}\,,
    \label{eq:CFTDataULeadingTwoLoopProductSpinThreeHalves}
    \\
    \vev{
        \lambda_{\psib\phi(9/2,5/2)}
        \lambda_{\phi\psi(9/2,5/2)}
    }_+^{(2)}
    &=
    \frac{
        8691831+8022630N_f+7367648N_f^2-121824N_f^3
    }{2592000(3+2N_f)^3}
    \notag\\
    &\phantom{=\ }
    +\frac{(83580+540920N_f)Q_f}{2592000(3+2N_f)^3}\,.
    \label{eq:CFTDataULeadingTwoLoopProducts}
\end{align}
The corresponding products in the $-$ branch vanish for $J=3/2,5/2,\ldots$:
\begin{equation}\label{eq:CFTDataULeadingMinusTwoLoopProducts}
    \vev{\lambda_{\psib\phi(J+2,J)}\lambda_{\phi\psi(J+2,J)}}_-^{(2)}
    =
    0\,.
\end{equation}
For the products of OPE coefficients with squared anomalous dimensions, we find
\begin{equation}\label{eq:CFTDataULeadingSquaredAnomalousDimensions}
    \vev{
        \lambda_{\psib\phi(J+2,J)}
        \lambda_{\phi\psi(J+2,J)}
        \gamma_{(J+2,J)}^2
    }_+^{(2)}
    =
    \frac{\Gamma(J+3/2)\Gamma(J+5/2)}
    {32(3+2N_f)^2\Gamma(2J+1)}
    \left(
        4N_f+1+\frac{8(-1)^{J-1/2}}{2J+1}
    \right)^2\,.
\end{equation}
This equals the tree-level product \eqref{eq:CFTDataUTree} times the square of \eqref{eq:CFTDataULeadingAnomalousDimensions}, providing a further consistency check.
For the higher-twist spinor of \eqref{eq:CFTDataULowestHigherTwistOneLoop}, the second-order contribution determines its OPE product and, through the logarithmic term, its first-order scaling dimension:
\begin{align}
    \left(\lambda_{\psib\phi\Om}\lambda_{\phi\psi\bar{\Om}}\right)_-^{(2)}
    &=
    -\frac{1179+372N_f+224N_f^2+(96+104N_f)Q_f}
    {864(3+2N_f)^3}\,,
    \label{eq:CFTDataULowestHigherTwistTwoLoop}\\
    \Delta_\Om
    &=
    \frac{7}{2}
    +\frac{2Q_f-9-16N_f}{12(3+2N_f)}\veps
    +\mathrm{O}(\veps^2)\,.
    \label{eq:CFTDataULowestHigherTwistDimension}
\end{align}
At $N_f=\infty$, setting $\veps=1$ in \eqref{eq:CFTDataULowestHigherTwistDimension} gives $\Delta_\Om=3$ at this order, in agreement with the leading term of the three-dimensional result obtained in \cite{Erramilli:2022kgp}.\footnote{The $1/N_f$ correction cannot be directly compared, as the result of \cite{Erramilli:2022kgp} is strictly for $d=3$, while ours is perturbative in $\veps$.
We observe, however, that the signs of the corrections agree.}
\endgroup

\subsection{Comments on the supersymmetric \texorpdfstring{$3d$}{3d} Ising model}
\label{subsec:SuperIsing}

The GNY model with $N_f=1/4$ formally corresponds to a single two-component Majorana fermion in three dimensions.
Its infrared fixed point is expected to describe the $\mathcal{N}=1$ supersymmetric Ising CFT~\cite{Grover:2013rc,Fei:2016sgs,Erramilli:2022kgp}.
In this subsection, we discuss several consequences of this identification for the CFT data extracted above.

At $N_f=1/4$, we have $Q_f=13/2$, and the scaling dimensions of the elementary fields and the lowest scalar composite become
\begin{align}
    \Delta_\phi
    &=
    1-\frac{3}{7}\veps+\frac{1}{49}\veps^2
    +\mathrm{O}(\veps^3)\,,
    \notag\\
    \Delta_\psi
    &=
    \Delta_\phi+\frac{1}{2}
    +\mathrm{O}(\veps^3)\,,
    \notag\\
    \Delta_{\phi^2}
    &=
    \Delta_\phi+1
    +\mathrm{O}(\veps^3)\,.
    \label{eq:SuperIsingDimensions}
\end{align}
These relations are consistent with $\Phi$, $\Psi$, and $\Phi^2$ belonging to the same supermultiplet in three dimensions.
At $N_f=1/4$, the first-order shift in \eqref{eq:CFTDataULowestHigherTwistDimension} vanishes, in agreement with the $\phi^3$ supermultiplet interpretation, which, however, predicts a nonzero second-order correction \cite{Fei:2016sgs}.

\paragraph{Emergence of the supercurrent.}
A further test of supersymmetry is provided by the spin-$3/2$ operator exchanged in the $u$-channel.
A conserved supercurrent has scaling dimension $\Delta_{\mathcal{S}}=d-1/2$.
Specializing the anomalous dimension \eqref{eq:CFTDataULeadingAnomalousDimensions} to $J=3/2$, we obtain
\begin{equation}
    \left.
    \gamma_{(7/2,3/2),+}^{(1)}
    \right|_{N_f=1/4}
    =
    0\,.
    \label{eq:SuperIsingSupercurrentOneLoop}
\end{equation}
The cancellation also holds at the next order, as follows from \eqref{eq:CFTDataULeadingTwoLoopAnomalousDimensions},
\begin{equation}
    \left.
    \gamma_{(7/2,3/2),+}^{(2)}
    \right|_{N_f=1/4}
    =
    \frac{2}{49}-\frac{3}{196}-\frac{5}{196}
    =
    0\,.
    \label{eq:SuperIsingSupercurrentTwoLoop}
\end{equation}
Thus, the dimension of this operator satisfies
\begin{equation}
    \left.
    \Delta_{\mathcal{S}}
    \right|_{N_f=1/4}
    =
    d-\frac{1}{2}+\mathrm{O}(\veps^3)\,,
    \label{eq:SuperIsingSupercurrentDimension}
\end{equation}
which reproduces the expected supercurrent dimension $\Delta_{\mathcal{S}}=5/2$ at $d=3$, through the calculated order.

We can also determine the corresponding OPE product from \eqref{eq:CFTDataUTree}, \eqref{eq:CFTDataULeadingOneLoopProducts}, and \eqref{eq:CFTDataULeadingTwoLoopProductSpinThreeHalves}:
\begin{equation}
    \left.
    \left(
        \lambda_{\psib\phi\mathcal{S}}
        \lambda_{\phi\psi\bar{\mathcal{S}}}
    \right)_+
    \right|_{N_f=1/4}
    =
    1-\frac{5}{14}\veps
    +\frac{31}{392}\veps^2
    +\mathrm{O}(\veps^3)\,.
    \label{eq:SuperIsingSupercurrentOPE}
\end{equation}
In three dimensions, the supercurrent and the stress tensor belong to the same supermultiplet.
It would be interesting to compare \eqref{eq:SuperIsingSupercurrentOPE} with the corresponding superconformal Ward identity, taking into account the normalization of our fermionic blocks.

\paragraph{Higher-spin supermultiplets.}
The supercurrent is the lowest member of a more general pattern involving higher-spin operators.
In the GNY model, the two leading bosonic singlet trajectories are obtained by diagonalizing the mixing of scalar and fermion bilinears~\cite{Giombi:2017rhm}.
At $N_f=1/4$, their one-loop anomalous dimensions are
\begin{equation}
    \gamma_{J,-}^{(1)}
    =
    \frac{1}{7}\left(1-\frac{2}{J}\right)\,,
    \qquad
    \gamma_{J,+}^{(1)}
    =
    \frac{1}{7}\left(1+\frac{2}{J+1}\right)\,,
    \qquad J=2,4,6,\ldots\,,
    \label{eq:SuperIsingBosonicHigherSpin}
\end{equation}
where the subscripts $-$ and $+$ denote the lower and upper trajectories, respectively.

Our fermionic result \eqref{eq:CFTDataULeadingAnomalousDimensions} reproduces both expressions:
\begin{align}
    \left.
    \gamma_{(J+3/2,J-1/2),+}^{(1)}
    \right|_{N_f=1/4}
    &=
    \gamma_{J,-}^{(1)}\,,
    \notag\\
    \left.
    \gamma_{(J+5/2,J+1/2),+}^{(1)}
    \right|_{N_f=1/4}
    &=
    \gamma_{J,+}^{(1)}\,.
    \label{eq:SuperIsingHigherSpinPairing}
\end{align}
These equalities are consistent with the expected pairing of the fermionic and bosonic trajectories into supermultiplets at every even spin and address the question raised in \cite{Giombi:2017rhm} about the half-integer-spin operators.
For the lower trajectory, the spin-$(J-1/2)$ fermion is the superprimary, while the spin-$J$ boson is its descendant.
For the upper trajectory, the spin-$J$ boson is the superprimary, and its spin-$(J+1/2)$ partner is a descendant.
In particular, at $J=2$ the lower trajectory contains the stress tensor and the supercurrent.

The first unprotected spin-two operator belongs to the upper trajectory.
Its two-loop scaling dimension is
\begin{equation}
    \Delta_{2,+}
    =
    d+\frac{5}{21}\veps
    +\frac{82}{1323}\veps^2
    +\mathrm{O}(\veps^3)\,.
    \label{eq:SuperIsingSpinTwo}
\end{equation}
Setting $\veps=1$ gives $\Delta_{2,+}\sim 3.30$, in reasonable agreement with the numerical estimates $\Delta_{2,+}=3.28(1)$ of~\cite{Atanasov:2022bpi} and $\Delta_{2,+}=3.39(6)$ from \cite{Tang:2025wtj}.

\paragraph{Large-spin behavior.}
The analytic bootstrap of the supersymmetric Ising model predicts that the two leading trajectories approach their common limiting twist from opposite sides, with a splitting proportional to $J^{-\Delta_\phi}$ (see equation~(48) of~\cite{Atanasov:2022bpi}).
Extending the supermultiplet identification in \eqref{eq:SuperIsingHigherSpinPairing} to second order, our fermionic anomalous dimensions predict the leading large-spin splitting
\begin{equation}
    \gamma_{J,+}-\gamma_{J,-}
    =
    \frac{4\veps}{7J}
    +
    \frac{\veps^2}{49J}
    \left[
        12\log(J)+12\gamma_{\mathrm E}-16
    \right]
    +\ldots\,.
    \label{eq:SuperIsingLargeSpinSplitting}
\end{equation}
Indeed, using \eqref{eq:SuperIsingDimensions}, we find
\begin{equation}
    J^{-\Delta_\phi}
    =
    \frac{1}{J}
    \left[
        1+\frac{3}{7}\veps\log(J)
        +\mathrm{O}(\veps^2)
    \right]\,,
    \label{eq:SuperIsingLargeSpinExponent}
\end{equation}
which reproduces the coefficient of $\veps^2\log(J)/J$ in \eqref{eq:SuperIsingLargeSpinSplitting}.
Since $\tau_\psi=\Delta_\psi-\frac12$ coincides with $\Delta_\phi$ at $N_f=1/4$, cf.~\eqref{eq:SuperIsingDimensions}, this is the supersymmetric counterpart of the behavior $(-1)^{J-1/2}J^{-\tau_\psi}$ that follows from the fermionic anomalous dimensions~\eqref{eq:CFTDataULeadingAnomalousDimensions} and~\eqref{eq:CFTDataULeadingTwoLoopAnomalousDimensions} for general $N_f$, which arises from the exchange of the elementary fermion; in three dimensions, $\phi$ and $\psi$ belong to the same supermultiplet.

\paragraph{Supersymmetric OPE relations.}
In three dimensions, superconformal symmetry also relates the three-point functions involving $\Phi$, $\Psi$, and $\Phi^2$.
With the unit-normalized operators used throughout this work, the corresponding relations are
\begin{equation}
    \frac{\lambda_{\psib\psi\phi^2}}
    {\lambda_{\phi\phi\phi^2}}
    =
    \frac{3\Delta_\phi-2}{2\Delta_\phi}\,,
    \qquad
    \frac{|\lambda_{\psib\psi\phi}|^2}
    {\lambda_{\phi\phi\phi^2}^2}
    =
    \frac{\Delta_\phi-\frac12}{\Delta_\phi}\,.
    \label{eq:SuperIsingWardIdentities}
\end{equation}
These relations follow by expanding the superfield two- and three-point functions given in Appendix A of \cite{Atanasov:2018kqw} into components and converting to our unit-normalized operators.

The perturbative coefficients computed independently in this work satisfy
\begin{align}
    \left.
    \frac{\lambda_{\psib\psi\phi^2}}
    {\lambda_{\phi\phi\phi^2}}
    \right|_{N_f=1/4}
    &=
    -\frac{\veps}{7}
    -\frac{3}{98}\veps^2
    +\mathrm{O}(\veps^3)
    \notag\\
    &=
    \frac{3\Delta_\phi+1-d}{2\Delta_\phi}
    +\mathrm{O}(\veps^3)\,,
    \label{eq:SuperIsingFirstOPERatio}\\
    \left.
    \frac{|\lambda_{\psib\psi\phi}|^2}
    {\lambda_{\phi\phi\phi^2}^2}
    \right|_{N_f=1/4}
    &=
    \frac{\veps}{14}
    +\frac{5}{98}\veps^2
    +\mathrm{O}(\veps^3)
    \notag\\
    &=
    \frac{\Delta_\phi-\frac{d-2}{2}}{\Delta_\phi}
    +\mathrm{O}(\veps^3)\,.
    \label{eq:SuperIsingSecondOPERatio}
\end{align}
Here the expressions on the second lines should be understood as perturbative identities in $d=4-\veps$.
At $d=3$, they reduce to the exact superconformal relations \eqref{eq:SuperIsingWardIdentities}.
Their agreement through $\mathrm{O}(\veps^2)$ provides a further nontrivial check of our results, without assuming a superconformal algebra in non-integer dimensions.

Using the numerical bootstrap values $\Delta_\phi=0.5844435(83)$ and $\lambda_{\phi\phi\phi^2}=1.072125(9)$ from~\cite{Atanasov:2022bpi}, the exact three-dimensional relations predict
\begin{equation}
    \lambda_{\psib\psi\phi^2}
    \simeq -0.22625\,,
    \qquad
    |\lambda_{\psib\psi\phi}|
    \simeq 0.40753\,.
    \label{eq:SuperIsingNumericalOPE}
\end{equation}
These values provide useful benchmarks for extrapolating our perturbative results to three dimensions.

To conclude, note that the dimensional continuation is also expected to reach the fermionic tricritical Ising model in $d=2$~\cite{Fei:2016sgs}.
In this theory, the scalar and fermionic fields have conformal weights $(1/10,1/10)$ and $(3/5,1/10)$, $(1/10,3/5)$, respectively \cite{Friedan:1984rv}.
It would be interesting to compute the mixed correlator exactly in two dimensions, compare it with our results near four dimensions, and see the results of a Padé interpolation for the $d=3$ point.

\section{Conclusions}
\label{sec:Conclusions}

In this work, we studied fermion--scalar four-point correlation functions across dimensions. In Section \ref{sec:ConfBlocks}, we determined $s$- and $u$-channel conformal blocks for four-point functions $\vev{\bar\Psi\Psi\Phi\Phi}$ in non-integer dimensions, obtaining their expansions in radial coordinates valid for any $d$. In Section \ref{sec:ApplicationsInYukawaCFTs}, we calculated this correlator via Feynman diagrams through $\mathrm{O}(\veps^2)$ at the Wilson--Fisher--Yukawa fixed point and expanded it in the blocks to obtain a host of OPE products and anomalous dimensions to order $\mathrm{O}(\veps^2)$.\footnote{Appendix \ref{app:scalar4pt} provides a complementary calculation and block decomposition of the scalar four-point function $\vev{\phi\phi\phi\phi}$, which has not previously been computed for the Gross--Neveu--Yukawa model.} At $N_f=1/4$, corresponding to the supersymmetric Ising model, our results pass several nontrivial checks. In particular, we recover the supercurrent in the $u$-channel, the expected pairing of bosonic and fermionic higher-spin operators at one loop, and supersymmetric relations between OPE coefficients through $\mathrm{O}(\veps^2)$. Finally, we studied the large-spin behavior of the closed-form expressions we obtained for OPE coefficients and anomalous dimensions. We found they agree with the predicted large-spin power-law behavior in the literature \cite{Fitzpatrick:2012yx,Komargodski:2012ek}, another nontrivial check of our results. 
\smallskip

Beyond obvious extensions to related models, such as the Nambu--Jona-Lasinio--Yukawa and chiral Heisenberg models, this work suggests several broader directions for future research:

\begin{itemize}
    \item \textbf{Numerical bootstrap.}
    The conformal blocks derived here provide a starting point for numerical studies of fermionic crossing equations across dimensions, extending existing three- and four-dimensional bootstrap analyses \cite{Erramilli:2022kgp,Karateev:2019pvw}. Scalar bootstrap studies already illustrate how low-lying CFT data can be followed continuously in $d$ \cite{El-Showk:2013nia,Henriksson:2022gpa}, and our perturbative results could provide analogous benchmarks for Yukawa fixed points. An important caveat is that dimensionally continued theories, including the Gross--Neveu--Yukawa model, contain negative-norm evanescent operators \cite{Hogervorst:2015akt,Ji:2018yaf}. Conventional positivity-based bootstrap results in non-integer $d$ therefore cannot be interpreted as rigorous bounds on the full continued theory. Nevertheless, when restricting to low-dimensional operators, numerical results can still sketch a picture of the properties of those operators across dimensions, such as level repulsion. In addition, developing methods that accommodate this nonunitary sector, or quantify the effect of neglecting it, is an important challenge.
    \item \textbf{Monodromy defects.}
    Monodromy defects provide another natural application of the methods developed here. Such defects always have codimension two and therefore, the corresponding bulk-channel two-point Casimir equation can be mapped to the Casimir equation for ordinary four-point blocks \cite{Billo:2016cpy}. This statement was extended to arbitrary spinning operators in \cite{Buric:2022ucg}, so the analysis of Section \ref{sec:ConfBlocks} should apply to bulk-channel blocks of fermions directly. On the other hand, for a theory in $d=4-\veps$ dimensions, local defect operators transform under the conformal group in $2-\veps$ dimensions. Extending our blocks to this range of dimensions would allow us to study four-point functions of scalar and fermionic defect operators. Their crossing equations, together with the selection rules associated with transverse rotations and the prescribed monodromy, could constrain defect spectra and OPE coefficients \cite{Gaiotto:2013nva}. This would complement existing studies of monodromy defects in free-field theories and supersymmetric models \cite{Bianchi:2021snj,Gimenez-Grau:2021wiv,Herzog:2026dst}.
    \item \textbf{Yukawa CFTs with line defects.}
    A particularly interesting setup involving defects other than monodromy defects is presented by magnetic line defects. An important observable to study in this system, extending the analysis of \cite{Giombi:2022vnz,Barrat:2023ivo}, is the two-point function of bulk fermions in the presence of a magnetic line. At quadratic order in the line coupling, our mixed bulk correlator contributes to this observable after integrating its scalar insertions along the line, addressing a contribution left unevaluated in \cite{Barrat:2023ivo}. Developing the corresponding fermionic bulk- and defect-channel blocks and spinning dispersion relations would provide access to defect spectra and bulk-to-defect OPE coefficients across dimensions, building on progress in fermionic boundary CFT and defect dispersion relations \cite{Herzog:2022jlx,Barrat:2022psm,Gimenez-Grau:2022ebb}.
    \item \textbf{Multipoint correlators.}
    Another direction is the study of multipoint correlators containing fermionic operators. For example, suitable OPE channels of $\vev{\psib\psi\phi\phi\phi\phi}$ probe three-point couplings between two exchanged fermionic primaries and a bosonic primary, providing information beyond the pairwise OPE products accessible from the four-point function considered here. Extending universal-in-spin Casimir equations to higher-point functions, perhaps by exploiting their formulation in terms of Gaudin models \cite{Buric:2021ywo,Buric:2021kgy}, would provide a framework for studying such observables across dimensions. Multipoint crossing and lightcone limits could then constrain interactions among spinning composite operators, extending the higher-point analytic and numerical bootstrap programs \cite{Antunes:2021kmm,Barrat:2021tpn,Barrat:2022eim,Antunes:2023kyz,Barrat:2024nod,Artico:2024wut,Poland:2025ide}.
\end{itemize}

\acknowledgments

We are particularly grateful to Rajeev Erramilli, Johan Henriksson, Denis Karateev and Miguel Paulos for valuable comments and discussions related to this work. We also thank Pedro Liendo for collaboration during the early stages of this project. Claude and Codex were used to assist with calculations; all reported results have been independently verified by the authors. JB is funded by the Deutsche Forschungsgemeinschaft (DFG, German Research Foundation) – Projektnummer 570367913. The research of IB is funded by Taighde Éireann – Research Ireland under Grant number SFI-22/FFP-P/11444. VS is supported by the Deutsche Forschungsgemeinschaft (DFG, German Research Foundation) under the Collaborative Research Center -- SFB 1624 ``Higher structures, moduli spaces and integrability'' -- 506632645 and by the Deutsche Forschungsgemeinschaft under Germany's Excellence Strategy -- EXC 2121 ``Quantum Universe'' -- 390833306. 
The research of PvV is supported by the European Research Council under grant ERC–AdG–101198870, IGTaFT. She also acknowledges support by the IRN:QFS network for travel funds and by the European Research Council grant FUNBOOTS, project number 101043588 during the course of this work. Views and opinions expressed are those of the authors only and do not necessarily reflect those of the European Union or the European Research Council. Neither the European Union nor the granting authority can be held responsible for them.

\appendix

\section{Position-space Casimir equations and other sectors}
\label{app:More on Spinor Hamiltonians}

In this appendix, we discuss the derivation of fermion-scalar Casimir equations from a position-space perspective. We also show how the sectors of Casimir equations from Section \ref{sec:ConfBlocks} that did not play a role in Section \ref{sec:ApplicationsInYukawaCFTs} correspond to different four-point tensor structures. We keep gamma matrices $\gamma_\mu$ as formal symbols satisfying the anticommutation relations \eqref{Clifford-algebra}, whereas the Kronecker delta satisfies
\begin{equation}\label{d-Kronecker-contraction}
    \delta^\mu_\mu = d\ .
\end{equation}
Let $\tau$ denote the formal normalized trace functional, which is linear over scalar functions, cyclic and satisfies
\begin{equation}\label{formal-unnormalised-trace}
    \tau(\mathbb{1}) = 1\,, \qquad \tau(\gamma_\mu \gamma_\nu) = \delta_{\mu\nu}\,, \qquad \tau(\gamma_\mu \gamma_\nu \gamma_\rho \gamma_\sigma) = \delta_{\mu\nu} \delta_{\rho\sigma} - \delta_{\mu\rho} \delta_{\nu\sigma} + \delta_{\mu\sigma} \delta_{\nu\rho}\ .
\end{equation}
Finally, if $X$ is a product of gamma matrices, denote by $\widetilde X$ the same product in reversed order. The four sets of conformal generators at points $x_1,\dots,x_4$ act as
\begin{equation}\label{eq:wd-generators}
    \begin{aligned}
        \mathcal{P}^{(i)}_\mu & =\partial_{i,\mu}\,, \qquad &&\mathcal{D}^{(i)} = x_i\cdot\partial_i + \Delta_i\,,\\
 \mathcal{M}^{(i)}_{\mu\nu} & = x_{i,\nu} \partial_{i,\mu} - x_{i,\mu}\partial_{i,\nu}+\mathsf S^{(i)}_{\mu\nu}\,,\qquad &&\mathcal{K}^{(i)}_\mu = x_i^2\partial_{i,\mu} - 2x_{i,\mu}\mathcal{D}^{(i)} + 2 x_i^\nu\mathsf S^{(i)}_{\mu\nu}\ .
    \end{aligned}
\end{equation}
Here the action of spin matrices on matrix-valued functions $F$ is given by
\begin{equation}\label{eq:wd-spin-actions}
 \mathsf S^{(1)}_{\mu\nu} F = F M_{\mu\nu}\,, \qquad \mathsf S^{(2)}_{\mu\nu} F = - M_{\mu\nu}F\,, \qquad
 \mathsf S^{(3)}_{\mu\nu} = \mathsf S^{(4)}_{\mu\nu} = 0\,,
\end{equation}
where $M_{\mu\nu}$ are the spinor representation matrices \eqref{spin-representation-matrices}.

\subsection{Tensor structures for various spinor types}
\label{AA:Other spinor types}

In this appendix, we discuss all four-point fermion-scalar tensor structures, including parity-odd ones.

\subsection*{Odd dimensions}

We start with odd spacetime dimensions, $d=2n+1$. In this case, there are four four-point tensor structures. In addition to \eqref{eq:FourPoint_TensorStructures}, we have
\begin{equation}\label{T3-T4-tensor-structures}
\mathbb{T}_3 = -\frac{\slashed{x}_{23}\,\slashed{x}_{31}}{(x_{12}^2)^{\Delta_\psi}(x_{34}^2)^{\Delta_\phi}|x_{23}|\,|x_{13}|}\,, \qquad 
\mathbb{T}_4 = \frac{\slashed{x}_{24}\,\slashed{x}_{41}}{(x_{12}^2)^{\Delta_\psi}(x_{34}^2)^{\Delta_\phi}|x_{24}|\,|x_{14}|}\ .
\end{equation}
We have suppressed spinor indices both in \eqref{4pt-function-intro} and \eqref{T3-T4-tensor-structures}, but since $\slashed{x}_{ij}$ are matrices, they carry a pair of spinor indices, one for each of the two fermions in the correlator. The action of conformal generators at points $x_i$ is written in \eqref{eq:wd-generators}-\eqref{eq:wd-spin-actions}. One checks directly that under this action the four structures $\mathbb{T}_1,\dots,\mathbb{T}_4$ satisfy conformal Ward identities. Out of the structures, $\mathbb{T}_{1,2}$ are parity-even, while $\mathbb{T}_{3,4}$ are parity-odd.

\subsection*{Even dimensions}

We turn to even dimensions, $d=2n$. In this case, if $\Psi,\bar\Psi$ in \eqref{4pt-function-intro} are Dirac spinors, we have eight tensor structures. Four of them are $\mathbb{T}_1,\dots,\mathbb{T}_4$ given in \eqref{eq:FourPoint_TensorStructures} and \eqref{T3-T4-tensor-structures}. The other four tensor structures are given by $\Gamma_\ast\mathbb{T}_1,\dots,\Gamma_\ast\mathbb{T}_4$, where $\Gamma_\ast$ is defined in \eqref{Gamma-star}. Defined in this way, the eight tensor structures are matrices carrying two Dirac spinor indices, one for each fermion in \eqref{4pt-function-intro}. Similarly as in the odd-dimensional case, one checks that the tensor structures are annihilated by sums of conformal generators, whose action is given in \eqref{eq:wd-generators}-\eqref{eq:wd-spin-actions}.
\smallskip

Now consider the cases where some of the fermions are chiral or anti-chiral. The above tensor structures are not valid in the literal sense any more, as they have too many indices. Let us write any one of the above structures as
\begin{equation}
    \mathbb{T}^{(\alpha,\dot\alpha)}{}_{(\beta,\dot\beta)}\,,
\end{equation}
where $\alpha,\beta$ are chiral spinor indices and $\dot\alpha,\dot\beta$ those of anti-chiral spinors. To restrict to spinors of various chirality, one simply considers the appropriate subset of indices. Thanks to this structure, we can write the tensor structures in the same way independently of the type of spinors, understanding that the appropriate index restrictions have been performed. For different choices of chiralities, some of the tensor structures vanish, namely
\begin{align}
    & (\mathbb{T}_3)^\alpha{}_{\dot\beta} = (\mathbb{T}_4)^\alpha{}_{\dot\beta} = (\Gamma_\ast \mathbb{T}_3)^\alpha{}_{\dot\beta} = (\Gamma_\ast \mathbb{T}_4)^\alpha{}_{\dot\beta}=0\,, \quad (\mathbb{T}_3)^{\dot\alpha}{}_\beta = (\mathbb{T}_4)^{\dot\alpha}{}_\beta = (\Gamma_\ast \mathbb{T}_3)^{\dot\alpha}{}_\beta = (\Gamma_\ast \mathbb{T}_4)^{\dot\alpha}{}_\beta = 0\,,\\
    & (\mathbb{T}_1)^\alpha{}_\beta = (\mathbb{T}_2)^\alpha{}_\beta = (\Gamma_\ast \mathbb{T}_1)^\alpha{}_\beta = (\Gamma_\ast \mathbb{T}_2)^\alpha{}_\beta=0\,, \quad (\mathbb{T}_1)^{\dot\alpha}{}_{\dot\beta} = (\mathbb{T}_2)^{\dot\alpha}{}_{\dot\beta} = (\Gamma_\ast \mathbb{T}_1)^{\dot\alpha}{}_{\dot\beta} = (\Gamma_\ast \mathbb{T}_2)^{\dot\alpha}{}_{\dot\beta} =0\ .
\end{align}
Together with the identities
\begin{align}
    & (\Gamma_\ast\mathbb{T}_3)^\alpha{}_\beta = (\mathbb{T}_3)^\alpha{}_\beta\,, \quad (\Gamma_\ast\mathbb{T}_4)^\alpha{}_\beta = (\mathbb{T}_4)^\alpha{}_\beta\,, \quad (\Gamma_\ast\mathbb{T}_3)^{\dot\alpha}{}_{\dot\beta} = -(\mathbb{T}_3)^{\dot\alpha}{}_{\dot\beta}\,, \quad (\Gamma_\ast\mathbb{T}_4)^{\dot\alpha}{}_{\dot\beta} = -(\mathbb{T}_4)^{\dot\alpha}{}_{\dot\beta}\,,\\
    & (\Gamma_\ast\mathbb{T}_1)^\alpha{}_{\dot\beta} = (\mathbb{T}_1)^\alpha{}_{\dot\beta}\,, \quad(\Gamma_\ast\mathbb{T}_2)^\alpha{}_{\dot\beta} = (\mathbb{T}_2)^\alpha{}_{\dot\beta}\,, \quad (\Gamma_\ast\mathbb{T}_1)^{\dot\alpha}{}_\beta = -(\mathbb{T}_1)^{\dot\alpha}{}_\beta\,, \quad
(\Gamma_\ast\mathbb{T}_2)^{\dot\alpha}{}_\beta = -(\mathbb{T}_2)^{\dot\alpha}{}_\beta\,,
\end{align}
these reduce the number of independent structures to the numbers written in Section \ref{SS:General Casimir equations}.

\subsection{Position-space Casimir equations in the \texorpdfstring{$u$}{u}-channel}
\label{AA:Casimir equations in position space}

Keeping the definition \eqref{eq:FourPoint_TensorStructures} and using the rules \eqref{d-Kronecker-contraction}-\eqref{formal-unnormalised-trace}, we have
\begin{equation}
    \tau\left(\widetilde\Tds_i \Tds_j\right) = \frac{1}{(x_{12}^2)^{2\Delta_\psi}(x_{34}^2)^{2\Delta_\phi}} \begin{pmatrix}
        1 & \xi\\
        \xi & 1
    \end{pmatrix}_{ij}\,, \qquad \xi = \frac{1+u-v}{2\sqrt{u}}\ .
\end{equation}
Therefore, we may define the projectors
\begin{equation}\label{projectors}
    \mathbb{P}_1 = (x_{12}^2)^{2\Delta_\psi}(x_{34}^2)^{2\Delta_\phi} \frac{\widetilde\Tds_1 - \xi \widetilde\Tds_2}{1-\xi^2}\,, \qquad \mathbb{P}_2 = (x_{12}^2)^{2\Delta_\psi}(x_{34}^2)^{2\Delta_\phi} \frac{\widetilde\Tds_2 - \xi \widetilde\Tds_1}{1-\xi^2}\,,
\end{equation}
so that $\tau(\mathbb{P}_i \Tds_j) = \delta_{ij}$. Consequently
\begin{equation}
    f_i = \tau\left(\mathbb{P}_i \langle\bar\Psi\Psi\Phi\Phi\rangle\right)\ .
\end{equation}
We move on to discuss the Casimir equations. The $u$-channel Casimir operator is given in terms of generators \eqref{eq:wd-generators} by
\begin{equation}\label{eq:wd-casimir-definition}
 \mathcal{C}^{(23)} = (\mathcal{D}^{(23)})^2 + \frac12\bigl( \mathcal{P}^{(23)}_\mu \mathcal{K}^{(23)}_\mu +\mathcal{K}^{(23)}_\mu \mathcal{P}^{(23)}_\mu\bigr)-\frac12 \mathcal{M}^{(23)}_{\mu\nu}\mathcal{M}^{(23)}_{\mu\nu}\,,
\end{equation}
where the summation over indices $\mu,\nu$ is understood and $X^{(23)}$ stands for $X^{(2)}+X^{(3)}$ for any $X\in\mathfrak{g}$. To make progress, we partially fix the frame by setting
\begin{equation} \label{eq:wd-infinity-frame}
 \mathcal{A} (x,y) = \lim_{L\to\infty}L^{2\Delta_\phi} \langle\bar\Psi(0)\Psi(x)\Phi(y)\Phi(Ln)\rangle \,, \qquad n^2=1\,,
 \qquad x=x_2\,, \quad y=x_3\ .
\end{equation}
We can write the Casimir operator as
\begin{equation}\label{eq:wd-cross-casimir}
 \mathcal{C}^{(23)} = \mathcal{C}^{(2)} + \mathcal{C}^{(3)} + 2\mathcal{D}^{(2)}\mathcal{D}^{(3)} + \mathcal{P}^{(2)}_\mu \mathcal{K}^{(3)}_\mu + \mathcal{P}^{(3)}_\mu \mathcal{K}^{(2)}_\mu - \mathcal{M}^{(2)}_{\mu\nu} \mathcal{M}^{(3)}_{\mu\nu}\,,
\end{equation}
where $\mathcal{C}^{(2)}$ and $\mathcal{C}^{(3)}$ are the Casimir eigenvalues
\begin{equation}\label{eq:wd-one-point-values}
 \mathcal C^{(2)} = \Delta_\psi \left(\Delta_\psi - d\right) + \frac{d(d-1)}{8}\,, \qquad \mathcal C^{(3)} = \Delta_\phi \left(\Delta_\phi-d\right)\ .
\end{equation}
The remaining terms appearing in \eqref{eq:wd-cross-casimir} evaluated in the frame \eqref{eq:wd-infinity-frame} are
\begin{align}
 \mathcal{D}^{(2)} \mathcal{D}^{(3)} & = x_\mu y_\nu \partial_{x_\mu} \partial_{y_\nu} + \Delta_\phi \,x\cdot\partial_x + \Delta_\psi\, y\cdot\partial_y + \Delta_\psi \Delta_\phi\,,\label{position-space-identity-7}\\
 \mathcal{P}^{(2)}_\mu \mathcal{K}^{(3)}_\mu & =\bigl(y^2\delta_{\mu\nu}-2y_\mu y_\nu\bigr) \partial_{x_\mu}\partial_{y_\nu} - 2 \Delta_\phi \,y\cdot\partial_x\,,\label{position-space-identity-8}\\
 \mathcal{P}^{(3)}_\mu \mathcal{K}^{(2)}_\mu & =\bigl(x^2\delta_{\mu\nu}-2x_\mu x_\nu\bigr)\partial_{x_\mu}\partial_{y_\nu} - 2\Delta_\psi \,x\cdot\partial_y - 2x_\nu M_{\mu\nu}\partial_{y_\mu}\,,\label{position-space-identity-9}\\
 \mathcal{M}^{(2)}_{\mu\nu} \mathcal{M}^{(3)}_{\mu\nu} & =\bigl[2x\cdot y\,\delta_{\mu\nu} - 2y_\mu x_\nu\bigr] \partial_{x_\mu}\partial_{y_\nu}
       - 2y_\nu M_{\mu\nu}\partial_{y_\mu}\ .\label{position-space-identity-10}
\end{align}
We learn
\begin{align}\label{eq:wd-compact-casimir}
 \mathcal{C}^{(23)} & = \bigl(R^2\delta_{\mu\nu} - 2 R_\mu R_\nu\bigr)
          \partial_{x_\mu}\partial_{y_\nu} + 2 \Delta_\phi R\cdot\partial_x - 2\Delta_\psi R\cdot\partial_y - 2 R_\nu M_{\mu\nu}\partial_{y_\mu} + k_d\,,
\end{align}
where $R=x-y$ and
\begin{equation}
    k_d = \left(\Delta_\psi + \Delta_\phi\right) \left(\Delta_\psi + \Delta_\phi - d\right) + \frac{d(d-1)}{8}\ .
\end{equation}
Next, we wish to perform the reduction of this operator to the cross ratio space. In the partial frame \eqref{eq:wd-infinity-frame}, the tensor structures become
\begin{equation}
    \mathbb{t}_1 \equiv \lim_{L\to\infty} L^{2\Delta_\phi}\Tds_1 = -\frac{\slashed{x}}{\left(x^2\right)^{\Delta_\psi+1/2}}\,, \qquad \mathbb{t}_2 \equiv \lim_{L\to\infty} L^{2\Delta_\phi}\Tds_2 = -\frac{\slashed{y}}{\left(x^2\right)^{\Delta_\psi} |y|}\,,
\end{equation}
whereas the cross ratios read
\begin{equation}
    u = \frac{x^2}{y^2}\,, \qquad v = \frac{R^2}{y^2}\ .
\end{equation}
In order to perform the reduction, we use the identities
\begin{align}
 \partial_{x_\mu} u & =\frac{2x_\mu}{y^2}\,, & \partial_{y_\nu} u & =-\frac{2u y_\nu}{y^2}\,, & \partial_{x_\mu}\partial_{y_\nu} u & = -\frac{4x_\mu y_\nu}{y^4}\,, \label{position-space-identity-1}\\
 \partial_{x_\mu} v & =\frac{2R_\mu}{y^2}\,, & \partial_{y_\nu} v & = -\frac{2(R_\nu+ v y_\nu)}{y^2}\,, & \partial_{x_\mu}\partial_{y_\nu}v
 &=-\frac{2\delta_{\mu\nu}}{y^2} - \frac{4R_\mu y_\nu}{y^4}\ . \label{position-space-identity-2}
\end{align}
\begin{align}
    \partial_{x_\mu}\mathbb{t}_1 & = -\frac{\gamma_\mu}{(x^2)^{\Delta_\psi+1/2}} - \frac{(2\Delta_\psi+1) x_\mu}{x^2} \mathbb{t}_1\,, \qquad
 \partial_{y_\nu}\mathbb{t}_1 =0\,, \label{position-space-identity-3} \\
 \partial_{x_\mu} \mathbb{t}_2 & =-\frac{2\Delta_\psi x_\mu}{x^2} \mathbb{t}_2\,, \qquad \partial_{y_\nu} \mathbb{t}_2 =-\frac{\gamma_\nu}{x^{2\Delta_\psi}|y|}-\frac{y_\nu}{y^2} \mathbb{t}_2\,, \qquad \partial_{x_\mu}\partial_{y_\nu}\mathbb{t}_2 =-\frac{2\Delta_\psi x_\mu}{x^2}\partial_{y_\nu}\mathbb{t}_2\ . \label{position-space-identity-4}
\end{align}
Both of the above sets of identities are written in a way that is uniform in the spacetime dimension. Finally, the calculation also makes use of
\begin{equation}\label{position-space-identity-5}
 x\cdot y = \frac{y^2}{2} (1+u-v)\,, \qquad R\cdot x = \frac{y^2}{2} (u+v-1)\,, \qquad R\cdot y = \frac{y^2}{2} (u-v-1)\,,
\end{equation}
\begin{equation}\label{position-space-identity-6}
 M_{\mu\nu}\gamma^\mu = -\frac{d-1}{2}\gamma_\nu\,, \qquad \slashed x\slashed y\slashed x = 2(x\cdot y)\slashed x - x^2 \slashed y\ .
\end{equation}
Putting everything together, we arrive at the Casimir acting on functions $f_i(u,v)$. To write it, set
\begin{equation}
    \mathcal{A} = f_1(u,v) \mathbb{t}_1 + f_2(u,v) \mathbb{t}_2\,, \qquad \mathcal{C}^{(23)}\mathcal{A} = \sum_{i=1}^2 \mathbb{t}_i(\mathcal{C}_u f)_i\,,
\end{equation}
where $f = (f_1,f_2)^T$. Then
\begin{equation}\label{eq:complete-position-C}
    \mathcal C_u = 2u\bigl[(1-u)^2 - v(1+u)\bigr]\partial_u^2 + 4uv(u-v-1)\partial_u\partial_v + 2 v^2 (1+u-v)\partial_v^2 + \mathsf A_u\partial_u + \mathsf A_v\partial_v + \mathsf A_0\,,
\end{equation}
where
\begin{align}
 \mathsf A_u & = (1-2\Delta_\phi-2\Delta_\psi)(1-u-v) \id_2 + 2 \begin{pmatrix}
 -2u + u(u-v) & \sqrt u(1-2u)\\
 \sqrt{u} & -u + 2u(u-v)
 \end{pmatrix}\,, \label{eq:AU-complete}\\[3pt]
 \mathsf A_v & = -2v \begin{pmatrix}
 d-1-2\Delta_\phi-2\Delta_\psi-u+v & 2\sqrt{u}\\
 0 & d-2-2\Delta_\phi-2\Delta_\psi-2u+2v
 \end{pmatrix}\,, \label{eq:AV-complete}\\[3pt]
 \mathsf A_0 & = (k_d - 2 \Delta_\phi \Delta_\psi) \id_2 + \begin{pmatrix}
  \Delta_\phi + \frac{\Delta_\phi (2\Delta_\psi + 1)(1-v)}{u} & (d-2)\sqrt{u} - \frac{2\Delta_\psi}{\sqrt{u}}\\
 \frac{-2\Delta_\phi}{\sqrt{u}} & \Delta_\psi + \frac{u-v+3-2d}{2} +\frac{\Delta_\psi (2\Delta_\phi+1)(1-v)}{u}
 \end{pmatrix}\ . \label{eq:A0-complete}
\end{align}
After changing variables according to \eqref{eq:CrossRatios} and \eqref{u1u2-zzb-change-of-variables}, one obtains
\begin{equation}
    \mathcal{H}_u = S_d^{-1} C_u S_d\,,
\end{equation}
relating the position-space Casimir \eqref{eq:complete-position-C} to the Hamiltonian \eqref{final-u-channel-Hamiltonian}, where $S_d$ is given in \eqref{Sd-transformation}.

\subsection{Parity-odd Casimir equations}

In this appendix, we show how the $u$-channel Casimir equations in the sector of tensor structures \eqref{T3-T4-tensor-structures} reduce to the Hamiltonian eigenvalue problem with potential \eqref{eq:plus}. The derivation follows the same steps as in \ref{AA:Casimir equations in position space}. In the partial frame \eqref{eq:wd-infinity-frame}, the rescaled tensor structures become
\begin{equation}\label{t3-t4-frame}
\mathbb{t}_3 = \frac{1}{(x^2)^{\Delta_\psi}\sqrt v}\left(\frac{\slashed x\,\slashed y}{y^2}-\id\right)\,, \qquad \mathbb{t}_4=-\frac{\id}{(x^2)^{\Delta_\psi}}\ .
\end{equation}
Setting $\mathcal{C}^{(23)} (f_3\mathbb{t}_3 + f_4\mathbb{t}_4) = (C_{u,-}f)_3\mathbb{t}_3+(C_{u,-}f)_4\mathbb{t}_4$, one obtains
\begin{equation}
    \mathcal C_{u,-}= 2u\bigl((1-u)^2-v(1+u)\bigr)\partial_u^2 + 4uv(u-v-1)\partial_u\partial_v + 2v^2(1+u-v)\partial_v^2 + A_u^-\partial_u+A_v^-\partial_v+A_0^-\,,
\end{equation}
\begin{align}
 A_u^- & = 2(1-\Delta_\psi-\Delta_\phi)(1-u-v) + 3u(u-v-1) + 2u\sqrt v\,\sigma_1\,,\\
 A_v^- & = v\bigl[1-2d+4\Delta_\psi+4\Delta_\phi+3(u-v)\bigr] + 2v^{3/2}\sigma_1\,, \qquad A_0^-= k_d-\frac{2\Delta_\psi\Delta_\phi(u+v-1)}u\ .
\end{align}
One can see that by changing the basis to $\mathbb{t}_3\pm\mathbb{t}_4$, the two equations separate. Moreover, changing coordinates according to \eqref{eq:CrossRatios} and \eqref{u1u2-zzb-change-of-variables} and setting 
\begin{equation}\label{Sdminus}
S_{d,-}=\frac{(\cosh t_1-\cosh t_2)^{\Delta_\psi+\Delta_\phi-\frac12}}{2^{\Delta_\psi+\Delta_\phi+\frac{d-1}{2}}\,(\sinh t_1\sinh t_2)^{\frac d2}}
\begin{pmatrix}
\cosh\frac{t_1+t_2}{2} & -\cosh\frac{t_1-t_2}{2}\\[2pt]
-\cosh\frac{t_1-t_2}{2} & \cosh\frac{t_1+t_2}{2}\end{pmatrix}\,,
\end{equation}
one shows
\begin{equation}
  S_{d,-}^{-1} \mathcal C_{u,-}S_{d,-} = \partial_{t_1}^2 + \partial_{t_2}^2 + V_{u,-}^{(d)} \,,
\end{equation}
where the potential $V_{u,-}^{(d)}$ is given in \eqref{eq:plus} with $\beta = -\alpha$. Therefore, the relation between $f$ and $\psi$ is $f = S_{d,-}\psi$.

\subsection{Position-space Casimir equations in the \texorpdfstring{$s$}{s}-channel}
\label{AA:Position space Casimir equations in the s-channel}

Here, we repeat the analysis of Appendix \ref{AA:Casimir equations in position space} in the $s$-channel. Reducing the Casimir $\mathcal{C}^{(12)}$ similarly to $\mathcal{C}^{(23)}$ above, we obtain
\begin{equation}\label{eq:s-complete}
 \mathcal C_s = 2u^2(1-u+v)\partial_u^2 - 4uv(1+u-v)\partial_u\partial_v + 2v(1-u-2v-uv+v^2)\partial_v^2 + B_u^s\partial_u + B_v^s\partial_v + B_0^s\,,
\end{equation}
where
\begin{align}
 B_0^s & =\begin{pmatrix}
 0&-(d-2)\sqrt{u}\\
 0&(2d-3-u+v)/2
 \end{pmatrix}\,, \qquad B_u^s =\begin{pmatrix}
 -2u (d-1+u-v) & 4u^{3/2}\\
 0 & -2u(d+2u-2v)
 \end{pmatrix}\,, \\[2pt]
 B_v^s & = \begin{pmatrix}
 -2(-1+u+2v+uv-v^2)& 4\sqrt{u}\, v\\
 0&-2(-1+u+3v+2uv-2v^2)
 \end{pmatrix}\ .
\end{align}
Then we have
\begin{equation}
    \mathcal{H}_s = S_{d,s}^{-1} \mathcal{C}_s S_{d,s}\,,
\end{equation}
where the Hamiltonian $\mathcal{H}_s$ is given in \eqref{final-s-channel-Hamiltonian}, the coordinates $(u,v)$ are related to $(t_1,t_2)$ by \eqref{coordinate-changes-1} and \eqref{eq:CrossRatios} and $S_{d,s}$ is given by
\begin{equation}
    S_{d,s}=\frac{(\sinh t_1\sinh t_2)^{1-\frac{d}{2}}}{\sqrt{\sinh^2 t_1-\sinh^2 t_2}}
\begin{pmatrix}
1 & -\frac{\cosh t_1\cosh t_2-1}{2\sinh t_1\sinh t_2}\\[2pt]
0 & -\frac{\cosh t_1-\cosh t_2}{2\sinh t_1\sinh t_2}\end{pmatrix} \ .
\end{equation}

\subsection{Spinor Hamiltonian in the (14)(32) channel}

In this appendix, we give more details on spinor Hamiltonians appearing in the $u$-type channels. Consider the channel obtained by fusing fields in \eqref{4pt-function-intro} as $(14)(32)$. This should be equivalent to the $u$-channel considered in the main text, but is not manifestly so from the point of view of the resulting Hamiltonian. Indeed, we have representations
\begin{equation}
    \rho = \left(-2\alpha, \varrho\right)\,, \qquad \sigma = \left(2\beta, \varsigma\right)\,,
\end{equation}
with $\beta=\alpha$ and $\varrho,\varsigma\in\{\chiral,\antich,\spinor\}$. Notice that $\beta$ has the opposite sign compared to the main text. Let us denote the above permutation by $u'$-channel. Let $(t_1,t_2)$ and $(t_1',t_2')$ denote the $u$-channel and $u'$-channel coordinates, respectively. In other words, the construction of these coordinates is performed in the same way starting from a different ordering of the four points. Then we have
\begin{equation}
    t_1' = t_1 + i\pi\,, \qquad t_2' = t_2\ .
\end{equation}
The equivalence of $u$- and $u'$-channels now follows from the identity
\begin{equation}
    V^{(d)}_{u,\pm}(\alpha,\beta;t_1,t_2) = V^{(d)}_{u,\mp}(\alpha,-\beta;t_1 - i\pi, t_2)\,,
\end{equation}
which is verified directly using equations \eqref{eq:plus} and \eqref{eq:minus}.

\section{Spinor conventions in four dimensions}
\label{app:SpinorConventions}

In this appendix, we provide the conventions used in perturbative calculations. We use Euclidean signature and $N_f$ four-component Dirac fermions. In four dimensions, the Dirac fields decompose into Weyl components as
\begin{equation}
    \psi^{a,A}
    =\begin{pmatrix}\chi^a_\alpha\\ \bar\xi^{a,\dot\alpha}\end{pmatrix}\,,
    \qquad
    \psib^a_A
    =\begin{pmatrix}\xi^{a,\alpha}&\bar\chi^a_{\dot\alpha}\end{pmatrix}\,,
\end{equation}
where $A=1,\ldots,4$ and $\alpha,\dot\alpha=1,2$. Dotted and undotted indices label the two $\mathrm{SU}(2)$ factors of $\operatorname{Spin}(4)$, and barred and unbarred fields are independent Grassmann variables. Weyl indices are raised and lowered using
\begin{equation}
    \chi^\alpha=\epsilon^{\alpha\beta}\chi_\beta\,,
    \qquad
    \chi_\alpha=\epsilon_{\alpha\beta}\chi^\beta\,,
    \qquad
    \epsilon^{12}=-\epsilon^{21}=\epsilon_{21}=-\epsilon_{12}=1\,,
\end{equation}
with the same convention for dotted indices.

We choose the chiral basis
\begin{equation}
    \gamma_\mu
    =\begin{pmatrix}0&\sigma_\mu\\ \bar\sigma_\mu&0\end{pmatrix}\,,
    \qquad
    \sigma_\mu=(\mathds{1}_2,i\sigma^j)\,,
    \qquad
    \bar\sigma_\mu=(\mathds{1}_2,-i\sigma^j)\,,
\end{equation}
where $\mu=0,1,2,3$, $j=1,2,3$, and $\sigma^j$ are the Pauli matrices.
These matrices obey
\begin{equation}
    \gamma_\mu^\dagger=\gamma_\mu\,,
    \qquad
    \{\gamma_\mu,\gamma_\nu\}=2\delta_{\mu\nu}\mathds{1}_4\,.
\end{equation}
The Hermitian chirality matrix is
\begin{equation}
    \gamma_5=\begin{pmatrix}\mathds{1}_2&0\\0&-\mathds{1}_2\end{pmatrix}\,,
    \qquad
    \{\gamma_5,\gamma_\mu\}=0\,,
    \qquad
    \gamma_5^2=\mathds{1}_4\,.
\end{equation}
We write $\slashed{x} = x_\mu \gamma_\mu$ and $\spd = \gamma_\mu \pd_\mu$.

The Weyl decomposition and explicit matrices above apply in four dimensions.
In dimensional regularization, we use the formal $d$-dimensional Clifford algebra with $d=4-\veps$, while keeping $\operatorname{tr}(\mathds{1})=4$.
\section{Feynman rules}
\label{app:PerturbationTheory}

In this appendix, we review essential aspects of perturbation theory in the context of the Yukawa CFT studied in Section \ref{sec:ApplicationsInYukawaCFTs}.

\paragraph{Free propagators.}
The propagators have the following expressions in $d$ dimensions:
\begin{align}
    \text{Scalars:} & \qquad \ScalarPropagator = \delta^{IJ}\, \Delta_{12}\,, 
    \label{eq:Scalars_Propagator}\\
    \text{Fermions:} & \qquad \FermionPropagator = - \delta^{ab}\, \spd_1 \Delta_{12}\,,
    \label{eq:Fermions_Propagator}
\end{align}
where we defined the propagator function as
\begin{equation}
    \Delta_{ij} = \frac{\Gamma(d/2-1)}{4 \pi^{d/2} (x_{ij}^2)^{d/2-1}}\,.
    \label{eq:PropagatorFunction_ArbitraryD}
\end{equation}
At $d=4$, this reduces to the well-known expression
\begin{equation}
    I_{ij} = \frac{1}{4\pi^2 x_{ij}^2}\,.
    \label{eq:PropagatorFunction_4D}
\end{equation}

\paragraph{Vertices.}
The interactions in \eqref{eq:Action} can be summarized via two vertices, which are
\begin{align}
    \VertexFermionFermionScalar
    &=
    -g_0 (\Gamma^I)^{ba} \int \mathrm{d}^d x_5\,,
    \label{eq:VertexYukawa} \\
    \VertexFourScalars
    &=
    -\frac{\lambda_0}{3}
    \left(
        \delta^{IJ}\delta^{KL}
        +\delta^{IK}\delta^{JL}
        +\delta^{IL}\delta^{JK}
    \right)
    \int \mathrm{d}^d x_5\,.
    \label{eq:VertexScalars}
\end{align}
The integration is over the interaction vertex; propagators are attached according to \eqref{eq:Scalars_Propagator} and \eqref{eq:Fermions_Propagator}.
Each closed fermion loop contributes a minus sign and a trace over spinor and flavor indices.
In the GNY model, the flavor trace gives $N_f$, while $\operatorname{tr}(\mathds{1})=4$.
\section{Integrals and identities}
\label{app:IntegralsAndIdentities}

We collect in this appendix the integrals used throughout Section \ref{sec:ApplicationsInYukawaCFTs} for the calculation of the four-point function of two scalars and two fermions in Yukawa CFTs, as well as useful identities.

\subsection{Identities}
\label{subsec:Identities}

We gather useful identities in this section.
Derivatives on translation-invariant functions, such as propagators, can always be swapped by derivatives on the other variable, at the cost of a minus sign:
\begin{equation}
    \pd_{1 \mu} f(x_1, x_2)
    =
    - \pd_{2 \mu} f(x_1, x_2)\,.
    \label{eq:DerivativeIdentity}
\end{equation}
One essential identity is the Klein-Gordon equation
\begin{equation}
    \pd_1^2 \Delta_{12}
    =
    - \delta^{(d)} (x_{12})\,.
    \label{eq:KleinGordon}
\end{equation}
We often use the Feynman slash notation, defined via
\begin{equation}
    \slashed{a} = \gamma_\mu a_\mu\,.
    \label{eq:Slashed_Definition}
\end{equation}
The product of two identical slashed vectors simplifies to
\begin{equation}
    \slashed{a} \slashed{a} = \mathds{1}_4\, a^2\,.
    \label{eq:Slashed_Identity}
\end{equation}
The slashed derivative of a slashed vector gives
\begin{equation}
    \spd_1 \slashed{x}_{12} = d\, \mathds{1}\,,
    \label{eq:SlashedDerivative_Identity1}
\end{equation}
which at $d=4$ leads to
\begin{equation}
    \slashed{x}_{12} I_{12}^2
    =
    - \frac{1}{8 \pi^2} \spd_1 I_{12}\,.
    \label{eq:SlashedDerivative_Identity2}
\end{equation}
This can be used to obtain
\begin{equation}
    \slashed{x}_{12} \spd_1 I_{12}
    =
    \spd_1 I_{12}\, \slashed{x}_{12}
    =
    - 2 \mathds{1}_4\, I_{12}\,.
    \label{eq:SlashedDerivative_Identity3}
\end{equation}

\subsection{Integrals}
\label{subsec:Integrals}

We now evaluate the integrals that appear throughout Section \ref{sec:ApplicationsInYukawaCFTs}.
Massless integrals in the $\veps$-expansion have been studied extensively in the literature \cite{Boos:1990rg,Usyukina:1992wz,Usyukina:1992jd,Usyukina:1993ch,Usyukina:1994iw,Davydychev:1999bi,Davydychev:1999mq,Davydychev:2000kw,Davydychev:2000na,Davydychev:2002nv}, and in the following we borrow many well-known results from these papers.

\paragraph{Three-point one-loop integrals.}
The first integral of interest is the following three-point expression in $d$ dimensions:
\begin{equation}
    Y_{123}
    =\,
    \YIntegral\,
    =
    \int \mathrm{d}^d x_4\, \Delta_{14} \Delta_{24} \Delta_{34}\,,
    \label{eq:Y123_Definition}
\end{equation}
where $\Delta_{ij}$ refers to the $d$-dimensional scalar propagator defined in \eqref{eq:PropagatorFunction_ArbitraryD}.
Using \eqref{eq:DerivativeIdentity} and integration by parts, it is easy to show that
\begin{equation}
    \pd_{1 \mu} Y_{123}
    =
    - (\pd_{2 \mu} + \pd_{3 \mu}) Y_{123}\,.
    \label{eq:DY123_Identity}
\end{equation}
Applying the Green's equation \eqref{eq:KleinGordon} results in
\begin{equation}
    \pd_1^2 Y_{123}
    =
    - \Delta_{12} \Delta_{13}\,.
    \label{eq:DY123_KleinGordon}
\end{equation}

Massless three-point integrals have been solved for arbitrary powers of the propagators in arbitrary dimensions (see Eq. (23) in \cite{Boos:1990rg}).
For our purposes, we only need the terms $\Om(\veps^0)$ and $\Om(\veps^1)$.
The integral can be split into simpler ones by noting that
\begin{equation}
    Y_{123}
    =
    \int \mathrm{d}^d x_4 I_{14} I_{24} I_{34}
    +
    \frac{3 \kappa_E \veps}{2} Y_{123}^{(0)}
    +
    \frac{\veps}{2}
    \left( Y_{12,3}^{(0)} + Y_{23,1}^{(0)} + Y_{31,2}^{(0)} \right)
    +
    \mathrm{O} (\veps^2)\,,
    \label{eq:Y123_Decomposition1}
\end{equation}
where we have defined
\begin{equation}
    Y_{123}^{(0)} = \int \mathrm{d}^4 x_4\, I_{14} I_{24} I_{34}\,,
    \label{eq:Y123_4d_Definition}
\end{equation}
and
\begin{equation}
    Y_{12,3}^{(0)} = \int \mathrm{d}^4 x_4\, I_{14} I_{24} I_{34} \log \left( x_{34}^2 \right)\,.
    \label{eq:Yt123_Definition}
\end{equation}
Note that $I_{ij}$ corresponds to the $4d$ propagators defined in \eqref{eq:PropagatorFunction_4D}.\footnote{Here $I_{ij}=1/(4\pi^2x_{ij}^2)$ is evaluated on $d$-dimensional coordinates, while its propagator power is kept equal to one.}
Before giving the results for these integrals, let us expand the first term in \eqref{eq:Y123_Decomposition1}, where the integration measure is still $d$-dimensional.
This was done in \cite{Usyukina:1994iw} (see in particular equation (27)), and we find
\begin{equation}
    Y_{123}
    =
    Y_{123}^{(0)}
    +
    \frac{\veps}{2}
    \biggl[
    \left( 2 \kappa_E
    - \log (x_{13}^2)
    \right)
    Y_{123}^{(0)}
    +
    Y_{123}^{(1)}
    +
    Y_{12,3}^{(0)} + Y_{23,1}^{(0)} + Y_{31,2}^{(0)}
    \biggr]
    + \mathrm{O} (\veps^2)\,.
    \label{eq:Y123_Decomposition2}
\end{equation}
For the three-point integrals, we introduce the dimensionless ratios
\begin{equation}
    u = \frac{x_{12}^2}{x_{13}^2}\,,
    \qquad
    v = \frac{x_{23}^2}{x_{13}^2}\,.
    \label{eq:ThreePointRatios_Definition}
\end{equation}
Following the notation of \cite{Usyukina:1994iw}, we can express $Y_{123}^{(0)}$ and $Y_{123}^{(1)}$ as
\begin{align}
    Y_{123}^{(0)} &= \frac{I_{13}}{16 \pi^2} \Phi^{(1)} (u,v)\,, 
    \label{eq:Y123_4d_Result} \\
    Y_{123}^{(1)} &= \frac{I_{13}}{16 \pi^2} \Psi^{(1)} (u,v)\,,
    \label{eq:Yt123_Result}
\end{align}
with
\begin{align}
    \lambda \Phi^{(1)} (u,v) &=
    2 \Li_2 (- \rho u)
    +
    2 \Li_2 (- \rho v)
    +
    \log \left( \frac{v}{u} \right) \log \left( \frac{1 + \rho v}{1 + \rho u} \right) + \log (\rho u) \log (\rho v)
    +
    \frac{\pi^2}{3}\,, 
    \label{eq:Phi1_Result} \\
    \lambda \Psi^{(1)} (u,v) &=
    - 4 \Li_3 \biggl( - \frac{\rho u (1+ \rho v)}{1 - \rho^2 u v} \biggr)
    - 4 \Li_3 \biggl( - \frac{\rho v (1+ \rho u)}{1 - \rho^2 u v} \biggr)
    + 4 \Li_3 \biggl( - \frac{\rho^2 u v}{1 - \rho^2 u v} \biggr) \notag \\
    &\phantom{=\ }
    - 2 \Li_3 \biggl( \frac{\rho u (1+ \rho v)}{1 + \rho u} \biggr)
    - 2 \Li_3 \biggl( \frac{\rho v (1+ \rho u)}{1 + \rho v} \biggr)
    + 2 \Li_3 ( \rho^2 u v )
    + 2 \zeta_3 \notag \\
    &\phantom{=\ }
    + 2 \log (v) \Li_2 \biggl( \frac{\rho u (1 + \rho v)}{1 + \rho u} \biggr)
    + 2 \log (u) \Li_2 \biggl( \frac{\rho v (1 + \rho u)}{1 + \rho v} \biggr)
    + \frac{2}{3} \log^3 (1 - \rho^2 u v) \notag \\
    &\phantom{=\ }
    - \frac{2}{3} \log^3 (1 + \rho u)
    - \frac{2}{3} \log^3 (1 + \rho v)
    - 2 \log (\rho) \log^2 \left( 1 - \rho^2 u v \right) \notag \\
    &\phantom{=\ }
    + 2 \log (1 - \rho^2 u v) \biggl[ \log (\rho u) \log (\rho v) + \log \left( \frac{v}{u} \right) \log \left( \frac{1 + \rho v}{1 + \rho u} \right) + 2 \log (1+ \rho u) \log (1+ \rho v) + \frac{\pi^2}{3} \biggr] \notag \\
    &\phantom{=\ }
    - \frac{1}{2} \log (\rho^2 u v) \biggl[ \log (\rho u) \log (\rho v) + \log \left( \frac{v}{u} \right) \log \left( \frac{1 + \rho v}{1 + \rho u} \right) - \log^2 \left( \frac{1 + \rho v}{1 + \rho u} \right) + \frac{2 \pi^2}{3} \biggr]\,,
    \label{eq:Psi1_Result}
\end{align}
and
\begin{align}
    \rho &= \frac{2}{1 - u - v + \lambda}\,, 
    \label{eq:rho_Definition} \\
    \lambda &= \sqrt{(1 - u - v)^2 - 4 u v}\,.
    \label{eq:lambda_Definition}
\end{align}
The polylogarithmic expressions \eqref{eq:Phi1_Result}, \eqref{eq:Psi1_Result} and \eqref{eq:Phi2_Result} are understood with principal branches for $u>0$, $v>0$ and $\sqrt{u}+\sqrt{v}<1$, and elsewhere by analytic continuation of each complete expression to the sheet fixed by its defining Euclidean integral.
For noncollinear Euclidean configurations, $u>0$, $v>0$ and $4uv-(1-u-v)^2>0$, we take $\lambda=i\sqrt{4uv-(1-u-v)^2}$.
For $\Psi^{(1)}$, the above choice of $\lambda$ does not in general suffice to fix the correct branches of the logarithms and polylogarithms outside the region $u>0$, $v>0$ and $\sqrt{u}+\sqrt{v}<1$.
The permutation symmetry of the triangle integral implies the following identities:
\begin{align}
    \frac{1}{v}\Phi^{(1)}\left(\frac{u}{v},\frac{1}{v}\right)
    &=\Phi^{(1)}(u,v)\,,
    \\
    \frac{1}{v}\Psi^{(1)}\left(\frac{u}{v},\frac{1}{v}\right)
    &=\Psi^{(1)}(u,v)+\log(v)\Phi^{(1)}(u,v)\,.
\end{align}
Note that $Y_{123}^{(0)}$ satisfies the following \textit{fermionic star-triangle} identity \cite{Mitra:2008yr}:
\begin{equation}
    \spd_1 \spd_3 Y_{123}^{(0)}
    =
    - 4 \pi^2 \slashed{x}_{12} \slashed{x}_{23}\, I_{12} I_{23} I_{31}\,.
    \label{eq:FermionicStarTriangle}
\end{equation}
This identity holds at $d=4$; replacing $Y_{123}^{(0)}$ by $Y_{123}$ introduces corrections of order $\mathrm{O}(\veps)$.

The last integrals that we need in \eqref{eq:Y123_Decomposition2} are the logarithmic three-point integrals labelled as $Y_{12,3}$.
Note that, at $d=4$, they satisfy the following differential equation:
\begin{equation}
    \pd_1^2 Y_{12,3}^{(0)} = - I_{12} I_{13} \log \left( x_{13}^2 \right)\,.
    \label{eq:YLog123_KleinGordon}
\end{equation}
It was shown in \cite{Usyukina:1992jd} that these integrals can be expressed in terms of $\Phi^{(1)} (u,v)$.
We give here the results for each of the integrals of interest:
\begin{align}
    Y_{13,2}^{(0)}
    &=
    \frac{1}{2}
    \bigl[ \log \left( x_{12}^2 \right) + \log \left( x_{23}^2 \right) \bigr]
    Y_{123}^{(0)}\,,
    \label{eq:YLog132_Result} \\
    Y_{12,3}^{(0)}
    &=
    \frac{1}{2}
    \bigl[ \log \left( x_{13}^2 \right) + \log \left( x_{23}^2 \right) \bigr]
    Y_{123}^{(0)}\,,
    \label{eq:YLog123_Result} \\
    Y_{23,1}^{(0)}
    &=
    \frac{1}{2}
    \bigl[ \log \left( x_{12}^2 \right) + \log  \left(x_{13}^2 \right) \bigr]
    Y_{123}^{(0)}\,.
    \label{eq:YLog231_Result}
\end{align}

The pinching limit of two points of $Y_{123}$ can be expressed elegantly in arbitrary $d$:
\begin{equation}
    Y_{112}
    =
    Y_{122}
    =
    \frac{\Gamma(2-d/2) \Gamma^2(d/2-1) \Gamma(d-3)}{64 \pi^d \Gamma(d-2) \Gamma(3-d/2) (x_{12}^2)^{d-3}}\,,
    \label{eq:Y112_Result}
\end{equation}
which is $\log$-divergent at $d=4$:
\begin{equation}
    Y_{112}
    =
    \frac{I_{12}}{8 \pi^2 \veps}
    +
    \frac{I_{12}}{8 \pi^2}
    \left[ 1 + \kappa_E + \log \left( x_{12}^2 \right) \right]
    +
    \mathrm{O} (\veps)\,,
    \label{eq:Y112_4d_Result}
\end{equation}
where we have defined
\begin{equation}
    \kappa_E = \gamma_E + \log (\pi)\,.
    \label{eq:EulerKappa_Definition}
\end{equation}

In the limit $x_4\to\infty$ used in \eqref{eq:ConformalFrame}, we encounter two-point integrals that can be eliminated using
\begin{equation}
    \spd_1\spd_2
    \int d^d x_3\,\Delta_{13}\Delta_{23}
    =
    \mathds{1}_4\Delta_{12}\,.
    \label{eq:SlashedDerivative_IntegralIdentity}
\end{equation}
The undifferentiated convolution is understood in dimensional regularization, by analytic continuation from $\operatorname{Re}(d)>4$.

\paragraph{Four-point one-loop integral.}
We also introduce the one-loop four-point integral
\begin{equation}
    X_{1234}
    =
    \int \mathrm{d}^d x_5\,
    \Delta_{15}\Delta_{25}\Delta_{35}\Delta_{45}\,.
    \label{eq:X1234_Definition}
\end{equation}
At $d=4$, this integral is conformal and evaluates to
\begin{equation}
    X_{1234}^{(0)}
    =
    \frac{I_{13}I_{24}}{16\pi^2}\,
    \Phi^{(1)}(u,v)\,,
    \label{eq:X1234_Result}
\end{equation}
where, in this four-point expression,
\begin{equation}
    u = \frac{x_{12}^2x_{34}^2}{x_{13}^2x_{24}^2}\,,
    \qquad
    v = \frac{x_{14}^2x_{23}^2}{x_{13}^2x_{24}^2}\,.
    \label{eq:FourPointRatios_Definition}
\end{equation}
The three-point integral is recovered through
\begin{equation}
    Y_{123}
    =
    \lim_{x_4\to\infty}
    \Delta_{34}^{-1}X_{1234}\,.
    \label{eq:Y123_LimitOfX}
\end{equation}

\paragraph{Scalar two-loop integrals.}
We also encounter a few two-loop integrals that cannot be reduced to the one-loop integral $Y_{123}$.
The integrals discussed below are special cases of
\begin{equation}
    H_{ab,cd}
    =
    \int \mathrm{d}^d x_5 \int \mathrm{d}^d x_6\,
    \Delta_{a5} \Delta_{b5} \Delta_{56} \Delta_{c6} \Delta_{d6}\,.
    \label{eq:HGeneral_Definition}
\end{equation}
They obey the permutation identities
\begin{equation}
    H_{ab,cd}
    =
    H_{ba,cd}
    =
    H_{ab,dc}
    =
    H_{cd,ab}\,.
    \label{eq:HGeneral_Symmetries}
\end{equation}
Special cases such as $H_{12,23}$ can be related to the famous \textit{kite} integral
\begin{equation}
    K_{13,24} =\, \KiteIntegral\, = \Delta_{24}^{-1} \int \mathrm{d}^d x_5 \int \mathrm{d}^d x_6\, \Delta_{15} \Delta_{25} \Delta_{45} \Delta_{26} \Delta_{36} \Delta_{46} \Delta_{56}\,,
    \label{eq:K1324_Definition}
\end{equation}
through the limit
\begin{equation}
    H_{12,23} =
    \lim\limits_{x_4 \to \infty}
    \Delta_{34}^{-1} K_{13,24}\,.
    \label{eq:H1213_LimitOfK}
\end{equation}
At $d=4$, the kite integral is conformal and has been evaluated in \cite{Usyukina:1992jd,Usyukina:1992wz,Usyukina:1993ch}.
Using the four-point cross-ratios \eqref{eq:FourPointRatios_Definition}, it can be expressed as
\begin{equation}
    K_{13,24}^{(0)}
    =
    \frac{I_{13} I_{24}}{256 \pi^4} \Phi^{(2)} (u,v)\,,
    \label{eq:K1324_Result}
\end{equation}
with
\begin{align}
    \lambda \Phi^{(2)} (u,v)
    &=
    6 ( \text{Li}_4 (- \rho u) + \text{Li}_4 (- \rho v) )
    +
    3 \log \left( \frac{v}{u} \right) ( \text{Li}_3 (- \rho u) - \text{Li}_3 (- \rho v) ) \notag \\
    &\phantom{=\ }
    +
    \frac{1}{2} \log^2 \left( \frac{v}{u} \right) ( \text{Li}_2 (- \rho u) + \text{Li}_2 (- \rho v) )
    +
    \frac{1}{4} \log^2 (\rho u) \log^2 (\rho v) \notag \\
    &\phantom{=\ }
    +
    \frac{\pi^2}{2} \log (\rho u) \log (\rho v)
    +
    \frac{\pi^2}{12} \log^2 \left( \frac{v}{u} \right)
    +
    \frac{7 \pi^4}{60}\,.
    \label{eq:Phi2_Result}
\end{align}
Combining \eqref{eq:H1213_LimitOfK} and \eqref{eq:K1324_Result}, we obtain
\begin{equation}
    H_{12,23}^{(0)} = \frac{I_{13}}{256 \pi^4} \Phi^{(2)} (u,v)\,,
    \label{eq:H1213_Result}
\end{equation}
as well as
\begin{equation}
    H_{12,13}^{(0)} =\,
    \HOneTwoOneThree\,
    = \frac{I_{23}}{256 \pi^4} \Phi^{(2)} (v^{-1} u, v^{-1})\,.
    \label{eq:H1223_Result}
\end{equation}
The last orientation is obtained by permuting the external points:
\begin{equation}
    H_{13,23}^{(0)}
    =
    \frac{I_{12}}{256\pi^4}\,
    \Phi^{(2)}(u^{-1},u^{-1}v)\,.
    \label{eq:H1323_Result}
\end{equation}
The integral where two points are coincident can be reduced to massless three-point integrals:
\begin{equation}
    H_{12,33}
    =\,
    \HOneTwoThreeThree\,
    =
    \frac{\Gamma(2-d/2) \Gamma^2(d/2-1) \Gamma(d-3)}{16 \pi^{d-2} \Gamma(d-2) \Gamma(3-d/2)}
    \int d^d x_4\, \frac{\Delta_{14} \Delta_{24}}{4 \pi^2 (x_{34}^2)^{d-3}}\,.
    \label{eq:H1233_Result}
\end{equation}
This integral is logarithmically divergent near four dimensions.
Keeping its finite part, we obtain
\begin{equation}
    H_{12,33}
    =
    \frac{Y_{123}}{8\pi^2\veps}
    +
    \frac{1}{16\pi^2}
    \bigl[
    (2+\kappa_E)Y_{123}^{(0)}
    +
    Y_{12,3}^{(0)}
    \bigr]
    +
    \mathrm{O} (\veps)\,.
    \label{eq:H1233_Expansion}
\end{equation}
Here $Y_{123}$ in the first term denotes the full $d$-dimensional integral and must be expanded through $\Om(\veps)$.
\section{Other correlators}
\label{app:OtherCorrelators}

In this appendix, we calculate other correlators of interest for the purposes of this paper.

\subsection{Two-point functions}
\label{subsec:TwoPointFunctions}

We first consider two-point functions for completeness.
In order to obtain renormalization constants, scaling dimensions and normalization constants, we calculate the correlators involving two elementary scalars, two elementary fermions, and two squared scalars.

\subsubsection{$\vev{\Phi \Phi}$}
\label{subsubsec:PhiPhi}

We calculate here the two-point function $\vev{\Phi \Phi}$ and extract the associated constants.

\paragraph{Diagrams.}
In terms of diagrams, the two-loop expansion is given by
\begin{equation}
    \vev{\Phi(x_1) \Phi(x_2)}
    =
    \frac{Z_\phi^{-1}}{n_\phi}
    \left(
        \scalebox{.65}{\ScalarTreeLevel}
        +\scalebox{.65}{\ScalarSelfEnergy}
        +\scalebox{.65}{\ScalarDoubleSelfEnergyOne}
        +2\,\scalebox{.65}{\ScalarDoubleSelfEnergyTwo}
        +\scalebox{.65}{\ScalarSunsetOne}
        +\scalebox{.65}{\ScalarSunsetTwo}
        +\ldots
    \right).
\end{equation}
Using the integrals defined in Appendix \ref{app:IntegralsAndIdentities}, we find that the individual contributions are:
\begin{align}
    \ScalarTreeLevel\
    &=
    \Delta_{12}\,, \\
    \ScalarSelfEnergy\
    &=
    -2N_f g_0^2Y_{112}\,, \label{eq:PhiPhi_SelfEnergy} \\
    \ScalarDoubleSelfEnergyOne\
    &=
    4N_f^2 g_0^4H_{11,22}\,, \\
    \ScalarDoubleSelfEnergyTwo\
    &=
    \frac{2(d-2)N_f g_0^4}{3d-8}H_{12,11}\,, \\
    \ScalarSunsetOne\
    &=
    \frac{(d-4)\lambda_0^2}{6(3d-8)}H_{12,11}\,, \\
    \ScalarSunsetTwo\
    &=
    2N_f g_0^4
    \left[
        H_{11,22}
        -\frac{2(d-4)}{3d-8}H_{12,11}
    \right]\,.
\end{align}
The prefactors include the symmetry and flavor factors; their $d$-dependence arises from the integral reductions.

\paragraph{Renormalization and anomalous dimension.}
Using the minimal subtraction scheme gives
\begin{equation}
    Z_\phi
    =1-\frac{N_f g^2}{4\pi^2\veps}
    +\frac{1}{\veps}
    \left(
        \frac{5N_f g^4}{256\pi^4}
        -\frac{\lambda^2}{3072\pi^4}
    \right)
    -\frac{3N_f g^4}{64\pi^4\veps^2}
    +\ldots\,,
    \label{eq:PhiPhi_Zphi}
\end{equation}
and hence the anomalous dimension of $\phi$ is
\begin{equation}
    \gamma_\phi
    =
    \frac{N_f g^2}{8\pi^2}
    +\frac{\lambda^2}{3072\pi^4}
    -\frac{5N_f g^4}{256\pi^4}
    +\ldots\,.
    \label{eq:PhiPhi_Gamma}
\end{equation}

\paragraph{WFY fixed point and normalization constant.}
At the Wilson--Fisher--Yukawa fixed point \eqref{eq:WFY_gstar}--\eqref{eq:WFY_lambdastar}, the scaling dimension is
\begin{equation}
    \Delta_\phi
    =
    1-\frac{\veps}{2}
    +\frac{N_f g_\star^2}{8\pi^2}
    +\frac{\lambda_\star^2}{3072\pi^4}
    -\frac{5N_f g_\star^4}{256\pi^4}
    +\mathrm{O}(\veps^3)\,.
    \label{eq:PhiPhi_Dimension}
\end{equation}
Setting $\mu=1$, the normalization constant is given by
\begin{align}
    n_\phi
    &=
    \frac{1}{4\pi^2}\biggl\{
        1+\frac{3\kappa_E-4N_f}{2(3+2N_f)}\veps
        +\veps^2\biggl[
        \frac{9\kappa_E^2}{8(3+2N_f)^2}
        +\frac{\pi^2}{16(3+2N_f)}
    \notag\\
    &\phantom{=\ }
        -\frac{
            \kappa_E\left[9+591N_f+640N_f^2+(3+22N_f)Q_f\right]
        }{72(3+2N_f)^3}
    \notag\\
    &\phantom{=\ }
        -\frac{
            351+3024N_f+7920N_f^2+40N_f^3
            +(117+528N_f-20N_f^2)Q_f
        }{864(3+2N_f)^3}
    \biggr]\biggr\}+\mathrm{O}(\veps^3)\,.
    \label{eq:PhiPhi_Normalization}
\end{align}

\subsubsection{$\vev{\psib \psi}$}
\label{subsubsec:psibpsi}

\paragraph{Diagrams.}
To first order in $\veps$, the correlator is
\begin{equation}
    \vev{\bar\Psi^a(x_1)\Psi^b(x_2)}
    =
    \frac{Z_\psi^{-1}}{n_\psi}
    \left(
        \scalebox{.65}{\FermionTreeLevel}
        +\scalebox{.65}{\FermionSelfEnergy}
        +\ldots
    \right).
\end{equation}
The individual contributions are
\begin{equation}
    \FermionTreeLevel\
    =
    - \delta^{ab}(\bar s_1\spd_1s_2)\Delta_{12}\,,
\end{equation}
\begin{equation}
    \FermionSelfEnergy\
    =
    \frac{g_0^2}{2}
    \delta^{ab}(\bar s_1\spd_1s_2)Y_{112}\,.
\end{equation}
The derivative acts on the full pinched integral.

\paragraph{Renormalization and anomalous dimension.}
In the minimal-subtraction scheme, we obtain
\begin{equation}
    Z_\psi
    =
    1-\frac{g^2}{16\pi^2\veps}
    +\mathrm{O}(g^4)\,,
    \label{eq:PsibPsi_Zpsi}
\end{equation}
which gives the anomalous dimension
\begin{equation}
    \gamma_\psi
    =
    \frac{g^2}{32\pi^2}
    +\mathrm{O}(g^4)\,.
    \label{eq:PsibPsi_Gamma}
\end{equation}
The next correction was determined in \cite{Fei:2016sgs} and reads
\begin{equation}
    \gamma_\psi
    =
    \frac{g^2}{32\pi^2}
    -\frac{(12N_f+1)g^4}{2048\pi^4}
    +\ldots\,.
    \label{eq:PsibPsi_GammaTwoLoop}
\end{equation}
We use this result to determine the external fermion dimension entering the $u$-channel conformal-block expansion through $\mathrm{O}(\veps^2)$.

\paragraph{WFY fixed point and normalization constant.}
At the WFY fixed point, the scaling dimension is
\begin{equation}
    \Delta_\psi
    =
    \frac{d-1}{2}
    +\frac{\veps}{4(3+2N_f)}
    +\frac{
        180+33Q_f+N_f(3-328N_f+2Q_f)
    }{432(3+2N_f)^3}\,\veps^2
    +\mathrm{O}(\veps^3)\,.
    \label{eq:PsibPsi_Dimension}
\end{equation}
The normalization constant of the fermion operator is then
\begin{equation}
    n_\psi
    =
    \frac{1}{2\pi^2}
    \left[
        1+\veps
        \frac{(4N_f+5)\kappa_E-(4N_f+7)}{4(3+2N_f)}
    \right]
    +\mathrm{O}(\veps^2)\,.
    \label{eq:PsibPsi_Normalization}
\end{equation}

\subsubsection{$\vev{\phi^2 \phi^2}$}
\label{subsubsec:phi2phi2}

We now consider the two-point function of the operator $\Phi^2$.
The unit-normalized composite operator is defined by
\begin{equation}
    \Phi^2(x)
    =
    \frac{Z_{\phi^2}^{-1}}{\sqrt{n_{\phi^2}}}\,\phi^2(x)\,.
    \label{eq:PhiSquared_Definition}
\end{equation}
Here $\phi$ is the bare field.
The operator $\Phi^2$ is nevertheless normalized independently of $\Phi$.

\paragraph{Diagrams.}
The correlator is given up to $\mathrm{O}(\veps^2)$ by the following diagrams:
\begin{align}
    \vev{\Phi^2(x_1)\Phi^2(x_2)}
    &=
    \frac{Z_{\phi^2}^{-2}}{n_{\phi^2}}
    \Biggl(
        \scalebox{.65}{\PhiSqPhiSqTreeLevel}
        +\scalebox{.65}{\PhiSqPhiSqTwoCircles}
        +2\,\scalebox{.65}{\PhiSqPhiSqSEOne}
        +\scalebox{.65}{\PhiSqPhiSqSEOneOne}
    \notag\\
    &\phantom{=\ }
        +2\,\scalebox{.65}{\PhiSqPhiSqSETwo}
        +2\,\scalebox{.65}{\PhiSqPhiSqTwoCirclesWithSEOne}
        +2\,\scalebox{.65}{\PhiSqPhiSqTwoCirclesWithSETwo}
    \notag\\
    &\phantom{=\ }
        +\scalebox{.65}{\PhiSqPhiSqThreeCircles}
        +\scalebox{.65}{\PhiSqPhiSqEye}
        +\sum_{\text{six cyclic orderings}}
            \scalebox{.65}{\PhiSqPhiSqFermionLoop}
        +\ldots
    \Biggr)\,.
    \label{eq:phi2phi2_Diagrams}
\end{align}
Here, the circle with ``2'' denotes the second-order scalar-propagator contributions evaluated in Section \ref{subsubsec:PhiPhi}.
The explicit factors of two count the equivalent placements of each self-energy insertion on the two parallel scalar propagators.

The tree-level diagram is given by
\begin{equation}
    \PhiSqPhiSqTreeLevel\
    =
    2\Delta_{12}^2\,.
    \label{eq:phi2phi2_TreeDiagram}
\end{equation}
At $\mathrm{O}(\lambda)$, there is only one diagram contributing, which evaluates to
\begin{equation}
    \PhiSqPhiSqTwoCircles\
    =
    -\lambda_0 X_{1122}\,.
    \label{eq:phi2phi2_QuarticDiagram}
\end{equation}
At the same order in $\veps$, the scalar self-energy \eqref{eq:PhiPhi_SelfEnergy} gives
\begin{equation}
    \PhiSqPhiSqSEOne\
    =
    -4g_0^2N_f\Delta_{12}Y_{112}\,.
    \label{eq:phi2phi2_OneLoopSelfEnergy}
\end{equation}
At the next order in $\veps$, we have the factorized self-energy contribution,
\begin{equation}
    \PhiSqPhiSqSEOneOne\
    =
    8g_0^4N_f^2Y_{112}^2\,,
    \label{eq:phi2phi2_FactorizedSelfEnergy}
\end{equation}
as well as a second-order self-energy insertion:
\begin{align}
    \PhiSqPhiSqSETwo\
    &=
    4g_0^4N_f\Delta_{12}
    \left[
        (2N_f+1)H_{11,22}
        +\frac{4}{3d-8}H_{12,11}
    \right]
    \notag\\
    &\phantom{=\ }
    +\frac{(d-4)\lambda_0^2}{3(3d-8)}
        \Delta_{12}H_{12,11}\,.
    \label{eq:phi2phi2_SecondOrderSelfEnergy}
\end{align}
The diagram \eqref{eq:phi2phi2_QuarticDiagram} can also receive self-energy decorations, yielding
\begin{align}
    \PhiSqPhiSqTwoCirclesWithSEOne\
    &\sim
    3\lambda_0g_0^2N_f
    \left(
        1-\frac{\veps}{2}-\frac{3\veps^2}{4}
    \right)
    Y_{112}^2\,,
    \label{eq:phi2phi2_QuarticSelfEnergyOne}\\
    \PhiSqPhiSqTwoCirclesWithSETwo\
    &\sim
    3\lambda_0g_0^2N_f
    \left(
        1-\frac{\veps}{2}-\frac{3\veps^2}{4}
    \right)
    Y_{112}^2\,.
    \label{eq:phi2phi2_QuarticSelfEnergyTwo}
\end{align}
Here, the wavy equality $\sim$ denotes equality up to the order of interest in $\veps$.
We then have two diagrams with two quartic vertices:
\begin{align}
    \PhiSqPhiSqThreeCircles\
    &\sim
    \frac{3\lambda_0^2}{2}
    \left(
        1-\veps-\veps^2
    \right)
    Y_{112}^2\,,
    \label{eq:phi2phi2_ThreeCircles}\\
    \PhiSqPhiSqEye\
    &\sim
    \lambda_0^2
    \left(
        1-\frac{\veps}{2}-\frac{5\veps^2}{4}
    \right)
    Y_{112}^2\,.
    \label{eq:phi2phi2_Eye}
\end{align}
The fermion-loop contribution includes four adjacent and two alternating cyclic orderings:
\begin{equation}
    \sum_{\text{six cyclic orderings}}
    \PhiSqPhiSqFermionLoop\
    \sim
    g_0^4N_f
    \left[
        -24+20\veps
        +\bigl(30+6\zeta_3\bigr)\veps^2
    \right]
    Y_{112}^2\,.
    \label{eq:phi2phi2_FermionLoop}
\end{equation}

\paragraph{Renormalization and anomalous dimension.}
From the diagrams above, we obtain the renormalization constant
\begin{align}
    Z_{\phi^2}
    &=1
    +
    \frac{1}{\veps}
    \left(
        -\frac{\lambda}{16\pi^2}
        -\frac{g^2N_f}{4\pi^2}
        +\frac{g^4N_f}{256\pi^4}
        +\frac{g^2\lambda N_f}{128\pi^4}
        +\frac{5\lambda^2}{3072\pi^4}
    \right)
    +\frac{1}{\veps^2}
    \left(
        \frac{3g^4N_f}{64\pi^4}
        -\frac{\lambda^2}{256\pi^4}
    \right)
    +\ldots\,.
    \label{eq:phi2phi2_Z}
\end{align}
The anomalous dimension is therefore
\begin{align}
    \gamma_{\phi^2}
    &=
    \frac{\lambda}{16\pi^2}
    +\frac{g^2N_f}{4\pi^2}
    -\frac{5\lambda^2}{1536\pi^4}
    -\frac{g^2\lambda N_f}{64\pi^4}
    -\frac{g^4N_f}{128\pi^4}
    +\ldots\,.
    \label{eq:phi2phi2_Gamma}
\end{align}
Note that $\gamma_{\phi^2}$ includes the contribution $2\gamma_\phi$.

\paragraph{WFY fixed point and normalization constant.}
At the WFY fixed point, the scaling dimension is
\begin{align}
    \Delta_{\phi^2}
    &=2-\veps
    +\frac{\lambda_\star}{16\pi^2}
    +\frac{N_f g_\star^2}{4\pi^2}
    -\frac{5\lambda_\star^2}{1536\pi^4}
    -\frac{N_f g_\star^2\lambda_\star}{64\pi^4}
    -\frac{N_f g_\star^4}{128\pi^4}
    +\mathrm{O}(\veps^3)\,.
    \label{eq:phi2phi2_Dimension}
\end{align}
Setting $\mu=1$, the normalization constant is
\begin{align}
    n_{\phi^2}
    &=\frac{1}{8\pi^4}\biggl\{
        1+\frac{\veps}{6(3+2N_f)}
        \left[(15+2N_f-Q_f)\kappa_E-3-22N_f-Q_f\right]
    \notag\\
    &\quad+\veps^2\biggl[
        \frac{(15+2N_f-Q_f)^2\kappa_E^2}{72(3+2N_f)^2}
        +\frac{(15+2N_f-Q_f)\pi^2}{144(3+2N_f)}
        +\frac{3N_f\zeta_3}{(3+2N_f)^2}
    \notag\\
    &\qquad
        +\frac{\kappa_E}{108(3+2N_f)^3Q_f}
        \Bigl[
            576N_f^4+21536N_f^3+15570N_f^2-5697N_f-1485
    \notag\\
    &\qquad\qquad
            -(288N_f^3+2020N_f^2+2562N_f+495)Q_f
        \Bigr]
    \notag\\
    &\qquad
        +\frac{1}{432(3+2N_f)^3Q_f}
        \Bigl[
            3152N_f^4+115664N_f^3+116712N_f^2+41256N_f-1809
    \notag\\
    &\qquad\qquad
            +(1880N_f^3+464N_f^2+1164N_f-603)Q_f
        \Bigr]
    \biggr]\biggr\}+\mathrm{O}(\veps^3)\,.
    \label{eq:phi2phi2_Normalization}
\end{align}

\subsection{Three-point functions}
\label{subsec:ThreePointFunctions}

We calculate here three-point functions useful for comparisons with the OPE coefficients derived in the main text.

\subsubsection{$\vev{\psib \psi \phi}$}
\label{subsubsec:psibpsiphi}

We consider here the three-point function involving two fermions and one scalar.

\paragraph{Diagrams.}
The one-loop expansion is
\begin{equation}
    \vev{\bar\Psi^a(x_1)\Psi^b(x_2)\Phi(x_3)}
    =
    \frac{Z_\psi^{-1}Z_\phi^{-1/2}}{n_\psi\sqrt{n_\phi}}
    \left(
        \scalebox{.65}{\YukawaVertexTreeLevel}
        +\scalebox{.65}{\YukawaVertexSEOne}
        +\scalebox{.65}{\YukawaVertexSETwo}
        +\scalebox{.65}{\YukawaVertexSEThree}
        +\scalebox{.65}{\YukawaVertexCorrection}
        +\ldots
    \right).
\end{equation}
The diagrams use bare couplings and bare self-energy insertions.
Their leading terms as $x_3\to\infty$ are
\begin{align}
    \YukawaVertexTreeLevel\
    &\sim
    - g_0\delta^{ab}(\bar s_1s_2)\Delta_{12}\Delta_{13}\,,
    \\
    \YukawaVertexSEOne\
    &\sim
    2 g_0^3 N_f \delta^{ab}(\bar s_1s_2)\Delta_{12}Y_{133}\,,
    \\
    \YukawaVertexSETwo\
    &\sim
    \frac{g_0^3}{2}\delta^{ab}(\bar s_1s_2)\Delta_{13}Y_{112}\,,
    \\
    \YukawaVertexSEThree\
    &\sim
    \frac{g_0^3}{2}\delta^{ab}(\bar s_1s_2)\Delta_{13}Y_{112}\,,
    \\
    \YukawaVertexCorrection\
    &\sim
    g_0^3 \delta^{ab}(\bar s_1s_2)\Delta_{13}Y_{112}\,.
\end{align}
The integrals retain their full $d$-dependence until pole subtraction, and the limit is taken after renormalization.
Conformal covariance then determines the fixed-point correlator at general positions.

\paragraph{Vertex renormalization.}
The Yukawa coupling renormalization constant defined in \eqref{eq:BareCouplings} reads
\begin{equation}
    Z_g
    =
    1+\frac{(3+2N_f)g^2}{16\pi^2\veps}
    +\mathrm{O}(g^4)\,.
    \label{eq:PsibPsiPhi_Zg}
\end{equation}

\paragraph{WFY fixed point and OPE coefficient.}
Conformal covariance fixes the normalized correlator to
\begin{equation}
    \vev{\bar\Psi^a(x_1)\Psi^b(x_2)\Phi(x_3)}
    =
    \delta^{ab} \lambda_{\bar\Psi\Psi\Phi}
    \frac{
        \bar s_1\slashed{x}_{23}\slashed{x}_{31}s_2
    }{
        (x_{12}^2)^{\Delta_\psi-\Delta_\phi/2}
        (x_{13}^2x_{23}^2)^{(\Delta_\phi+1)/2}
    }\,,
    \label{eq:PsibPsiPhi_Correlator}
\end{equation}
where, with the two-point normalization conventions above,
\begin{equation}
    \lambda_{\bar\Psi\Psi\Phi}
    =
    \frac{\sqrt{\veps}}{\sqrt{2(3+2N_f)}}
    \left[
        1+\veps\,
        \frac{
            117+816N_f-8N_f^2
            +(66+4N_f) Q_f
        }{
            432(3+2N_f)^2
        }
    \right]
    +\mathrm{O}(\veps^{5/2})\,.
    \label{eq:PsibPsiPhi_OPE}
\end{equation}

\subsubsection{$\vev{\phi\phi\phi^2}$}
\label{subsubsec:phiphiphi2}

\paragraph{Diagrams.}
The correlator through second order is given by
\begin{align}
    \vev{\Phi(x_1)\Phi(x_2)\Phi^2(x_3)}
    =
    \frac{Z_\phi^{-1}Z_{\phi^2}^{-1}}
         {n_\phi\sqrt{n_{\phi^2}}}
    \Biggl(&
        \scalebox{.65}{\PhiPhiPhiSqTreeLevel}
        +2 \scalebox{.65}{\PhiPhiPhiSqSEOne}
        +\scalebox{.65}{\PhiPhiPhiSqX}
        +\scalebox{.65}{\PhiPhiPhiSqSEOneOne}
        +2 \scalebox{.65}{\PhiPhiPhiSqSETwo}
    \notag\\
    &+\scalebox{.65}{\PhiPhiPhiSqFermionLoop}
        +\scalebox{.65}{\PhiPhiPhiSqFermionLoopAlternating}
        +2 \scalebox{.65}{\PhiPhiPhiSqXSEOne}
        +2 \scalebox{.65}{\PhiPhiPhiSqXSETwo}
    \notag\\
    &+\scalebox{.65}{\PhiPhiPhiSqHOne}
        +\scalebox{.65}{\PhiPhiPhiSqHTwo}
        +\ldots
    \Biggr)\,.
    \label{eq:phiphiphi2_Diagrams}
\end{align}
We use the frame $(x_1,x_2,x_3)=(0,1,x_3)$, with $x_3>1$.
The following expressions are the coefficient-wise $\veps$ expansions
of the leading large-$x_3$ terms; the renormalized sum is formed before
taking $x_3\to\infty$:
\begin{equation}
    \PhiPhiPhiSqTreeLevel
    =
    2\Delta_{13}\Delta_{23}\,,
\end{equation}
\begin{equation}
    \PhiPhiPhiSqSEOne
    = -4 N_f g_0^2\Delta_{13}\Delta_{23}
    \frac{Y_{112}}{\Delta_{12}}
    \left[
        1+\veps\log(x_3)
        +\frac{\veps^2}{2}\log^2(x_3)
    \right]\,,
\end{equation}
\begin{equation}
    \PhiPhiPhiSqX
    = -\lambda_0\Delta_{13}\Delta_{23}
    \frac{Y_{112}}{\Delta_{12}}
    \left[
        1+2\veps\log(x_3)
        +\veps^2\left(
            \log^2(x_3)-\log(x_3)-1
        \right)
    \right]\,,
\end{equation}
\begin{equation}
    \PhiPhiPhiSqSEOneOne
    = 8N_f^2 g_0^4\Delta_{13}\Delta_{23}
    \left(\frac{Y_{112}}{\Delta_{12}}\right)^2
    \left[
        1+2\veps\log(x_3)
        +2\veps^2\log^2(x_3)
    \right]\,,
\end{equation}
\begin{align}
    \PhiPhiPhiSqSETwo
    &= \frac{1}{2} \Delta_{13}\Delta_{23}
    \left(\frac{Y_{112}}{\Delta_{12}}\right)^2\notag\\
    &\quad\times\biggl\{
        N_f g_0^4\bigl[
            16N_f+12
            +\veps\bigl(5+(32N_f+24)\log(x_3)\bigr)
        \bigr]\notag\\
    &\qquad
        +N_f g_0^4\veps^2\bigl[
            \tfrac{27}{4}+10\log(x_3)
            +(32N_f+24)\log^2(x_3)
        \bigr]\notag\\
    &\qquad
        -\lambda_0^2\bigl[
            \tfrac{\veps}{12}
            +\veps^2\bigl(
                \tfrac{5}{48}+\tfrac{1}{6}\log(x_3)
            \bigr)
        \bigr]
    \biggr\}\,.
\end{align}
The two fermion-loop topologies give
\begin{align}
    \PhiPhiPhiSqFermionLoop
    &= -4N_f g_0^4\Delta_{13}\Delta_{23}
    \left(\frac{Y_{112}}{\Delta_{12}}\right)^2\notag\\
    &\quad\times\bigl[
        2+8\veps\log(x_3)
        +\veps^2\bigl(
            8\log^2(x_3)-8\log(x_3)-8
        \bigr)
    \bigr]\,,\\
    \PhiPhiPhiSqFermionLoopAlternating
    &= -2N_f g_0^4\Delta_{13}\Delta_{23}
    \left(\frac{Y_{112}}{\Delta_{12}}\right)^2\notag\\
    &\quad\times\biggl[
        2+\veps\bigl(1+8\log(x_3)\bigr)\notag\\
    &\qquad
        +\veps^2\biggl(
            8\log^2(x_3)-4\log(x_3)
            -\frac{13}{2}-3\zeta_3
        \biggr)
    \biggr]\,.
\end{align}
The remaining diagrams are
\begin{align}
    \PhiPhiPhiSqXSEOne
    &= 2N_f g_0^2\lambda_0\Delta_{13}\Delta_{23}
    \left(\frac{Y_{112}}{\Delta_{12}}\right)^2\notag\\
    &\quad\times\biggl[
        1+3\veps\log(x_3)
        +\veps^2\biggl(
            3\log^2(x_3)
            -\frac{3}{2}\log(x_3)-\frac{3}{2}
        \biggr)
    \biggr]\,,\\
    \PhiPhiPhiSqXSETwo
    &= 2 N_f g_0^2\lambda_0\Delta_{13}\Delta_{23}
    \left(\frac{Y_{112}}{\Delta_{12}}\right)^2\notag\\
    &\quad\times\biggl[
        \frac{1}{2}
        +\veps\left(\frac{1}{4}+2\log(x_3)\right)\notag\\
    &\qquad
        +\veps^2\biggl(
            \frac{5}{2}\log^2(x_3)
            -\frac{1}{2}\log(x_3)-\frac{9}{8}
        \biggr)
    \biggr]\,,
\end{align}
and
\begin{align}
    \PhiPhiPhiSqHOne
    &= \frac{\lambda_0^2}{2}\Delta_{13}\Delta_{23}
    \left(\frac{Y_{112}}{\Delta_{12}}\right)^2\notag\\
    &\quad\times\biggl[
        1+4\veps\log(x_3)
        +\veps^2\bigl(
            5\log^2(x_3)-3\log(x_3)-3
        \bigr)
    \biggr]\,,\\
    \PhiPhiPhiSqHTwo
    &= \lambda_0^2\Delta_{13}\Delta_{23}
    \left(\frac{Y_{112}}{\Delta_{12}}\right)^2\notag\\
    &\quad\times\biggl[
        \frac{1}{2}
        +\veps\left(\frac{1}{4}+2\log(x_3)\right)\notag\\
    &\qquad
        +\veps^2\biggl(
            2\log^2(x_3)-\log(x_3)
            -\frac{13}{8}
        \biggr)
    \biggr]\,.
\end{align}

\paragraph{WFY fixed point and OPE coefficient.}
Conformal covariance fixes the normalized correlator to
\begin{equation}
    \vev{\Phi(x_1)\Phi(x_2)\Phi^2(x_3)}
    =
    \frac{\lambda_{\Phi\Phi\Phi^2}}
    {(x_{12}^2)^{\Delta_\phi-\Delta_{\phi^2}/2}
     (x_{13}^2x_{23}^2)^{\Delta_{\phi^2}/2}}\,.
    \label{eq:phiphiphi2_Correlator}
\end{equation}
The correlator is finite after field, composite-operator and coupling renormalization.
Using the two-point normalizations above, we obtain
\begin{align}
    \lambda_{\Phi\Phi\Phi^2}
    &=
    \sqrt{2}\Biggl[
        1-\frac{3-2N_f+ Q_f}
                {12(3+2N_f)}\,\veps
    \notag\\
    &\quad
        + \Biggl(
            \frac{3N_f(2+\zeta_3)}{2(3+2N_f)^2}
            -\frac{(3-2N_f+Q_f)^2}
                  {288(3+2N_f)^2}
    \notag\\
    &\quad
            -\frac{
                918-1269N_f+5490N_f^2+1240N_f^3+96N_f^4
                +Q_f\,
                (306+1545N_f+172N_f^2-48N_f^3)
            }{
                216(3+2N_f)^3 Q_f
            }
        \Biggr) \veps^2
    \Biggr] \notag \\
    &\quad
    +\mathrm{O}(\veps^3)\,.
    \label{eq:phiphiphi2_OPE}
\end{align}

\subsubsection{$\vev{\psib\psi\phi^2}$}
\label{subsubsec:psibpsiphi2}

\paragraph{Diagrams.}
The leading contribution contains two Yukawa vertices and is given by
\begin{equation}
    \vev{\Psib^a(x_1)\Psi^b(x_2)\Phi^2(x_3)}
    =
    \frac{Z_\psi^{-1}Z_{\phi^2}^{-1}}
    {n_\psi\sqrt{n_{\phi^2}}}
    \left(
        \scalebox{.65}{\PsibPsiPhiSqOne}
        +\ldots
    \right)\,.
    \label{eq:PsibPsiPhi2_Diagrams}
\end{equation}
The two contractions of the identical scalar fields at the composite insertion give
\begin{equation}
    \PsibPsiPhiSqOne
    =
    -2\delta^{ab}g_0^2\,\bar{s}_1
    \int d^d x_4\int d^d x_5\,
    \spd_5\Delta_{25}\,
    \spd_4\Delta_{45}\,
    \spd_1\Delta_{14}\,
    \Delta_{34}\Delta_{35}\,s_2\,.
    \label{eq:PsibPsiPhi2_Diagram}
\end{equation}
The integral is finite for separated points.
Using \eqref{eq:FermionicStarTriangle} twice and \eqref{eq:SlashedDerivative_Identity2}, its four-dimensional value is
\begin{equation}
    \left.\PsibPsiPhiSqOne\ \right|_{d=4}
    =
    -\delta^{ab}g_0^2
    \left(\bar{s}_1\,\slashed{x}_{12}s_2\right)
    I_{12}I_{13}I_{23}\,.
    \label{eq:PsibPsiPhi2_DiagramResult}
\end{equation}

\paragraph{WFY fixed point and OPE coefficient.}
For the unit-normalized operator \eqref{eq:PhiSquared_Definition}, conformal covariance gives
\begin{equation}
    \vev{\Psib^a(x_1)\Psi^b(x_2)\Phi^2(x_3)}
    =
    \delta^{ab} \lambda_{\bar\Psi\Psi\Phi^2}
    \frac{\left(\bar{s}_1\,\slashed{x}_{12}\,s_2\right)}
    {(x_{12}^2)^{\Delta_\psi+1/2-\Delta_{\phi^2}/2}
     (x_{13}^2x_{23}^2)^{\Delta_{\phi^2}/2}}\,.
    \label{eq:PsibPsiPhi2_Correlator}
\end{equation}
Using the free limits of \eqref{eq:PsibPsi_Normalization} and \eqref{eq:phi2phi2_Normalization}, we obtain
\begin{equation}
    \lambda_{\bar\Psi\Psi\Phi^2}
    =
    -\frac{\sqrt{2}\,g_\star^2}{16\pi^2}
    +\mathrm{O}(\veps^2)
    =
    -\frac{\veps}{\sqrt{2}(3+2N_f)}
    +\mathrm{O}(\veps^2)\,.
    \label{eq:PsibPsiPhi2_OPE}
\end{equation}
Together with $\lambda_{\Phi\Phi\Phi^2}=\sqrt{2}+\mathrm{O}(\veps)$ from \eqref{eq:phiphiphi2_OPE}, this reproduces the $s$-channel product \eqref{eq:OPECoefficient_eps1_phi2}.
\section{Four-point function of scalars}
\label{app:scalar4pt}

In this section, we calculate the connected four-point function $\vev{\phi\phi\phi\phi}$ of the elementary scalar $\phi$ through $\mathrm{O}(\veps^2)$ at the WFY fixed point.

\subsection{Calculation of the correlator}
\label{subsec:CalculationOfCorrelator}

\paragraph{Diagrams.}
The connected correlator is given by
\begin{align}
    \vev{\Phi(x_1)\Phi(x_2)\Phi(x_3)\Phi(x_4)}_{\text{conn}}
    &=
    \frac{Z_\phi^{-2}}{n_\phi^2}
    \Biggl(
        \scalebox{.65}{\PhiPhiPhiPhiX}
        +\scalebox{.65}{\PhiPhiPhiPhiXSEOne}
        +\scalebox{.65}{\PhiPhiPhiPhiXSETwo}
        +\scalebox{.65}{\PhiPhiPhiPhiXSEThree}
        +\scalebox{.65}{\PhiPhiPhiPhiXSEFour}
    \notag\\
    &\phantom{=\ }
        +\scalebox{.65}{\PhiPhiPhiPhiHOne}
        +\scalebox{.65}{\PhiPhiPhiPhiHTwo}
        +\scalebox{.65}{\PhiPhiPhiPhiHThree}
        +\sum_{\text{six cyclic orderings}}
            \scalebox{.65}{\PhiPhiPhiPhiFermionLoop}
        +\ldots
    \Biggr)\,.
    \label{eq:PhiPhiPhiPhi_Diagrams}
\end{align}
We evaluate the diagrams in the conformal frame \eqref{eq:ConformalFrame}, with $x_4$ sent to infinity.
The symbol $\sim$ denotes their leading large-$|x_4|$ behavior, retaining the full $d$-dependence until renormalization.
The quartic vertex contributes
\begin{equation}
    \PhiPhiPhiPhiX\
    \sim
    -\lambda_0\Delta_{34}Y_{123}\,.
    \label{eq:PhiPhiPhiPhi_X}
\end{equation}
The external-leg corrections are
\begin{align}
    \PhiPhiPhiPhiXSEOne\
    &\sim
    2g_0^2N_f\lambda_0\Delta_{34}H_{11,23}\,,
    \label{eq:PhiPhiPhiPhi_XSEOne} \\
    \PhiPhiPhiPhiXSETwo\
    &\sim
    2g_0^2N_f\lambda_0\Delta_{34}H_{22,13}\,,
    \label{eq:PhiPhiPhiPhi_XSETwo} \\
    \PhiPhiPhiPhiXSEThree\
    &\sim
    2g_0^2N_f\lambda_0\Delta_{34}H_{33,12}\,,
    \label{eq:PhiPhiPhiPhi_XSEThree} \\
    \PhiPhiPhiPhiXSEFour\
    &\sim
    g_0^2N_f\lambda_0
    \frac{
        \Gamma(2-d/2)\Gamma^2(d/2-1)\Gamma(d-3)
    }{
        32\pi^d\Gamma(d-2)\Gamma(3-d/2)
    }
    \frac{Y_{123}}{(x_{34}^2)^{d-3}}\,.
    \label{eq:PhiPhiPhiPhi_XSEFour}
\end{align}
The three scalar bubble diagrams give
\begin{align}
    \PhiPhiPhiPhiHOne\
    &\sim
    \frac{\lambda_0^2}{2}\Delta_{34}H_{33,12}\,,
    \label{eq:PhiPhiPhiPhi_HOne} \\
    \PhiPhiPhiPhiHTwo\
    &\sim
    \frac{\lambda_0^2}{2}\Delta_{34}H_{22,13}\,,
    \label{eq:PhiPhiPhiPhi_HTwo} \\
    \PhiPhiPhiPhiHThree\
    &\sim
    \frac{\lambda_0^2}{2}\Delta_{34}H_{11,23}\,.
    \label{eq:PhiPhiPhiPhi_HThree}
\end{align}
Finally, summing the fermion box over its six cyclic orderings, including both orientations, gives
\begin{equation}
    \sum_{\text{six cyclic orderings}}
    \PhiPhiPhiPhiFermionLoop\
    \sim
    4g_0^4N_f\Delta_{34}
    \left(
        H_{12,13}+H_{12,23}+H_{13,23}
        -2\left(H_{11,23}+H_{22,13}+H_{33,12}\right)
    \right)\,.
    \label{eq:PhiPhiPhiPhi_FermionLoop}
\end{equation}

\paragraph{Coupling renormalization constant.}
Requiring cancellation of the poles after multiplication by $Z_\phi^{-2}$ gives the coupling renormalization constant defined in \eqref{eq:BareCouplings},
\begin{equation}
    Z_\lambda
    =
    1+\frac{1}{\veps}
    \left(
        \frac{3\lambda}{16\pi^2}
        +\frac{N_f g^2}{2\pi^2}
        -\frac{3N_f g^4}{\pi^2\lambda}
    \right)
    +\ldots\,.
    \label{eq:PhiPhiPhiPhi_Zlambda}
\end{equation}

\paragraph{WFY fixed point and $f(u,v)$.}
At the WFY fixed point, conformal symmetry fixes the connected normalized correlator to
\begin{equation}
    \vev{\Phi(x_1)\Phi(x_2)\Phi(x_3)\Phi(x_4)}_{\text{conn}}
    =
    \frac{f(u,v)}
    {(x_{13}^2x_{24}^2)^{\Delta_\phi}}\,.
    \label{eq:PhiPhiPhiPhi_Correlator}
\end{equation}
Combining the diagrams above with the field and coupling renormalizations, we find
\begin{align}
    f(u,v)
    &=
    -\frac{\lambda_\star}{16\pi^2}
    \left[
        \left(
            1-\veps
            +\frac{(N_f+3)\veps}{3(3+2N_f)}\log(uv)
        \right)\Phi^{(1)}(u,v)
        +\frac{\veps}{2}\Psi^{(1)}(u,v)
    \right]
    \notag\\
    &\phantom{=\ }
    + \veps^2 \frac{N_f}{(3+2N_f)^2}
    \left[
        \Phi^{(2)}(u,v)
        +\frac{1}{v}\Phi^{(2)}\!\left(\frac{u}{v},\frac{1}{v}\right)
        +\frac{1}{u}\Phi^{(2)}\!\left(\frac{1}{u},\frac{v}{u}\right)
    \right]
    +\mathrm{O}(\veps^3)\,.
    \label{eq:PhiPhiPhiPhi_f}
\end{align}
Here $\lambda_\star$ is retained through $\mathrm{O}(\veps^2)$, while the first-order correction to $\Delta_\phi$ suffices for the connected correlator at this order.
Setting $N_f=0$ reproduces the known $\mathrm{O}(\veps^2)$ result for the $\mathrm{O}(1)$ model \cite{Bissi:2019kkx}.

\subsection{CFT data}
\label{subsec:CFTData_Scalars}

The four-point correlator can be expanded in ordinary scalar blocks $G_{\Delta,J}^{(0,0)}(u,v)$ in $d=4-\veps$, which admit a recursive expansion in radial coordinates \cite{Dolan:2003hv,Hogervorst:2013sma}.
We use the normalization
\begin{equation}\label{eq:ScalarBlockNormalization}
    G_{\Delta,J}^{(0,0)}(u,v)
    \underset{u\to0}{\sim}
    u^{(\Delta-J)/2}(1-v)^J
    {}_2F_1\!\left(
        \frac{\Delta+J}{2},\frac{\Delta+J}{2};\Delta+J;1-v
    \right)\,.
\end{equation}
Including the disconnected contribution, the function $f(u,v)$ defined in \eqref{eq:PhiPhiPhiPhi_Correlator} enters the block decomposition as
\begin{equation}
    1+u^{\Delta_\phi}+\left(\frac{u}{v}\right)^{\Delta_\phi}
    +u^{\Delta_\phi}f(u,v)
    =
    1+\sum_{\Om\neq\mathds{1}}
    \lambda_{\phi\phi\Om}^2
    G_{\Delta_\Om,J_\Om}^{(0,0)}(u,v)\,.
    \label{eq:ScalarBlockDecomposition}
\end{equation}
Only even spins contribute.
We use the same perturbative notation as in Section \ref{subsec:CFTData}, with $\Delta_\Om^{(0)}$ denoting the dimension at $\veps=0$.
Brackets denote sums over operators with the same zeroth-order dimension and spin:
\begin{equation}
    \vev{\lambda_{\phi\phi(\Delta_\Om^{(0)},J_\Om)}^2}^{(\ell)}
    =
    \sum_{\Om':
        (\Delta_{\Om'}^{(0)},J_{\Om'})
        =
        (\Delta_\Om^{(0)},J_\Om)}
    \left(\lambda_{\phi\phi\Om'}^2\right)^{(\ell)}\,.
    \label{eq:CFTDataScalarWeightedProducts}
\end{equation}
Writing $J=J_\Om$, we label the families by $\Delta_\Om^{(0)}=J+2n+2$ and define
\begin{equation}
    \Delta_\Om
    =
    \Delta_\Om^{(0)}-\veps+\gamma_\Om
    =
    J+2n+d-2+\gamma_\Om\,,
    \qquad n=0,1,2,\ldots\,.
    \label{eq:CFTDataScalarDimensions}
\end{equation}
For higher-twist operators, $\gamma_\Om$ denotes the shift relative to the reference dimension in \eqref{eq:CFTDataScalarDimensions}, which need not coincide with the engineering dimension of an individual composite operator.

\paragraph{Disconnected contribution.}
The disconnected correlator is the generalized free scalar solution with the full scaling dimension $\Delta_\phi$.
Its block decomposition contains the identity and bilinear families with dimensions $2\Delta_\phi+2n+J$.
For the leading family, the squared OPE coefficients are
\begin{equation}
    \left(\lambda_{\phi\phi(2\Delta_\phi+J,J)}^2\right)_{\mathrm{GFF}}
    =
    \frac{2(\Delta_\phi)_J^2}
    {J!(2\Delta_\phi+J-1)_J}\,,
    \qquad J=0,2,4,\ldots\,.
    \label{eq:GFFOPEtree}
\end{equation}
Here the GFF dimension label retains its full dependence on $\veps$.
At $\veps=0$, only $n=0$ contributes, and the coefficients reduce to
\begin{equation}
    \vev{\lambda_{\phi\phi(\Delta_\Om^{(0)},J)}^2}^{(0)}
    =
    \frac{2\delta_{n,0}}{\binom{2J}{J}}\,,
    \qquad
    \Delta_\Om^{(0)}=J+2n+2\,,
    \qquad J=0,2,4,\ldots\,.
    \label{eq:CFTDataScalarZerothOrder}
\end{equation}

\paragraph{Order $\mathrm{O}(\veps)$.}
Beyond the disconnected contribution, only $\phi^2$ contributes a nonzero first-order OPE correction and weighted dimension shift relative to the generalized free solution.
We collect the individual $\phi^2$ data below and first give the results for the remaining families:
\begin{align}
    \vev{\lambda_{\phi\phi(J+2,J)}^2}^{(1)}
    &=
    \frac{6(H_{2J}-2H_J) \Gamma (J+1)^2}
    {(3+2N_f)\Gamma(2J+1)}\,,
    \qquad J=2,4,\ldots\,,
    \label{eq:CFTDataScalarLeadingOneLoop}\\
    \vev{\lambda_{\phi\phi(J+4,J)}^2}^{(1)}
    &=
    \frac{N_f \Gamma(J+2)^2}
    {(3+2N_f)\Gamma(2J+3)}\,,
    \qquad J=0,2,4,\ldots\,.
    \label{eq:CFTDataScalarTwistFourOneLoop}
\end{align}
These first-order coefficients come entirely from the disconnected contribution.
All coefficients with $n\geq2$ vanish at this order.
The corresponding leading-twist weighted anomalous dimensions are
\begin{equation}
    \vev{
        \lambda_{\phi\phi(J+2,J)}^2
        \gamma_{(J+2,J)}
    }^{(1)}
    =
    \frac{4N_f \Gamma(J+1)^2}{(3+2N_f)\Gamma(2J+1)}\,,
    \qquad J=2,4,\ldots\,.
    \label{eq:CFTDataScalarLeadingMomentOneLoop}
\end{equation}

\paragraph{Order $\mathrm{O}(\veps^2)$.}
At second order, all twist families receive contributions from the expansion of the disconnected correlator and from the connected function \eqref{eq:PhiPhiPhiPhi_f}.
We combine these contributions below, using $\gamma_\phi^{(2)}$ from the fixed-point expansion of \eqref{eq:PhiPhi_Dimension}.
For the leading-twist operators with $J\geq2$, the extracted squared OPE coefficients are reproduced by
\begin{align}
    \vev{\lambda_{\phi\phi(J+2,J)}^2}^{(2)}
    &=
    \frac{1}{\binom{2J}{J}}
    \biggl\{
        4\gamma_\phi^{(2)}(2H_J-H_{2J})
        +\frac{9}{2(3+2N_f)^2}
        \left[
            2(2H_J-H_{2J})^2
            +2H_{2J}^{(2)}-3H_J^{(2)}
        \right]
    \notag\\
    &\phantom{=\ }
        +\frac{(3-2N_f+Q_f)^2}
        {18(3+2N_f)^2J(J+1)}
        \left(H_{2J}-H_J+\frac{1}{J+1}\right)
    \notag\\
    &\phantom{=\ }
        -\frac{2N_f}{(3+2N_f)^2J^2(J+1)^2}
        \biggl[
            4J-2+(2-4J^2)(H_J-H_{2J})
    \notag\\
    &\phantom{=\ }
            +J(J+1)
            \left(
                -2(H_J-H_{2J})^2
                +H_{J/2}^{(2)}-H_J^{(2)}-2H_{2J}^{(2)}
            \right)
        \biggr]
    \biggr\}\,,
    \qquad J=2,4,\ldots\,.
    \label{eq:CFTDataScalarLeadingTwoLoop}
\end{align}
The twist-four coefficients are
\begin{align}
    \vev{\lambda_{\phi\phi(J+4,J)}^2}^{(2)}
    &=
    \frac{\Gamma(J+2)^2}{\Gamma(2J+3)}
    \biggl\{
        \gamma_\phi^{(2)}
        -\frac{3N_f}{(3+2N_f)^2}(2H_{J+1}-H_{2J+2})
    \notag\\
    &\phantom{=\ }
        +\frac{
            (3-2N_f+Q_f)^2-36N_f(9+2N_f)
            +216N_f\left(
                2H_{J+1}-2H_{2J+2}
                -\frac{1}{J+1}-\frac{1}{J+2}
            \right)
        }{
            72(3+2N_f)^2(J+1)(J+2)
        }
    \biggr\}\,,
    \label{eq:CFTDataScalarTwistFourTwoLoop}
\end{align}
while for $n\geq2$ they simplify to
\begin{equation}
    \vev{\lambda_{\phi\phi(J+2n+2,J)}^2}^{(2)}
    =
    \frac{
        2N_f\left[N_f(J+1)(J+2n)-(-1)^n\right] \Gamma(J+n+1) \Gamma(J+n) \Gamma(n) \Gamma(n-1)
    }{
        (3+2N_f)^2
        \Gamma(2J+2n+1)
        \Gamma(2n-1)
        n(J+n+1)
    }\,.
    \label{eq:CFTDataScalarHigherTwistTwoLoop}
\end{equation}
Both expressions hold for $J=0,2,4,\ldots$.
Here $H_m^{(2)}$ denotes the generalized harmonic number of order two.

The logarithmic terms determine weighted products of OPE coefficients and anomalous dimensions, defined analogously to \eqref{eq:CFTDataWeightedAnomalousProducts}.
For the leading-twist operators with $J\geq2$, we find
\begin{align}
    \vev{\lambda_{\phi\phi(J+2,J)}^2\gamma_{(J+2,J)}}^{(2)}
    &=
    \frac{\Gamma(J+1)^2}{\Gamma(2J+1)}
    \biggl\{
        4\gamma_\phi^{(2)}
        +\frac{12N_f(H_{2J}-2H_J)}{(3+2N_f)^2}
    \notag\\
    &\phantom{=\ }
        +\frac{4N_f}{(3+2N_f)^2J(J+1)}
        \left(
            2H_J-2H_{2J}
            -\frac{1}{J}-\frac{1}{J+1}+2
        \right)
    \notag\\
    &\phantom{=\ }
        -\frac{(3-2N_f+Q_f)^2}
        {18(3+2N_f)^2J(J+1)}
    \biggr\}\,,
    \label{eq:CFTDataScalarLeadingMomentTwoLoop}\\
    \vev{\lambda_{\phi\phi(J+2,J)}^2\gamma_{(J+2,J)}^2}^{(2)}
    &=
    \frac{8N_f \Gamma(J+1)^2}{(3+2N_f)^2\Gamma(2J+1)}
    \left[
        N_f+\frac{1}{J(J+1)}
    \right]\,.
    \label{eq:CFTDataScalarLeadingSquaredMoment}
\end{align}
For the twist-four family,
\begin{equation}
    \vev{\lambda_{\phi\phi(J+4,J)}^2\gamma_{(J+4,J)}}^{(2)}
    =
    \frac{2N_f}{(3+2N_f)^2\binom{2J+2}{J+1}}
    \left[
        N_f+\frac{3}{(J+1)(J+2)}
    \right]\,,
    \qquad J=0,2,4,\ldots\,.
    \label{eq:CFTDataScalarTwistFourMomentTwoLoop}
\end{equation}
The corresponding single moments vanish for $n\geq2$, and the squared moments vanish for all $n\geq1$ at this order.
The leading-twist squared moments agree with the one-loop current mixing matrix of \cite{Giombi:2017rhm}.
At $N_f=0$, the expressions reduce to the Wilson--Fisher results \cite{Bissi:2019kkx}.

\paragraph{Disentangling individual operator contributions.}
In general, degeneracies prevent the weighted moments from determining individual anomalous dimensions or OPE coefficients.
The scalar $\phi^2$ is nondegenerate, so its OPE coefficient and anomalous dimension can be determined individually.
We collect its data through second order here, starting from
\begin{equation}
    \left(\lambda_{\phi\phi\phi^2}^2\right)^{(0)}=2\,,
    \qquad
    \gamma_{\phi^2}^{(0)}=0\,.
    \label{eq:CFTDataScalarPhiSquaredZerothOrder}
\end{equation}
At first order, we find
\begin{equation}
    \left(\lambda_{\phi\phi\phi^2}^2\right)^{(1)}
    =
    -\frac{3-2N_f+Q_f}{3(3+2N_f)}\,,
    \qquad
    \gamma_{\phi^2}^{(1)}
    =
    \frac{Q_f+3+10N_f}{6(3+2N_f)}\,.
    \label{eq:CFTDataScalarPhiSquaredOneLoop}
\end{equation}
At second order, we obtain
\begin{align}
    \left(\lambda_{\phi\phi\phi^2}^2\right)^{(2)}
    &=
    \frac{48N_f^3+1124N_f^2+399N_f-306}
    {54(3+2N_f)^3}
    -\frac{96N_f^4+1240N_f^3+5490N_f^2-1269N_f+918}
    {54(3+2N_f)^3Q_f}
    \notag\\
    &\phantom{=\ }
    +\frac{6N_f\zeta_3}{(3+2N_f)^2}\,,
    \label{eq:CFTDataScalarPhiSquaredOPE2}\\
    \gamma_{\phi^2}^{(2)}
    &=
    \frac{1}{108(3+2N_f)^3}
    \biggl[
        171+510N_f+436N_f^2+48N_f^3
    \notag\\
    &\phantom{=\ }
        +\frac{513-7587N_f-666N_f^2-5264N_f^3-96N_f^4}{Q_f}
    \biggr]\,.
    \label{eq:CFTDataScalarPhiSquaredGamma2}
\end{align}
These results agree with the OPE coefficient and scaling dimension determined independently in \eqref{eq:phiphiphi2_OPE} and \eqref{eq:phi2phi2_Dimension}.
Here $\Delta_{\phi^2}=d-2+\gamma_{\phi^2}$, so $\gamma_{\phi^2}$ includes $2\gamma_\phi$, consistently with \eqref{eq:CFTDataScalarDimensions}.

For $N_f>0$, the sector with $(\Delta_\Om^{(0)},J)=(4,2)$ contains two singlet operators: the stress tensor $T$ and a nonconserved primary $\Om_{4,2}$.
Conservation fixes $\Delta_T=d$ and hence $\gamma_T=0$ in the convention \eqref{eq:CFTDataScalarDimensions}.
The scalar Ward identity determines its squared OPE coefficient \cite{Osborn:1993cr},
\begin{equation}
    \lambda_{\phi\phi T}^2
    =
    \frac{d\Delta_\phi^2}{4(d-1)}\frac{C_{T,S}}{C_T}\,,
    \label{eq:CFTDataScalarStressWard}
\end{equation}
where $C_{T,S}$ is the central charge of one free real scalar in $d$ dimensions.
The recent calculation of $C_T$ through $\mathrm{O}(\veps^3)$ in \cite{Prakash:2026rry} supplies the second-order term required here.
Using this result and subtracting the stress-tensor contribution from the total coefficient extracted from the correlator, we obtain
\begin{align}
    \lambda_{\phi\phi T}^2
    &=
    \frac{1}{3(1+6N_f)}
    +\frac{60N_f^2-94N_f-33}
    {36(3+2N_f)(1+6N_f)^2}\,\veps
    \notag\\
    &\phantom{=\ }
    +\frac{\veps^2}{1944(3+2N_f)^3(1+6N_f)^3}
    \biggl[
        3699+9954N_f+41439N_f^2+84706N_f^3
    \notag\\
    &\phantom{=\ }
        +194928N_f^4+31104N_f^5
        +(1+6N_f)(99+1215N_f+2386N_f^2)Q_f
    \biggr]
    +\mathrm{O}(\veps^3)\,,
    \label{eq:ScalarStressTensorOPE}\\
    \lambda_{\phi\phi\Om_{4,2}}^2
    &=
    \frac{2N_f}{1+6N_f}
    -\frac{N_f(624N_f+151)}
    {18(3+2N_f)(1+6N_f)^2}\,\veps
    \notag\\
    &\phantom{=\ }
    +\frac{N_f\veps^2}{3888(3+2N_f)^3(1+6N_f)^3}
    \biggl[
        119007+828552N_f+2210456N_f^2
    \notag\\
    &\phantom{=\ }
        +1818168N_f^3+1875744N_f^4+19008N_f^5
    \notag\\
    &\phantom{=\ }
        +8(1+6N_f)(84+1378N_f+3201N_f^2-198N_f^3)Q_f
    \biggr]
    +\mathrm{O}(\veps^3)\,.
    \label{eq:ScalarOtherSpinTwoOPE}
\end{align}
Since the stress tensor does not contribute to the anomalous-dimension moments, these also determine the dimension of the remaining operator:
\begin{align}
    \Delta_{\Om_{4,2}}
    &=
    d+\frac{1+6N_f}{3(3+2N_f)}\,\veps
    \notag\\
    &\phantom{=\ }
    +\frac{
        567-558N_f+3304N_f^2-48N_f^3
        +(66+400N_f+24N_f^2)Q_f
    }{648(3+2N_f)^3}\,\veps^2
    +\mathrm{O}(\veps^3)\,.
    \label{eq:ScalarOtherSpinTwoDimension}
\end{align}
The individual contributions reproduce the total OPE coefficient and both weighted moments at $J=2$.
At $N_f=0$, the nonconserved operator decouples and the stress-tensor coefficient reduces to the Wilson--Fisher result.

The dimension \eqref{eq:ScalarOtherSpinTwoDimension} agrees for arbitrary $N_f$ with the nonzero eigenvalue of the spin-two anomalous-dimension matrix computed in \cite{Chakraborty:2026efj}, evaluated at the WFY fixed point.
At $N_f=1/4$, it reproduces \eqref{eq:SuperIsingSpinTwo}, whose comparison with three-dimensional bootstrap data is discussed in Section \ref{subsec:SuperIsing}.
A further check follows from the independently extracted dimension of the leading spin-$5/2$ operator in the $u$-channel:
\begin{equation}
    \left.
        \left(
            \Delta_{(9/2,5/2),+}
            -\Delta_{\Om_{4,2}}
        \right)
    \right|_{N_f=1/4}
    =
    \frac12+\mathrm{O}(\veps^3)\,.
    \label{eq:SuperIsingSpinTwoPairingTwoLoop}
\end{equation}
This provides a two-loop check of the supermultiplet pairing discussed in \eqref{eq:SuperIsingHigherSpinPairing}, relating dimensions obtained from the mixed and scalar correlators without imposing supersymmetry in either extraction.

\bibliographystyle{JHEP}
\bibliography{bibliography}

\end{document}